\documentclass[12pt,reqno]{amsart}
\usepackage[OT1]{fontenc}
\usepackage{amsthm,amsmath,amsfonts,amssymb,amsaddr}
\usepackage{mathtools,bm}
\usepackage{booktabs,graphicx}
\usepackage{tabularx,array}
\usepackage{enumitem}
\usepackage{natbib}
\usepackage{algorithm}
\usepackage{algpseudocode}
\usepackage{fullpage}
\usepackage{newtxtext,newtxmath}
\usepackage{hyperref}
\mathtoolsset{showonlyrefs=true}

\numberwithin{equation}{section}
\newtheorem{theorem}{Theorem}[section]
\newtheorem{corollary}[theorem]{Corollary}
\newtheorem{lemma}[theorem]{Lemma}
\newtheorem{proposition}[theorem]{Proposition}
\theoremstyle{definition}
\newtheorem{assumption}[theorem]{Assumption}

\newtheorem{remark}[theorem]{Remark}
\newtheorem{example}[theorem]{Example}

\newcommand{\Hcal}{\mathcal H}
\newcommand{\Ecal}{\mathcal E}

\newcommand{\TV}{\mathrm{TV}}
\newcommand{\KL}{\operatorname{KL}}
\newcommand{\R}{\mathbb{R}}
\newcommand{\E}{\mathbb{E}}

\newcommand{\given}{\,|\,}
\newcommand{\dd}{\mathrm{d}}

\title{Coherent Amortized Evidence Synthesis \\ for Hierarchical Bayesian Models}
\author{Tomoya Wakayama$^\dagger$ \and Sudipto Banerjee$^\ddagger$}
\address{$^\dagger$RIKEN Center for Advanced Intelligence Project / $^\ddagger$ University of California, Los Angeles}
\date{\today}

\begin{document}

\maketitle

\begin{abstract}
    Hierarchical Bayesian inference often requires repeating expensive integrations over group-specific local parameters whenever data groups are added, removed, or recombined, or when hyperpriors are revised. This paper introduces Coherent Amortized Marginal Evidence Learning (CAMEL), a framework that preserves and reuses group-level calculations by learning a finite-dimensional basis expansion of each group's log integrated likelihood (group evidence) modulo additive constants. CAMEL maps each group to a coefficient vector; these vectors aggregate strictly through vector addition, enabling exact batch or sequential group addition, leave-one-out group deletion, partition merging, and hyperprior updates without re-evaluating neural encoders or recomputing lower-level integrals. We characterize the information required for exact posterior reconstruction, proving that identifying the group log integrated likelihood up to an additive constant is necessary and sufficient for exact reanalysis under arbitrary admissible hyperpriors. To manage how approximation errors accumulate across many groups, we provide asymptotic theoretical assurances based on hyperparameter score gradients, establishing conditions under which the approximate hyperposterior converges in total variation to the exact hyperposterior with an identical Bernstein–von Mises limit. Empirical evaluations on replicated spatial Gaussian processes and agricultural uniformity trial applications demonstrate that CAMEL accurately recovers exact hyperposteriors and preserves downstream inferences under flexible model and data reanalyses.      
\end{abstract}

\section{Introduction}
\label{sec:intro}

Hierarchical Bayesian models are a cornerstone of modern statistical synthesis, enabling analysts to pool information across multiple studies, clinical centers, experimental trials, or spatial domains while accounting for group-level heterogeneity \citep{lindley1972bayes,banerjee2025hierarchical}. In practice, however, scientific data analysis is rarely a static, one-shot exercise \citep{gelman2026bayesian}. As evidence accumulates, new cohorts or monitoring sites are added sequentially; influential or anomalous studies are withheld in leave-one-group-out diagnostics \citep{vehtari2017practical}; multi-center consortia merge or repartition datasets; and hyperpriors are repeatedly revised during sensitivity analyses or as domain knowledge evolves \citep{kallioinen2024detecting}. Despite the modularity of hierarchical specifications, standard Bayesian computational pipelines---whether based on Markov chain Monte Carlo (MCMC), Hamiltonian Monte Carlo \citep{neal2011hmc,hoffman2014nuts}, or nested Laplace approximations \citep{rue2009approximate}---remain fundamentally monolithic, and direct marginal-likelihood estimators \citep{chib1995marginal,skilling2006nested} must be re-executed whenever the model or dataset changes. Any perturbation to the collection of groups or the hyperprior forces the analyst to re-execute expensive numerical integrations over high-dimensional group-specific latent parameters from scratch.

A recent strategy for circumventing full Bayesian inference over nonlinear hyperparameters, particularly in spatial and hierarchical Gaussian-process models, is to fix them on a discrete candidate grid, fit conditional models in parallel, and combine their outputs via Bayesian predictive stacking \citep{zhang2026stacking,pan2025stacking,presicce2026stacking}. While predictive stacking avoids expensive MCMC updates for the hyperparameters and enjoys strong out-of-sample predictive properties, it replaces genuine posterior inference under a continuous prior with a finite-grid mixture tuned solely to predictive scoring rules. This approach forfeits direct uncertainty quantification for the hyperparameters themselves and requires a fresh ensemble fit whenever data subsets or model specifications change. Conversely, existing amortized simulation-based inference methods either learn a posterior under a reference prior \citep{papamakarios2016fast,radev2020bayesflow} or require repeated parameter-dependent network evaluations during posterior computation \citep{papamakarios2019snl,hermans2020ratio,cranmer2020frontier}.

In this paper, we resolve these bottlenecks by introducing \textbf{Coherent Amortized Marginal Evidence Learning (CAMEL)}. Rather than amortizing a posterior tied to a single fixed prior, discretizing $\eta$ on a fixed grid, or repeatedly evaluating a neural likelihood surrogate during sampling, CAMEL isolates and compresses each group's prior-free marginal evidence once. Our starting point is to change the object that is stored rather than the algorithm that processes it: once the reusable object is correctly identified, group addition, deletion, merging, and hyperprior revision cease to be computations to be accelerated and become identities to be read off. Specifically, an offline permutation-invariant neural encoder \citep{zaheer2017deepsets,lee2019settransformer} maps any group's dataset $D_j$ into a compact, finite-dimensional coefficient vector $c_j \in \mathbb{R}^K$ with respect to a shared basis over the hyperparameters $\eta$. Because independent group log-likelihoods combine by addition, multi-group synthesis reduces to summing coefficient vectors across groups. Once each group is encoded, adding new cohorts, deleting outlying studies, pooling distributed clinical centers, and updating the hyperprior all become instantaneous $O(K)$ operations---requiring zero retraining, zero re-encoding, and zero access to the underlying raw data.

Our framework makes four main contributions to amortized and modular Bayesian computation:
\begin{enumerate}
    \item \textbf{Foundations of Coherent Modularity:} Building on classical likelihood-principle and sufficiency arguments \citep{birnbaum1962,lehmann1950completeness}, we formalize the minimal information required for exact, reusable Bayesian updating across arbitrary subsets of groups and hyperpriors, proving that group log integrated likelihoods modulo additive constants are both necessary and sufficient for aggregation-coherent inference.

    \item \textbf{Prior-Free Linear Amortization and Federated Synthesis:} By pairing a permutation-invariant neural encoder with a constant-free pairwise training objective, CAMEL learns additive likelihood representations whose parameter dependence factors entirely through a smooth basis dictionary. This yields $O(K)$ likelihood and gradient evaluations independent of the number of groups $J$, seamless hyperprior sensitivity analysis \citep{neiswanger2017post,elsemuller2024sensitivity}, and one-shot federated synthesis without pooling raw group records \citep{jonker2024federated,bonawitz2017secure}.

    \item \textbf{Asymptotic Score-Gradient Theory:} Summing $J$ approximate log-likelihoods raises the question of whether local neural approximation errors accumulate as $J$ grows. In a replicated spatial Gaussian-process hierarchy \citep{banerjee2025hierarchical,koers2026misspecified}, we show that first-order asymptotic validity is governed by an accumulated score discrepancy, establishing Bernstein--von Mises equivalence \citep{vanderVaart1998} when encoder accuracy scales appropriately with $J$ and characterizing the exact posterior bias induced otherwise.

    \item \textbf{Simulations and Multi-Field Applications:} We validate CAMEL on an exact conjugate matrix-normal hierarchy, replicated Mat\'ern Gaussian-process simulations, and multi-field agricultural uniformity trials \citep{FairfieldSmith1938,McCullaghClifford2006} involving dynamic field additions, leave-one-field-out diagnostics, and hyperprior shifts.
\end{enumerate}

All mathematical claims in this paper, including those in the appendices, have been formally verified in Lean~4.

The remainder of the paper is organized as follows. Section~\ref{sec:foundations} illustrates the problem through three motivating modeling settings and establishes the information-theoretic foundations of modular Bayesian synthesis. Section~\ref{sec:method} introduces the CAMEL architecture, pairwise learning objective, and federated deployment workflow. Section~\ref{sec:matrix-normal} demonstrates exact finite-dimensional representations in a conjugate matrix-normal model. Section~\ref{sec:spatial-gp} develops our asymptotic theory for replicated spatial Gaussian processes and derives convergence rates for a padded Deep Sets encoder. Section~\ref{sec:simulation-study} presents simulation studies, Section~\ref{sec:real-data} analyzes multi-field agricultural trials, and Section~\ref{sec:discussion} concludes with a discussion of extensions.

\section{Motivating Examples and Foundations of Modular Synthesis}
\label{sec:foundations}
\label{sec:evidence-updating}

To motivate our framework, consider a collection of $J$ groups or experimental units, where unit $j \in \{1,\dots,J\}$ generates data $D_j = (G_j, Y_j)$ consisting of a response vector $Y_j$ and group-specific design information $G_j$ (such as sample size, spatial coordinates, or covariates). Across units, statistical strength is shared through a global hyperparameter $\eta \in \mathcal{H}$ endowed with a hyperprior $\Pi$, while within-group variation is governed by group-specific latent variables $\theta_j$.

\subsection{Motivating Modeling Examples}
\label{sec:examples}

Although conditional independence across groups given $\eta$ and $G_{1:J}$ makes hierarchical models conceptually modular, computing the hyperposterior over $\eta$---and revisiting that inference as datasets or priors evolve---is routinely bottlenecked by marginalizing over $\theta_j$. Three recurring settings illustrate the scope of the problem.

\begin{example}[Replicated spatial Gaussian processes and multi-field trials]
In environmental monitoring\label{ex:spatial-gp} and multi-environment agricultural trials, observations $Y_j \in \mathbb{R}^{n_j}$ are recorded at irregular spatial coordinates $S_j \subset \mathbb{R}^d$ across $J$ distinct fields or regions, with $G_j = (S_j, X_j)$ collecting spatial locations and plot-level covariates. Within field $j$, outcomes follow a spatial mixed model $Y_j = X_j \beta + \theta_j + \varepsilon_j$, where $\theta_j \sim \mathcal{N}_{n_j}(0, \Sigma(S_j; \eta))$ is a latent Gaussian process governed by covariance hyperparameters $\eta = (\sigma_u^2, \rho, \tau^2)$ (spatial variance, correlation range, and nugget variance). Here, groups correspond to separate fields that are conditionally independent given $\eta$, even though sample sizes $n_j$ and spatial layouts $S_j$ vary arbitrarily from field to field. (By contrast, arbitrarily partitioning a single correlated spatial field into blocks does not produce conditionally independent groups unless cross-block dependence is modeled jointly.) Marginalizing out $\theta_j$ requires an $O(n_j^3)$ Cholesky factorization per field at every candidate value of $\eta$. When analysts incorporate newly harvested fields, perform leave-one-field-out influence checks, or test sensitivity to priors on the spatial range $\rho$, standard samplers must repeat these cubic-cost factorizations across all fields.
\end{example}

\begin{example}[Multi-center clinical trials and federated longitudinal studies]
\label{ex:federated-clinical}
In multi-center biomedical consortia, $J$ hospitals contribute patient cohorts $D_j = (X_j, Y_j)$ of varying sizes $n_j$ to estimate population-level treatment and heterogeneity parameters $\eta$ in a hierarchical generalized linear or longitudinal random-effects model, where $\theta_j$ denotes center- or patient-specific random trajectories. Two practical constraints arise simultaneously: data-governance rules prohibit pooling individual-level patient records at a central server, and regulatory reviews require evaluating posterior sensitivity across skeptical, neutral, and enthusiastic hyperpriors $\Pi$ as well as assessing the impact of individual centers joining or withdrawing from the consortium. Existing federated posterior methods combine local approximations that already depend on a working prior, which introduces prior double-counting and breaks down when smaller centers lack sufficient sample size to identify all components of $\eta$ on their own.
\end{example}

\begin{example}[Hierarchical random-coefficient and mechanistic models]
\label{ex:random-coeff}
In pharmacokinetics, panel econometrics, and repeated-measures experiments, unit $j$ follows a conditional observation model $Y_j \mid \theta_j, G_j \sim p(Y_j \mid \theta_j, G_j)$ with latent unit-specific parameters $\theta_j \sim p(\theta_j \mid \eta, G_j)$. In conjugate linear settings, such as the matrix-normal random-coefficient hierarchy analyzed in Section~\ref{sec:matrix-normal}, integrating out $\theta_j$ yields a closed-form likelihood whose dependence on $D_j$ reduces exactly to finite-dimensional sufficient statistics. In nonlinear extensions---such as systems of differential equations where $\theta_j$ parameterizes subject-level dynamics---integrating over $\theta_j$ requires expensive numerical quadrature or Laplace approximations at every parameter evaluation.
\end{example}

Across Examples~\ref{ex:spatial-gp}--\ref{ex:random-coeff}, the inferential workflow demands repeated Bayesian updating across changing subsets of groups and alternative hyperpriors $\Pi$. Rather than prescribing a particular summary of $D_j$, we seek to characterize the minimal information it must retain by the family of posterior updates it must determine.

\subsection{Group Integrated Likelihood and Aggregation Coherence}
\label{sec:coherence}
\label{sec:evidence-algebra}

Formally, consider the canonical two-level hierarchical model
\begin{equation}
\label{eq:hierarchy}
\eta \sim \Pi, \qquad \theta_j \mid \eta, G_j \stackrel{\mathrm{ind}}{\sim} p(\theta_j \mid \eta, G_j), \qquad Y_j \mid \theta_j, G_j \stackrel{\mathrm{ind}}{\sim} p(Y_j \mid \theta_j, G_j), \qquad j = 1, \dots, J,
\end{equation}
where $\eta$ takes values in a nonempty topological parameter space $\Hcal$ equipped with its Borel $\sigma$-field, and singletons are measurable. We work in a dominated setting, with groups conditionally independent given $\eta$ and the observed designs. We condition on the observed designs, which are either fixed or have a joint law that does not depend on $\eta$. If there is no design, we set $G_j=\varnothing$ and identify $D_j$ with $Y_j$. Marginalizing over the group-specific latent variable $\theta_j$ defines the \emph{group integrated likelihood} (or group evidence),
\begin{equation}
\label{eq:group-evidence}
m_{D_j}(\eta) = p(Y_j \mid G_j, \eta) = \int p(Y_j \mid \theta_j, G_j) p(\theta_j \mid \eta, G_j)\, \dd\theta_j.
\end{equation}
Conceptually distinct from the scalar marginal likelihood obtained by integrating over $\eta$, $m_{D_j}(\eta)$ is a function of $\eta$ that encapsulates the contribution of group $j$ to hyperparameter inference. It is independent of the hyperprior $\Pi$, although it depends on the lower-level model. Assuming that $m_{D_j}$ is measurable and $0<m_{D_j}(\eta)<\infty$ for all $\eta\in\Hcal$, we denote the \emph{group log integrated likelihood} by $\ell_{D_j}(\eta)=\log m_{D_j}(\eta)$.

By conditional independence across groups in~\eqref{eq:hierarchy}, the joint marginal likelihood for any finite index subset $A\subseteq\{1,\dots,J\}$ factorizes as $m_{D_A}(\eta)=p(Y_A\mid G_A,\eta)=\prod_{j\in A}m_{D_j}(\eta)$, where $D_A=(D_j)_{j\in A}$. Thus log integrated likelihoods combine strictly by addition: $\ell_{D_A}=\sum_{j\in A}\ell_{D_j}$, with $\ell_{D_\varnothing}=0$. Bayes' rule gives
\begin{equation}
\label{eq:subset-posterior}
\Pi(\dd\eta \mid D_A) = \frac{\exp\big\{\sum_{j \in A} \ell_{D_j}(\eta)\big\}\,\Pi(\dd\eta)}{\int_{\Hcal} \exp\big\{\sum_{j \in A} \ell_{D_j}(u)\big\}\,\Pi(\dd u)},
\end{equation}
whenever the normalizing integral is finite and strictly positive. We call a hyperprior $\Pi$ \emph{admissible} for a collection of groups if it is a probability measure and this condition holds for each collection or subset used in the analysis.

The algebra of updating is particularly transparent when expressed in terms of an operator. For a real-valued measurable function $\ell$ on $\Hcal$, define
\begin{equation}
\mathsf U_\ell(\Pi)(\dd\eta)=\frac{e^{\ell(\eta)}\Pi(\dd\eta)}{\int_{\Hcal}e^{\ell(u)}\Pi(\dd u)},\label{eq:evidence-action}
\end{equation}
whenever the denominator is finite and positive. Equation~\eqref{eq:subset-posterior} then reads $\Pi(\cdot\mid D_A)=\mathsf U_{\ell_{D_A}}(\Pi)$. Adding log integrated likelihoods corresponds to composing updates:
\begin{equation}
\mathsf U_{\ell'}\{\mathsf U_\ell(\Pi)\}=\mathsf U_{\ell+\ell'}(\Pi),\label{eq:evidence-action-law}
\end{equation}
whenever the successive updates are well defined. This composition law, together with the commutativity and associativity of function addition, highlights three algebraic properties required for \emph{coherent modular Bayesian reanalysis}:
\begin{enumerate}
    \item \textbf{Subset Addition and Deletion:} Updating inference from $D_A$ to $D_{A\cup B}$, for disjoint $A,B$, or performing leave-one-group-out deletion $D_{A\setminus\{k\}}$, for $k\in A$, corresponds to adding or subtracting the relevant log integrated likelihoods:
    \begin{equation*}
    \Pi(\cdot\mid D_{A\cup B})=\mathsf U_{\ell_{D_B}}\{\mathsf U_{\ell_{D_A}}(\Pi)\},\qquad
    \Pi(\cdot\mid D_{A\setminus\{k\}})=\mathsf U_{-\ell_{D_k}}\{\mathsf U_{\ell_{D_A}}(\Pi)\}.
    \end{equation*}
    These operations require no revisiting of previously processed raw observations, provided that the relevant group contributions have been retained.
    \item \textbf{Associative Batch--Sequential Coherence:} Combining summaries of disjoint collections $D_A$ and $D_B$ yields the same hyperposterior as analyzing $D_{A\cup B}$ simultaneously in batch. More generally, for any partition $A=\bigsqcup_{r=1}^M A_r$, the accumulated contribution is $\ell_{D_A}=\sum_{r=1}^M\ell_{D_{A_r}}$, irrespective of the order or partition through which the evidence is assimilated. In distributed analysis, these contributions can be combined without pooling the raw records.
    \item \textbf{Hyperprior Modularity:} Replacing $\Pi$ with any other admissible hyperprior $\Pi'$ leaves the group contributions unchanged:
    \begin{equation}
    \Pi'(\cdot\mid D_A)=\mathsf U_{\ell_{D_A}}(\Pi').\label{eq:coherence-identities}
    \end{equation}
    No recomputation of the stored group log integrated likelihoods is required.
\end{enumerate}

These identities, verified in Appendix~\ref{app:algebra}, express exact reanalysis when the stored contributions are exact. Our notion of aggregation coherence is motivated by the subjectivist tradition \citep{definetti1937,savage1954}: for a fixed hyperprior and a fixed collection of groups, the posterior should be independent of the order and partition through which the evidence is assimilated. An analogous requirement underlies the coherent loss-based updating framework of \citet{bissiri2016general}.

\subsection{Quotient Space Representation and Necessity}
\label{sec:necessity}

Rather than specifying a reusable statistic in advance, we seek to characterize it through the invariances and composition law of Bayesian updating. Inspecting~\eqref{eq:subset-posterior} reveals a fundamental invariance: if $\ell_{D_j}(\eta)$ is shifted by any constant $a_j\in\R$ independent of $\eta$, the factor $\exp(\sum_{j\in A}a_j)$ cancels identically between numerator and denominator. The absolute level of the log integrated likelihood is therefore immaterial to hyperposterior reconstruction. What matters is the information invariant under these shifts, which is preserved when evidence from different groups is combined.

Let $\mathcal F(\Hcal)$ denote the vector space of real-valued measurable functions on $\Hcal$, and define the equivalence relation $h_1\sim h_2$ if and only if there exists $a\in\R$ such that $h_1(\eta)-h_2(\eta)=a$ for all $\eta\in\Hcal$. Denote the equivalence class of $h\in\mathcal F(\Hcal)$ by $[h]=\{h+a:a\in\R\}$, and let
\[
\Ecal=\mathcal F(\Hcal)/\R
\]
be the quotient vector space by the subspace of constant functions, with addition $[h_1]\oplus[h_2]=[h_1+h_2]$. Each group $D_j$ maps naturally to its equivalence class $[\ell_{D_j}]\in\Ecal$. The evidence of a collection is then $[\ell_{D_A}]=\bigoplus_{j\in A}[\ell_{D_j}]$. Since $\mathsf U_{\ell+a}=\mathsf U_\ell$, the update operator descends to the quotient, and the composition law~\eqref{eq:evidence-action-law} holds at the level of equivalence classes. In this sense, $\Ecal$ acts on hyperpriors wherever the relevant normalizers are finite. The following result establishes that the quotient removes precisely the information that is irrelevant to exact reanalysis, rather than merely providing one convenient representation.

\begin{theorem}[Minimal Sufficiency for Coherent Modular Reanalysis]
\label{thm:necessity}
Let $\mathcal D$ be a space of group datasets and their finite conditionally independent collections, with $m_D$ measurable and $0<m_D(\eta)<\infty$ on $\Hcal$ for every $D\in\mathcal D$. Write $\ell_D=\log m_D$, and allow all admissible hyperpriors, including the equal-weight priors on any two points of $\Hcal$.
\begin{enumerate}[leftmargin=*,label=\textup{(\roman*)}]
    \item \textbf{Sufficiency:} The mapping $D\mapsto[\ell_D]\in\Ecal$ permits exact posterior reconstruction. In particular, for any finite group collection $D_A$ and representatives $\tilde\ell_{D_j}\in[\ell_{D_j}]$,
    \[
    \Pi(\cdot\mid D_A)=\mathsf U_{\sum_{j\in A}\tilde\ell_{D_j}}(\Pi)
    \]
    for every admissible hyperprior $\Pi$.
    \item \textbf{Necessity and minimality:} Suppose that a reusable summary $T:\mathcal D\to\mathcal S$, taking values in an arbitrary space $\mathcal S$, admits a reconstruction rule $\mathcal B$ satisfying
    \begin{equation}
    \mathcal B\{\Pi,T(D)\}(\dd\eta)=\frac{m_D(\eta)\Pi(\dd\eta)}{\int_{\Hcal}m_D(u)\Pi(\dd u)}\label{eq:coherence-decoder}
    \end{equation}
    for every $D\in\mathcal D$ and every admissible $\Pi$. If $T(D)=T(D')$, then $[\ell_D]=[\ell_{D'}]$. Consequently, there exists a unique map $\psi:\operatorname{ran}(T)\to\Ecal$ such that
    \[
    \psi\{T(D)\}=[\ell_D],\qquad D\in\mathcal D.
    \]
    Conversely, the existence of such a map is sufficient for exact reconstruction.
    \item \textbf{Compatibility with aggregation:} If, in addition, reusable summaries merge through an operation $\boxplus$ satisfying $T(D_{A\cup B})=T(D_A)\boxplus T(D_B)$ for disjoint group collections, then
    \begin{equation}
    \psi\{T(D_A)\boxplus T(D_B)\}=\psi\{T(D_A)\}\oplus\psi\{T(D_B)\}.\label{eq:coherence-homomorphism}
    \end{equation}
\end{enumerate}
\end{theorem}

The proof is given in Appendix~\ref{app:algebra}. A reconstruction rule acting on a finite multiset of group-level summaries is covered by regarding that multiset as the summary of the collection. When the integrated likelihoods are continuous, the two-point priors can be replaced by a single common admissible prior with full support (see Appendix~\ref{app:algebra}).

Parts~(i) and~(ii) characterize the evidence map $D\mapsto[\ell_D]$ as the coarsest exact reusable summary, unique up to relabeling of its range, and part~(iii) shows that any merge operation on summaries is carried to addition in $\Ecal$. Thus, what an exact reusable summary must preserve is this additive quotient structure, not any particular representative. The argument for part~(ii) also shows that the action of $\Ecal$ on hyperpriors is faithful. This provides a posterior-reconstruction formulation of the likelihood equivalence underlying classical minimal sufficiency \citep{lehmann1950completeness} and is consistent with the likelihood principle \citep{birnbaum1962}. The family of evidence classes need not lie in a common finite-dimensional subspace of $\Ecal$. Section~\ref{sec:method} develops a finite-dimensional representation, exact when such a subspace suffices and otherwise approximate, that preserves additivity exactly while leaving the accuracy of posterior reconstruction to be studied separately.

\section{Methodology}\label{sec:method}

\subsection{Representation of the Group Log Integrated Likelihood}\label{sec:representation}

Evaluating the group integrated likelihood can require expensive model-specific integration. CAMEL approximates its logarithm while leaving the final Bayesian update explicit. Let $\varphi=(\varphi_1,\ldots,\varphi_K)^\top:\Hcal\to\R^K$ be a fixed collection of basis functions, also called a basis-function dictionary, and let $f_w$ be a fitted coefficient map from a group to $\R^K$. We also refer to this map as the encoder. Each group is mapped to a coefficient vector, the vectors are added, and Bayes' rule is applied once:
\begin{align}
c_j&=f_w(D_j)\in\R^K,\qquad \widehat\ell_{D_j}(\eta)=c_j^\top\varphi(\eta),\qquad \bar c=\sum_{j=1}^Jc_j,
\label{eq:encoder-evidence}\\
\widehat\Pi(\dd\eta\given D_{1:J})&=\frac{\exp\{\bar c^\top\varphi(\eta)\}\Pi(\dd\eta)}{\int\exp\{\bar c^\top\varphi(u)\}\Pi(\dd u)}.
\label{eq:caml-posterior}
\end{align}
This representation is exact, modulo additive constants, when each group log integrated likelihood satisfies $\ell_{D_j}(\eta)=e_j^\top\varphi(\eta)+a_j$ and the coefficient map returns $f_w(D_j)=e_j$, in which case \eqref{eq:caml-posterior} recovers the exact hyperposterior under any admissible hyperprior. Such exact finite-dimensional representations are model-dependent, as illustrated in Section~\ref{sec:matrix-normal}. More generally, under the conditions of Section~\ref{sec:estimand}, the population pairwise loss targets the coefficients of the $L^2(\nu_{\mathrm q})$ projection of $\ell_D$ onto the chosen basis with an unrestricted intercept (Lemma~\ref{lem:pairwise-pythagoras}), which the fitted coefficient map $f_w(D)$ learns to approximate. Thus, approximation error arises from both the finite-dimensional representation and coefficient learning, whereas aggregation of the resulting coefficients remains exact.
While additive aggregation requires no inverses,
the vector-space representation also permits
formal differences, allowing previously
assimilated group contributions to be removed
by subtraction.
To ensure that coefficient vectors uniquely identify log integrated likelihoods modulo additive constants, we assume that $\{1,\varphi_1,\ldots,\varphi_K\}$ is linearly independent on $\Hcal$.

The linear form in \eqref{eq:encoder-evidence} naturally follows from additivity and continuity. Theorem~\ref{thm:necessity} shows that an exact reusable summary determines the log integrated likelihood modulo constants, and that combining disjoint groups corresponds to addition in $\Ecal$. Suppose that the retained state is $c\in\R^K$ and that merging is ordinary vector addition. A continuous reconstruction map $\Psi:\R^K\to\Ecal$ compatible with this operation is additive and hence linear. Its values are therefore determined by the images of the standard basis vectors $e_k$. Choosing a representative function $\varphi_k$ for each $\Psi(e_k)$ yields $\Psi(c)=[\sum_k c_k\varphi_k]=[c^\top\varphi]$; Proposition~\ref{prop:linear-evidence-decoder} gives the formal statement.

This representation has a direct computational advantage at the analysis stage.
\eqref{eq:caml-posterior} is an exponential tilt of $\Pi$ determined by the $K$-dimensional coefficient vector $\bar c$. Once $\bar c$ is formed, posterior computation requires neither the original group data nor further evaluations of the typically large fitted network. Evaluating the accumulated log integrated likelihood depends on the number of basis functions $K$, independently of the number of groups $J$. When $\varphi$ has explicitly evaluable derivatives, gradients and Hessians follow directly from $\bar c$ and those derivatives. Thus, gradient-based samplers such as HMC can use the stored coefficients, basis functions, and hyperprior without revisiting the group data or differentiating through the fitted network.

\subsection{Target Function and Pairwise Loss}\label{sec:estimand}

The statistical target of training is the map $D\mapsto[\ell_D]$, the group log integrated likelihood modulo additive constants. For a fixed collection of basis functions whose centered Gram matrix under an evaluation distribution $\nu_{\mathrm q}$ on $\Hcal$ is nonsingular, the population minimizer of the pairwise risk below is the coefficient vector of the $L^2(\nu_{\mathrm q})$ projection of $\ell_D$ onto the linear span of those functions with an unrestricted intercept (see Lemma~\ref{lem:pairwise-pythagoras} for the precise statement). For the centered orthonormal Chebyshev basis used in Section~\ref{sec:spatial-gp}, this is the ordinary projection coefficient. When exact log integrated likelihood differences can be evaluated for simulated or observed training groups, pairwise regression removes the unknown additive constant:
\begin{equation}
\mathcal L_{\mathrm{pair}}(w)=\E_{D, \eta, \eta' }\left[\left\{f_w(D)^\top\bigl(\varphi(\eta)-\varphi(\eta')\bigr)-\bigl(\ell_D(\eta)-\ell_D(\eta')\bigr)\right\}^2\right],
\label{eq:pairwise-loss}
\end{equation}
where $D\sim \mathsf Q$ and $\eta,\eta'\overset{\mathrm{iid}}{\sim}\nu_{\mathrm q}$ are mutually independent and $\mathsf Q$ denotes the simulator distribution of a training group $D$.
Because the integrated likelihood function is not identified by its value at the generating parameter alone, each training group must be evaluated at multiple parameter values.

\subsection{Basis Functions, Coefficient Map, and Analysis}\label{sec:deployment}

The choice of basis functions controls both approximation and posterior sensitivity. Splines, orthogonal polynomials, radial basis functions, Fourier features, and model-specific log-normalizer terms are possible choices \citep[e.g.,][]{hastie2009elements,bishop2006pattern,trefethen2020}. In the Gaussian-process analysis of Section~\ref{sec:spatial-gp}, we use tensor Chebyshev polynomials because the group log integrated likelihood is analytic on a common complex neighborhood.

The coefficient map should inherit the symmetries of the group integrated likelihood. If the within-group likelihood is invariant under a relabeling of its observational units, marginalization over the local parameters preserves this symmetry, $m_{\pi D}(\eta)=m_D(\eta)$ for every permutation $\pi$, so the estimand $D\mapsto[\ell_D]$ is itself permutation invariant. This symmetry can be imposed on the coefficient map. Deep Sets use a permutation-invariant network of the form $\rho\{\sum_i\phi(z_i)\}$, where $z_i$ is the input vector for observation $i$ and $\phi$ and $\rho$ are fitted maps. A Set Transformer is a permutation-invariant attention-based network \citep{zaheer2017deepsets,lee2019settransformer}. Networks for sequences or graphs can be substituted when the within-group structure is temporal or relational, with the architecture chosen to respect the corresponding symmetries. For the spatial model, the coefficient map uses responses, locations, and covariates through $c_j=f_w(D_j)=f_w(Y_j,S_j,X_j)$, the relevant symmetry being simultaneous relabeling of the response, location, and covariate rows.

\begin{algorithm}[t]
\caption{CAMEL}
\label{alg:CAMEL}
\begin{algorithmic}[1]
\Require Groups $D_1,\ldots,D_J$, hyperprior $\Pi$, fitted coefficient map $f_w$, and basis functions $\varphi$.
\For{$j=1,\ldots,J$}
\State Compute $c_j\gets f_w(D_j)$.
\EndFor
\State Accumulate $\bar c\gets\sum_{j=1}^Jc_j$.
\State Form $\widehat\Pi(\dd\eta\given D_{1:J})\propto\exp\{\bar c^\top\varphi(\eta)\}\Pi(\dd\eta)$.
\State Sample or summarize $\eta$ by quadrature, MCMC, variational approximation, or a conditional normalizing flow given $\bar c$.
\If{local parameters are required}
\State Approximate each local marginal by mixing $p(\theta_j\given D_j,\eta)$ over $\widehat\Pi(\dd\eta\given D_{1:J})$.
\EndIf
\end{algorithmic}
\end{algorithm}

Under the original hierarchy,
\begin{equation}
p(\theta_j\given D_{1:J})=\int p(\theta_j\given D_j,\eta)\Pi(\dd\eta\given D_{1:J}).
\label{eq:local-recovery}
\end{equation}
CAMEL accordingly targets the hyperposterior, where information is pooled across groups, and retains the usual conditional calculation for each local parameter. This calculation may be analytic in conditionally tractable models or approximated separately. The downstream sampler in Algorithm~\ref{alg:CAMEL} is not the reusable object: the retained object is $(\bar c,\varphi)$, or the individual $c_j$ when subsequent group deletion or subset reanalysis as in Section~\ref{sec:coherence} is required.

\subsection{Comparison with Existing Neural Amortization Methods}
\label{sec:comparison-amortization}

Neural posterior estimation (NPE) learns a conditional posterior distribution under a specified reference prior \citep{papamakarios2016fast,greenberg2019apt,radev2020bayesflow}. For a group collection $D_A$, a fitted density $q_0(\eta\mid D_A)$ can be adapted to a replacement hyperprior with density $\pi$ through $q_\pi(\eta\mid D_A)\propto q_0(\eta\mid D_A)\pi(\eta)/\pi_0(\eta)$, subject to support and integrability conditions. With an exact reference posterior, Bayes' rule recovers the integrated likelihood up to scale as $m_{D_A}(\eta)\propto p(\eta\mid D_A,\Pi_0)/\pi_0(\eta)$, wherever $\pi_0(\eta)>0$. This means that NPE can be reweighted to a new hyperprior, but only through $q_0/\pi_0$, which breaks down wherever the new prior puts mass the old one did not. CAMEL’s learned object depends on no hyperprior, so there is nothing to reweight.
Likewise, a posterior network may use an additive summary of the groups, but additivity of its input summary does not by itself enforce the Bayesian factorization relating posteriors for disjoint group collections. 

Neural likelihood estimation (NLE) and neural ratio estimation (NRE) are more closely related to CAMEL because they retain a likelihood-level approximation and leave the final Bayesian update explicit \citep{papamakarios2019snl,hermans2020ratio}. In the present groupwise setting, a likelihood-to-marginal ratio estimator targets \begin{equation*} r_D(\eta)=\frac{m_D(\eta)}{\bar m_0(D)}, \qquad \bar m_0(D)=\int m_D(u)\Pi_0(\dd u). \end{equation*} Consequently, $\log r_D(\eta)=\ell_D(\eta)-\log\bar m_0(D)$, so the ideal log ratio represents the same element of $\Ecal$ as the group log integrated likelihood. When fitted at the group level, likelihood and ratio approximations can therefore be combined across conditionally independent groups and reused after group addition, deletion, or a change of hyperprior. Like groupwise NLE and NRE, CAMEL retains this likelihood-level updating structure; unlike generic neural likelihood or ratio estimators, it factors hyperparameter dependence through the common basis $\varphi$, with each group represented only by its coefficient vector.


For generic groupwise neural likelihood or ratio estimators, evaluating the aggregated contribution typically requires a parameter-dependent network evaluation for each retained group, even when group representations have been precomputed. CAMEL avoids these repeated evaluations by representing group log integrated likelihoods on a shared basis. This linear form is not merely a computational convenience: it follows necessarily when a continuous reconstruction map on $\mathbb{R}^K$ respects the additive structure of log integrated likelihoods modulo constants (Proposition~\ref{prop:linear-evidence-decoder}). With this representation, all group contributions reduce to a single coefficient vector $\bar c=\sum_{j=1}^Jc_j$. Subsequent evaluations require only the inner product $\bar c^\top\varphi(\eta)$, whose computational cost, for fixed $K$, is independent of the number of groups $J$. Table~\ref{tab:amortized_comparison} summarizes these comparisons.

\begin{table}[t]
\centering
\footnotesize
\setlength{\tabcolsep}{3pt}
\renewcommand{\arraystretch}{1.15}

\begin{tabularx}{\textwidth}{
@{}>{\raggedright\arraybackslash}p{2.6cm}
*{3}{>{\raggedright\arraybackslash}X}@{}
}
\toprule
\textbf{Property}
&
\textbf{NPE}
(e.g., BayesFlow)
&
\textbf{Groupwise NLE/NRE}
&
\textbf{CAMEL (proposed)}
\\
\midrule

\textbf{Learned target}
&
Posterior density
$q_0(\eta\mid D_{1:J})$
under a reference hyperprior $\pi_0$.
&
Groupwise likelihood
$\widehat m_{D_j}(\eta)$
or likelihood ratio
$\widehat r_{D_j}(\eta)$.
&
Groupwise log integrated likelihood
modulo additive constants,
$\widehat\ell_{D_j}(\eta)
=c_j^\top\varphi(\eta)$,
on a shared basis.
\\
\addlinespace

\textbf{Hyperprior revision}
&
Posterior reweighting by
$\pi(\eta)/\pi_0(\eta)$,
subject to support and
integrability conditions;
no retraining.
&
Apply the new hyperprior
to the fitted likelihood
or ratio contributions;
no retraining or re-encoding.
&
Apply the new hyperprior
to the aggregated
log integrated likelihood;
no retraining or re-encoding.
\\
\addlinespace

\textbf{Group addition/deletion}
&
$\mathcal O(S)$ update
when group summaries are additive;
extrapolation beyond trained
collection sizes is not guaranteed.
&
Add or remove a stored group
contribution; unchanged groups
need not be re-encoded.
&
$\mathcal O(K)$ vector update,
$\bar c\leftarrow\bar c\pm c_j$.
\\
\addlinespace

\textbf{Stored state after aggregation}
&
An $S$-dimensional summary
conditioning the posterior network;
additivity alone does not enforce
likelihood factorization.
&
$J$ groupwise contributions
or encodings, evaluated separately
at each new $\eta$.
&
A single $K$-dimensional vector
$\bar c$, whose size does not
grow with $J$.
\\
\addlinespace

\textbf{Evaluation at a new $\eta$}
&
$\mathcal O(C_{\rm post})$
for posterior-density evaluation;
direct sampling is typical.
&
$\mathcal O(JC_{\rm net})$
for conventional parameter-dependent
groupwise neural estimators.
&
$\mathcal O(K)$
for the inner product
$\bar c^\top\varphi(\eta)$.
\\
\addlinespace

\textbf{Gradient computation}
&
Not required for direct sampling;
density gradients can be obtained
through the posterior network.
&
Typically requires differentiation
through $J$ parameter-dependent
network evaluations.
&
$(D_\eta\varphi(\eta))^\top\bar c$;
no differentiation through
the fitted encoder.
\\

\bottomrule
\end{tabularx}
\caption{Comparison of representative amortized inference frameworks.}
\label{tab:amortized_comparison}
\end{table}

\subsection{Federated and Divide-and-Conquer Bayesian Inference}
\label{sec:federated-inference}

CAMEL naturally supports one-shot federated and divide-and-conquer Bayesian inference when data are distributed across conditionally independent clients or study centers. A common coefficient map $f_w$ is trained offline on simulated groups and deployed to participating clients without pooling their observed responses. Each client $j$ retains its local dataset $D_j=(G_j,Y_j)$, executes a single forward pass to compute $c_j=f_w(D_j) \in \mathbb{R}^K$, and transmits only this $K$-dimensional summary vector to a central server. The server aggregates the client summaries via $\bar c=\sum_{j=1}^J c_j$ and constructs the approximate hyperposterior
\[
\widehat{\Pi}(\dd\eta\mid D_{1:J})\propto\exp\{\bar c^\top\varphi(\eta)\}\Pi(\dd\eta).
\]
Subsequent evaluations of the joint log integrated likelihood and its gradients require $O(K)$ operations, completely independent of the number of clients $J$. Once global inference is complete, the server can broadcast hyperposterior draws back to individual clients, enabling each site to recover local marginal posteriors for its latent parameters $\theta_j$ via the conditional distributions in Section~\ref{sec:deployment} without ever exposing raw observations. As in centralized deployment, this workflow requires a simulator and training design distribution sufficiently representative of the client data-generating regimes.

While related to divide-and-conquer and federated Bayesian algorithms, CAMEL differs fundamentally in the mathematical object being combined. Existing approaches---including Wasserstein barycenters \citep*[e.g.,][]{srivastava2018wasserstein}, spatial meta-kriging \citep{guhaniyogi2018metakriging}, predictive stacking \citep{wakayama2024stacking,presicce2026stacking}, expectation propagation, and one-shot Laplace federation \citep{jonker2024federated}---operate in \emph{posterior space}, combining local posteriors, predictive distributions, or local mode-and-curvature approximations. Because each local posterior already incorporates a working prior, posterior-space aggregation suffers from three structural limitations: (i) combining local posteriors introduces prior double-counting that requires ad-hoc down-weighting or power corrections; (ii) when individual clients have small sample sizes $n_j$ or sparse designs that cannot identify all components of $\eta$ in isolation, local posteriors remain prior-dominated and local Gaussian curvature approximations become ill-conditioned; and (iii) revising the global hyperprior $\Pi$ may require additional prior corrections or recomputation of local approximations.

CAMEL instead federates in \emph{log-likelihood space}, where each client's contribution is independent of the hyperprior. These contributions can be combined without prior corrections and may jointly identify $\eta$ even when individual clients cannot. Once the server holds the individual coefficient vectors, hyperprior revisions and leave-one-site-out diagnostics require no further client-side computation or communication. New clients can be incorporated upon receipt of their coefficients. These updates are exact within the learned basis representation, while Section~\ref{sec:spatial-gp} quantifies how approximation errors propagate into global inference.

From a modeling and systems perspective, the additive factorization requires conditional independence across clients given $\eta$ and the observed designs $G_{1:J}$, but allows arbitrary heterogeneity across clients in sample sizes $n_j$, covariate or spatial designs, and within-group dependence structures (whereas the asymptotic guarantees of Theorem~\ref{thm:posterior-transfer} additionally assume identically distributed groups). Finally, because aggregation depends solely on the linear sum $\bar c=\sum_{j=1}^J c_j$, CAMEL interfaces directly with cryptographic secure aggregation protocols \citep{bonawitz2017secure} so that the central server observes only the aggregate $\bar c$ rather than individual client vectors $c_j$ (with site deletions handled via a fresh aggregation round when individual vectors are not retained). We note, however, that transmitting $c_j$ alone does not provide formal differential privacy guarantees without additional calibrated noise injection.

\section{Conjugate Matrix--Normal Random-Coefficient Regression:
An Exact Illustration}\label{sec:matrix-normal}\label{sec:normal-normal}

A matrix--normal random-coefficient model gives an exact illustration of the representation. Integrating out the group-specific coefficient matrix yields a closed-form group integrated likelihood whose logarithm has a common finite-dimensional basis expansion.

\subsection{The Local Model and Hyperprior}
Let $D_j=(G_j,Y_j)$, where
$G_j=(X_j,V_j,M_j)$, $Y_j\in\R^{n_j\times q}$, and
$X_j\in\R^{n_j\times p}$, with known positive-definite row covariances
$V_j$ and $M_j$. For
$\eta=(B,\Sigma)\in\R^{p\times q}\times\mathbb S_{++}^{q}$
and $\eta\sim\Pi$, consider
\begin{align}
Y_j\given\Theta_j,\Sigma,G_j
\sim\operatorname{MN}_{n_j,q}(X_j\Theta_j,V_j,\Sigma), \qquad
\Theta_j\given\eta,G_j \sim\operatorname{MN}_{p,q}(B,M_j,\Sigma).
\end{align}

\subsection{Exact Group Log Integrated Likelihood and Coefficients}
Integrating out $\Theta_j$ gives
\begin{equation}
Y_j\given B,\Sigma,G_j
\sim\operatorname{MN}_{n_j,q}(X_jB,R_j,\Sigma),
\qquad R_j=V_j+X_jM_jX_j^\top.
\label{eq:matrix-normal-marginal-model}
\end{equation}
Then, define the data-dependent matrices $S_{xx,j}=X_j^\top R_j^{-1}X_j,$
$S_{xy,j}=X_j^\top R_j^{-1}Y_j,$ and $S_{yy,j}=Y_j^\top R_j^{-1}Y_j.$ Expanding the quadratic term in the log integrated likelihood yields
\begin{equation}
\ell_{D_j}(\eta)=c_j^\top\varphi(\eta)+a_j,
\qquad
c_j=\begin{pmatrix}
n_j\\
\operatorname{svec}(S_{xx,j})\\
\operatorname{vec}(S_{xy,j})\\
\operatorname{svec}(S_{yy,j})
\end{pmatrix},
\quad
\varphi(B,\Sigma)=\begin{pmatrix}
-\frac12\log|\Sigma|\\
-\frac12\operatorname{svec}(B\Sigma^{-1}B^\top)\\
\operatorname{vec}(B\Sigma^{-1})\\
-\frac12\operatorname{svec}(\Sigma^{-1})
\end{pmatrix}.
\label{eq:matrix-normal-exact-log-evidence}
\end{equation}
Here $a_j=-n_jq\log(2\pi)/2-q\log|R_j|/2$ does not depend on
$\eta$, and $\operatorname{svec}$ denotes scaled half-vectorization
satisfying
$\operatorname{svec}(A)^\top\operatorname{svec}(C)
=\operatorname{tr}(A^\top C)$ for symmetric matrices.
If $f_w(D_j)=c_j$, the approximation error is zero modulo constants.
The dimension $K=1+p(p+1)/2+pq+q(q+1)/2$ remains fixed even when
$n_j$, $X_j$, $V_j$, and $M_j$ vary across groups.

For $J$ groups, the sum $\bar c=\sum_{j=1}^Jc_j$ gives $\sum_{j=1}^J\ell_{D_j}(\eta)=\bar c^\top\varphi(\eta)+\sum_{j=1}^Ja_j$, and the final term cancels in posterior normalization. Thus storing and summing the coefficients reproduces exact Bayesian updating for any admissible hyperprior. When the group log integrated likelihood does not lie in a common finite-dimensional span, CAMEL approximates it, for example with the Chebyshev basis in Section~\ref{sec:spatial-gp}.

See Appendix~\ref{app:matrix-normal-proof} for a proof and verification of the linear independence of $\{1,\varphi_1,\ldots,\varphi_K\}$.

\section{A Replicated Spatial Gaussian-Process Hierarchy: Example and Theory}\label{sec:spatial-gp}

\subsection{Asymptotics with an Increasing Number of Independent Fields}\label{sec:asymptotics}

Let group $j$ be one conditionally independent spatial field, meaning one realization of the spatial process, such as a subject-specific surface, study, monitoring campaign, or experimental plot. Different groups may have different locations, sample sizes, and covariate designs while sharing covariance hyperparameters. An arbitrary partition of one Gaussian-process realization does not produce independent groups when cross-block covariance remains; such blocks must instead be modeled jointly or through an approximation that retains their dependence.

The asymptotic index below is the number of independent fields $J$, not the within-field sample sizes. If $\theta_j\given\mu\sim N(\mu,\tau^2)$, $Y_{ji}\given\theta_j\sim N(\theta_j,\sigma^2)$, and $\mu\sim N(\mu_0,\sigma_0^2)$, there is no design, so $G_j=\varnothing$ and $D_j=Y_j$. Then
\begin{equation}
\operatorname{Var}(\mu\given D_{1:J})=\left[\sigma_0^{-2}+\sum_{j=1}^J\frac{1}{\tau^2+\sigma^2/n_j}\right]^{-1},
\label{eq:j-n-separation}
\end{equation}
which does not vanish as all $n_j\to\infty$ with $J$ fixed. Replication across independent fields is therefore what drives the $J^{-1/2}$ hyperparameter concentration studied below. We study asymptotics in the number $J$ of independent spatial replicates, with bounded within-field sample sizes. Infill or fixed-domain asymptotics instead concern increasingly dense observation of a single realization over a fixed spatial domain.

\subsection{Model and Standing Conditions}\label{sec:gp-model}

Write $D_j=(G_j,Y_j)$, where $G_j=(n_j,S_j,X_j)$ collects the observed design information for group $j$: $n_j$ is the number of observations, $S_j=(s_{j1},\ldots,s_{jn_j})\in(\R^q)^{n_j}$ lists the spatial sampling locations, and $X_j\in\R^{n_j\times p}$ is the covariate matrix.
We consider the replicated spatial Gaussian-process hierarchy
\begin{align}
Y_j\mid u_j,G_j,\eta &\sim N_{n_j}\left\{X_j\beta+u_j(S_j),e^{\xi_\tau}I_{n_j}\right\}, \label{eq:gp-hierarchy-observation}\\
u_j(\cdot)\mid\eta &\overset{\mathrm{ind}}{\sim}\operatorname{GP}\left(0,e^{\xi_u}r_{e^{\xi_\rho}}(\|\cdot-\cdot\|)\right),\qquad j=1,\ldots,J, \label{eq:gp-hierarchy-latent}\\
\eta &\sim \Pi,\qquad \eta=(\beta^\top,\vartheta^\top)^\top,\qquad \vartheta=(\xi_u,\xi_\rho,\xi_\tau)^\top, \label{eq:gp-hierarchy-prior}
\end{align}
with groups conditionally independent given $\eta$, where $u_j(S_j)=\{u_j(s_{j1}),\ldots,u_j(s_{jn_j})\}^\top$. The Mat\'ern smoothness is fixed at $\nu=3/2$, with $r_\rho(d)=(1+\sqrt3d/\rho)\exp(-\sqrt3d/\rho)$.
Integrating out the group-specific latent field $u_j$ gives
\begin{equation}
Y_j\mid G_j,\eta\sim N_{n_j}\{X_j\beta,K_\vartheta(S_j)\},\qquad K_\vartheta(S)=e^{\xi_u}R_{e^{\xi_\rho}}(S)+e^{\xi_\tau}I_n, \label{eq:gp-model}
\end{equation}
where $R_\rho(S)_{ab}=r_\rho(\|s_a-s_b\|)$ and $e^{\xi_\tau}$ is the independent-noise variance, often called the nugget variance. Thus the group integrated likelihood obtained after integrating out the local latent field is $m_{D_j}(\eta)=p(Y_j\mid G_j,\eta)$. For a generic group $D=(G,Y)$, its log integrated likelihood is
\begin{equation}
\ell_D(\eta)=\log m_D(\eta)=-\frac12\left[\{Y-X\beta\}^\top K_\vartheta(S)^{-1}\{Y-X\beta\}+\log|K_\vartheta(S)|+n\log(2\pi)\right].
\label{eq:gp-evidence}
\end{equation}
A Cholesky factorization evaluates $\ell_D(\eta)$ in $O(n^3)$ time. Throughout the theory, the Gaussian integrated likelihood and all training log integrated likelihood differences are evaluated exactly. Conventional hyperparameter MCMC repeats this calculation at proposed values of $\eta$; CAMEL moves the repeated function approximation to training and retains learned basis coefficients at the analysis stage.

For the statistical theory, let $G\sim Q_G$, where the design law $Q_G$ does not depend on $\eta$, draw $Y\given G\sim P_{\eta_0}(\cdot\given G)$, and set $D=(G,Y)$. Write $P_0(dD)=Q_G(dG)P_{\eta_0}(dY\given G)$ and let $\E_0$ denote expectation under $P_0$.

\begin{assumption}[Standing conditions]\label{ass:standing-conditions}
\begin{enumerate}[leftmargin=*,label=\textup{A\arabic*.}]
\item $\Theta\subset\R^{p+3}$ is compact and convex, with the true value $\eta_0$ in its interior.
\item The group size satisfies $n\le n_\star<\infty$, locations lie in a compact domain, $\sup_G\|X\|_{\mathrm{op}}<\infty$, and $\inf_{\eta\in\Theta}e^{\xi_\tau}>0$.
\item $\E_0\{X^\top K_{\vartheta_0}(S)^{-1}X\}\succeq\kappa_\beta I_p$ for some $\kappa_\beta>0$.
\item With positive design probability, a group contains two distinct positive pairwise distances.
\item The proper hyperprior $\Pi$ is supported on $\Theta$ and has a Lebesgue density that is continuous and positive near $\eta_0$.
\end{enumerate}
\end{assumption}

Conditions A1--A2 define a compact, uniformly regular parametric model: bounded field sizes and the positive nugget bound keep the covariance eigenvalues uniformly bounded above and away from zero. Conditions A3--A4 identify the regression and covariance parameters. Condition A5 is the local prior regularity required for the Bernstein--von Mises (BvM) limit; because the approximate log integrated likelihood is independent of the hyperprior used for analysis, a fixed replacement prior need only satisfy A5. These conditions are the standard and verifiable regular assumptions~\citep{vanderVaart1998,koers2026misspecified}, although A4 is tailored to the Matérn setting.

\subsection{Accumulated Score Control}\label{sec:score-control}

Let $D_1,\ldots,D_J\overset{\mathrm{iid}}{\sim}P_0$. These analysis groups are independent of all data used to construct the learner, and $\widehat\ell_J(D,\eta)$ denotes a continuously differentiable approximation to the group log integrated likelihood in the $J$th training regime. Define
\begin{align}
L_J(\eta)&=\sum_{j=1}^J\ell_{D_j}(\eta),\qquad
\widehat L_J(\eta)=\sum_{j=1}^J\widehat\ell_J(D_j,\eta),\notag\\
R_J(\eta)&=\widehat L_J(\eta)-L_J(\eta),\qquad
Z_J=\sup_{\eta\in\Theta}\left\|\frac{1}{\sqrt J}\sum_{j=1}^J\nabla_\eta\{\widehat\ell_J(D_j,\eta)-\ell_{D_j}(\eta)\}\right\|.
\label{eq:learned-score-condition}
\end{align}
Write $\Pi_J(\dd\eta)=\Pi(\dd\eta\given D_{1:J})$ and $\widehat\Pi_J(\dd\eta)=\widehat\Pi(\dd\eta\given D_{1:J})$ for the exact and approximate hyperposteriors. Their densities relative to $\Pi$ are proportional to $e^{L_J(\eta)}$ and $e^{\widehat L_J(\eta)}$, respectively, so their exact tilt identity is $\widehat\Pi_J(\dd\eta)=e^{R_J(\eta)}\Pi_J(\dd\eta)/\Pi_Je^{R_J}$.
Thus additive constants in $R_J$ are immaterial: posterior accuracy depends on variation of the accumulated residual, not its absolute level. By the mean value theorem, for every fixed $M<\infty$,
\begin{equation}
\sup_{\|h\|\le M}\left|R_J\left(\eta_0+\frac{h}{\sqrt J}\right)-R_J(\eta_0)\right|\le MZ_J.
\label{eq:local-residual-from-score}
\end{equation}
Hence $Z_J=o_P(1)$ makes the learned residual asymptotically flat on the $J^{-1/2}$ scale on which the exact hyperposterior concentrates. The same uniform score bound, together with compactness and the $O(J)$ separation of the exact likelihood away from $\eta_0$, prevents the residual from creating a spurious posterior mode away from $\eta_0$.

The condition $Z_J=o_P(1)$ reveals how one-group score errors accumulate. Conditional on the training and auxiliary data, systematic score bias is amplified by $\sqrt J$, whereas centered score error remains at its conditional standard-deviation scale. Proposition~\ref{prop:learned-score-certificate} gives a sufficient bound that separates conditional bias from centered sampling variation. It requires per-group score bias of order $o_P(J^{-1/2})$ and a centered empirical-process term that vanishes uniformly over $\Theta$; a fixed learner with persistent score error is generally insufficient for first-order posterior validity (Appendix~\ref{app:fixed-learner-ablation} illustrates this empirically).

All stochastic convergence below is under the joint law of the mutually independent training, auxiliary, and analysis samples. Write $T_J(\eta)=\sqrt J(\eta-\eta_0)$, $\Delta_J=J^{-1/2}\sum_{j=1}^J\nabla_\eta\ell_{D_j}(\eta_0)$, and let $I_0=\E_0\left[\nabla_\eta \ell_D(\eta_0)\nabla_\eta \ell_D(\eta_0)^\top\right]$ be the one-group Fisher information at $\eta_0$.

\subsection{Main Theorem: Posterior Equivalence and Verification}\label{sec:main-theorem}

As a training protocol, assume additionally that $\Theta$ is a compact hyperrectangle. Let
\[
   \mathcal D_T=\{D:\|Y\|_\infty\le T\}, \qquad Q_T=\mathsf Q(\,\cdot\given\mathcal D_T),
\]
where $\mathsf Q$ is the law of $D=(G,Y)$ generated by drawing $G\sim Q_G$ as in the analysis model and $\widetilde\eta\sim q_{\mathrm{sim}}$ independently, followed by $Y\mid G,\widetilde\eta\sim P_{\widetilde\eta}(\cdot\mid G)$. For the truncation level $t_J$ specified in Corollary~\ref{cor:explicit-training-rate}, draw $B_J^{\mathrm{tr}}=J$ accepted training groups independently from $Q_{t_J}$. Equivalently, generate candidate groups independently from the simulator mixture and retain them by rejection sampling until $B_J^{\mathrm{tr}}$ groups satisfying $\mathcal D_{t_J}$ have been accepted. Assume that the simulator parameter density is bounded below on $\Theta$.

Let $\widehat f_J$ be a measurable exact minimizer of the pairwise empirical risk, with evaluation pairs clustered by training group, over a bounded Deep Sets sieve. Inputs with fewer observations are padded to a common number of rows, with binary indicators distinguishing observed and padded rows. The risk uses Gaussian log integrated likelihood differences. The fitted coefficient rule is centered using $C_J\asymp \frac{J}{(\log J)^3}$ independent auxiliary groups from $P_0$ and the exact spectral-coefficient oracle in Assumption~\ref{ass:exact-coefficient-oracle}. The precise truncation level, sieve size, approximation tolerance, and admissible constants are specified in Corollary~\ref{cor:explicit-training-rate}.

\begin{theorem}[Asymptotic equivalence under accumulated score control]\label{thm:posterior-transfer}
Assume Conditions A1--A5 and let $Z_J$ be defined by \eqref{eq:learned-score-condition}.
\begin{enumerate}[leftmargin=*,label=\textup{(\roman*)}]
\item \textup{(Posterior equivalence.)} If $Z_J=o_P(1)$, then $I_0\succ0$ and
\begin{align}
\left\|\Pi_J\circ T_J^{-1}-N_{p+3}(I_0^{-1}\Delta_J,I_0^{-1})\right\|_{\TV}\longrightarrow0, \quad
\left\|\widehat\Pi_J\circ T_J^{-1}-N_{p+3}(I_0^{-1}\Delta_J,I_0^{-1})\right\|_{\TV}\longrightarrow0.
\label{eq:common-bvm}
\end{align}
Consequently, $\|\widehat\Pi_J-\Pi_J\|_{\TV}\to0$.
\item \textup{(Verification for the specified learning procedure.)} If, in addition, $\Theta$ is a compact hyperrectangle and the approximate log integrated likelihood is constructed under the training protocol above, with the remaining sequences chosen as in Corollary~\ref{cor:explicit-training-rate}, then the oracle-centered padded Deep Sets learner satisfies $Z_J=o_P(1)$. Consequently, all conclusions of part~\textup{(i)} hold for the resulting approximate hyperposterior.
\end{enumerate}
\end{theorem}

Part~\textup{(i)} is proved in Appendix~\ref{app:main-proof} and part~\textup{(ii)} in Appendix~\ref{app:end-to-end-proof}. Total variation contracts under Markov kernels, so the conclusion also propagates to any common posterior mixture or predictive distribution. For every sequence of Markov kernels $K_J$ from $\Theta$ to a possibly $J$-dependent predictive space,
\begin{align}
\left\|\int K_J(\eta,\cdot)\widehat\Pi_J(\dd\eta)-\int K_J(\eta,\cdot)\Pi_J(\dd\eta)\right\|_{\TV}
&\le\|\widehat\Pi_J-\Pi_J\|_{\TV}\longrightarrow0.
\label{eq:end-to-end-predictive-contraction}
\end{align}

Part~\textup{(i)} does not depend on the form of the coefficient estimator or on the chosen neural-network architecture. The two rescaled hyperposteriors share a Gaussian approximation with center $I_0^{-1}\Delta_J$ and covariance $I_0^{-1}$. Thus accumulated score control preserves first-order estimation and uncertainty quantification as well as concentration near $\eta_0$. Because the approximate log integrated likelihood and $Z_J$ do not involve the hyperprior used for analysis, the conclusion applies without retraining to any fixed alternative hyperprior satisfying A5.

\begin{remark}[First-order role of accumulated score control]\label{rem:first-order-score-control}
The condition $Z_J=o_P(1)$ is first-order rather than merely technical. Proposition~\ref{prop:score-discrepancy-shift} shows that, under a locally linear residual, a nonzero limit $b$ of the normalized accumulated score discrepancy at the true parameter shifts the BvM center by $I_0^{-1}b$, so the exact and approximate hyperposteriors remain separated in total variation. Figure~\ref{fig:score-shift} provides a finite-sample illustration of this center-shift mechanism.
\end{remark}

Part~\textup{(ii)} shows that accumulated score control is attainable by a concrete neural learner, with explicit rates for the basis, network size, and training sample, under an idealized construction using exact empirical-risk minimization and oracle centering (Assumption~\ref{ass:exact-coefficient-oracle}). Proposition~\ref{prop:learned-score-certificate} gives sufficient conditions on the conditional bias and variance of general coefficient estimators.

The BvM limit established above reflects the information gained through independent spatial replication. In classical fixed-domain asymptotics, increasingly dense observations of a single Mat\'ern realization generally do not permit separate consistent estimation of the process variance and range \citep{Zhang2004inconsistency}. Independent replication, by contrast, permits separate identification of the process variance, range, and nugget variance under our standing conditions. Our theory shows that this information is preserved under amortization: namely, when the accumulated score discrepancy vanishes, the CAMEL hyperposterior shares the same BvM limit on the $J^{-1/2}$ scale as the exact hyperposterior, with vanishing total-variation distance.


\section{Simulation Study}\label{sec:simulation-study}
We investigate whether CAMEL can recover the exact Gaussian-process hyperposterior when the group log integrated likelihood is approximated solely from pairwise log integrated likelihood differences as in~\eqref{eq:pairwise-loss}. The experiment is designed to examine the finite-sample phenomena predicted by Theorem~\ref{thm:posterior-transfer} with a practical model.

We consider the three-parameter version of the replicated Mat\'ern model in \eqref{eq:gp-model}--\eqref{eq:gp-evidence}. We fix $\beta=0$, the Mat\'ern smoothness at $\nu=3/2$, and the within-group sample size at $n=48$. The inferred parameter is $\eta=(\xi_u,\xi_\rho,\xi_\tau)=(\log\sigma_u^2,\log\rho,\log\tau^2)$, with true value $\eta_0=(0,\log0.25,\log0.10)$. We assign a uniform hyperprior in these log coordinates on
\[
\Theta=[\log0.25,\log4]\times[\log0.08,\log0.80]\times[\log0.02,\log0.50].
\]

We first generate $32$ spatial designs, denoted by $S^{(1)},\ldots,S^{(32)}$, by independently sampling $48$ locations uniformly on $[0,1]^2$ for each design. These location sets are fixed throughout the simulation. For each group, we independently select one of the $32$ designs with equal probability and generate a new Gaussian-process realization on the selected locations.

Training groups are generated as follows. For each training group $b=1,\ldots,B_{\mathrm{tr}}=2000J$, we independently draw a design index $R_b$ uniformly from $\{1,\ldots,32\}$ and set $S_b=S^{(R_b)}$. We then draw a generating parameter $\widetilde\eta_b$ uniformly from $\Theta$ and generate $Y_b\mid S_b,\widetilde\eta_b\sim N_{48}\{0,K_{\widetilde\eta_b}(S_b)\}$. The evaluation parameter values used in the pairwise loss~\eqref{eq:pairwise-loss} are sampled independently of $\widetilde\eta_b$.

Evaluation datasets are generated under the fixed truth $\eta_0$. For each simulated data sequence and each group $j=1,\ldots,J_{\max}$, we independently draw a design index $R_j$ uniformly from $\{1,\ldots,32\}$, set $S_j=S^{(R_j)}$, and generate $Y_j\mid S_j,\eta_0\sim N_{48}\{0,K_{\eta_0}(S_j)\}$. We set $J_{\max}=3000$, and the datasets for $J\in\{10,30,100,300,1000,3000\}$ are defined as nested prefixes of the same stream. We generate $40$ independent simulated data sequences.

We use the degree-$(7,7,7)$ tensor-Chebyshev basis, containing $K=511$ nonconstant terms, and a Set Transformer~\citep{lee2019settransformer} as in \citet{aiello2026spatial} to map each spatial group to its basis coefficients. The network is trained solely from the pairwise loss for log integrated likelihood differences in \eqref{eq:pairwise-loss}, using $Q=64$ evaluation parameter pairs per group. Then, we construct the approximate posterior $\widehat\Pi_J$ as in Section~\ref{sec:score-control}. Additional architecture and training details are provided in Appendix~\ref{app:simulation-details}. For each training size, we independently train three networks using independent simulated training samples, network initializations, minibatch orders, and streams of evaluation parameter pairs.
As a reference, the exact hyperposterior $\Pi_J$ is evaluated by three-dimensional numerical integration; numerical-stability checks are also provided in Appendix~\ref{app:simulation-details}.

Let $\mathcal N_J=N_3(I_0^{-1}\Delta_J,I_0^{-1})$ denote the BvM limit in \eqref{eq:common-bvm}. We evaluate
\begin{equation}
d_J^{\mathrm{EG}}:=\|\Pi_J\circ T_J^{-1}-\mathcal N_J\|_{\mathrm{TV}},\qquad d_J^{\mathrm{LG}}:=\|\widehat\Pi_J\circ T_J^{-1}-\mathcal N_J\|_{\mathrm{TV}},\qquad d_J^{\mathrm{LE}}:=\|\widehat\Pi_J-\Pi_J\|_{\mathrm{TV}}.\label{eq:simulation-tv-criteria}
\end{equation}
Our primary measure of posterior approximation error is the learned-to-exact distance $d_J^{\mathrm{LE}}$. This distinction is particularly important at small $J$, where a discrepancy from $\mathcal N_J$ may reflect finite-sample non-Gaussianity of the exact posterior rather than error in the approximate log integrated likelihood. For quantities involving a learned posterior, we report medians over three independent fits crossed with the same $40$ simulated data sequences. The exact-to-Gaussian distance is independent of the fit and is summarized over the $40$ sequences.

\begin{table}[t]
\centering
\begin{tabular}{lrrrrrr}
\toprule
& \multicolumn{6}{c}{$J$} \\
\cmidrule(lr){2-7}
& 10 & 30 & 100 & 300 & 1,000 & 3,000 \\
\midrule
$d_J^{\mathrm{EG}}$ & 0.1106 & 0.0546 & 0.0291 & 0.0176 & 0.0104 & 0.0050 \\
$d_J^{\mathrm{LE}}$ & 0.3852 & 0.3970 & 0.1311 & 0.0768 & 0.0946 & 0.0444 \\
$d_J^{\mathrm{LG}}$ & 0.3797 & 0.3965 & 0.1385 & 0.0812 & 0.0898 & 0.0434 \\
\bottomrule
\end{tabular}
\caption{Median total-variation distances for the pairwise Set Transformer under the training schedule $B_{\mathrm{tr}}(J)=2000J$. The learned-to-exact and learned-to-Gaussian distances, $d_J^{\mathrm{LE}}$ and $d_J^{\mathrm{LG}}$, pool three independent fits crossed with $40$ common simulated data sequences. The exact-to-Gaussian distance $d_J^{\mathrm{EG}}$ uses the $40$ fit-independent exact references.}
\label{tab:pure-pairwise-tv}
\end{table}

Table~\ref{tab:pure-pairwise-tv} confirms the first prediction. As $J$ grows from $10$ to $3000$, the exact hyperposterior approaches its BvM limit ($d_J^{\mathrm{EG}}$: $0.11\to0.005$), and the learned hyperposterior follows it: $d_J^{\mathrm{LE}}$ falls from $0.39$ to $0.044$, and at $J=3000$ the learned posterior is close both to the exact posterior and to the common Gaussian limit ($d_J^{\mathrm{LG}}=0.043$). The decline is not monotone: error rises between $J=10$ and $30$, and again between $J=300$ and $1000$. The second rise has a precise explanation. The Gaussian shift $d_J^{\mathrm{shift}}$ of Proposition~\ref{prop:score-discrepancy-shift}, computed from the accumulated score discrepancy at $\eta_0$, tracks the observed $d_J^{\mathrm{LE}}$ through this rise (Figure~\ref{fig:score-shift}); at $J=3000$ both medians round to $0.0444$. At moderate and large $J$, the score-shift approximation closely accounts for the observed posterior error. The same mechanism explains why training must scale with $J$: a network frozen at its $J=1000$ checkpoint becomes steadily less accurate as more groups are aggregated, with $d_J^{\mathrm{LE}}$ rising from $0.028$ at $J=10$ to $0.162$ at $J=3000$ (Appendix~\ref{app:fixed-learner-ablation}).

\section{Application to Agricultural Uniformity Trials}\label{sec:real-data}

Spatial variation in crop yields can substantially affect the precision of agricultural field experiments. Uniformity trials, in which a single variety is grown under uniform management, have long been used to characterize this within-field heterogeneity and its implications for the precision of different allocation schemes \citep{FairfieldSmith1938,BrewerMead1986}. We focus not on mean yield levels or treatment effects but on the spatial dependence structure of yield variation within fields. Following the spatial-process perspective of \citet{McCullaghClifford2006}, we use the inferred dependence structure to compare the precision of spatially paired and completely randomized allocations.

The application assesses whether field-specific CAMEL representations, once learned, can be reused without retraining. Each field is encoded once; its coefficient vector is then added or removed as the set of analyzed fields changes, and a change of hyperprior requires no re-encoding. We compare the resulting hyperposteriors with exact inference under the same working model for three kinds of reanalysis: field addition, leave-one-field-out deletion, and replacement of the hyperprior. We also examine whether the remaining approximation error materially affects the inferred relative precision of the two allocation schemes. 

\subsection{Data and Working Model}\label{sec:real-data-model}

\begin{figure}[t]
    \centering
    \includegraphics[width=\linewidth]{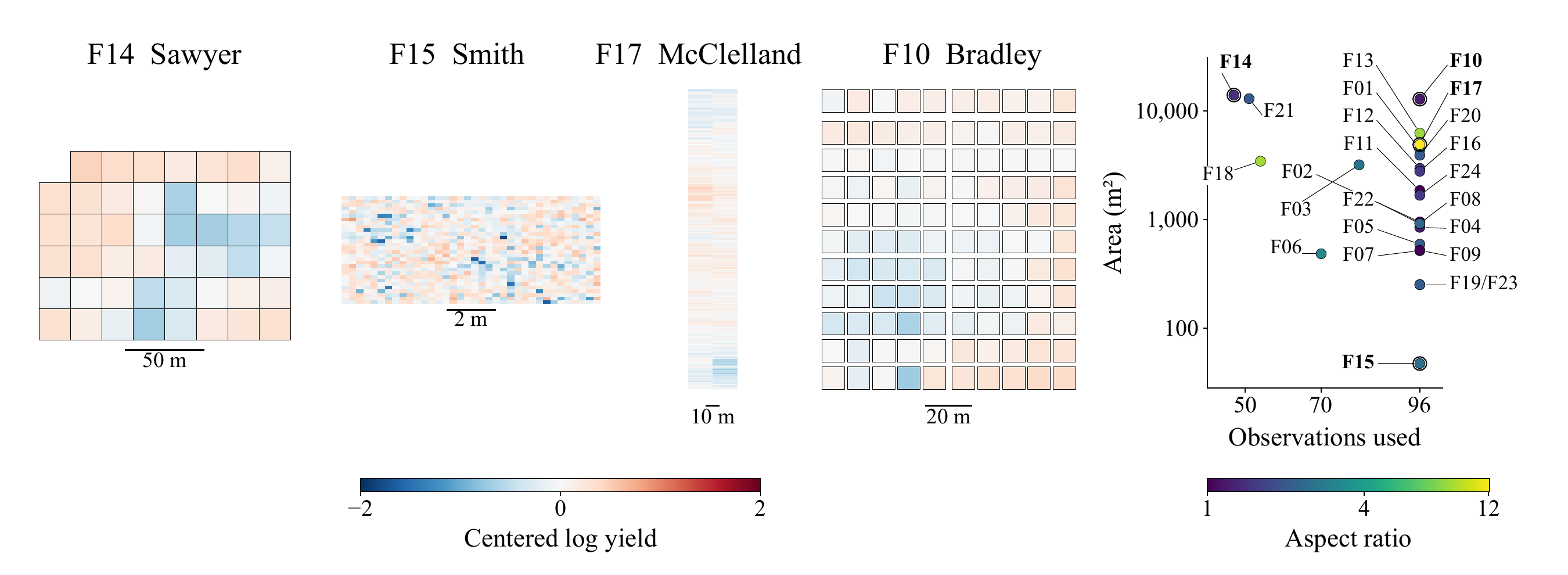}
    \caption{Agricultural uniformity trials used in the application. Left: centered log yields for four representative fields, illustrating variation in spatial layout, resolution, and within-field spatial pattern. Right: heterogeneity across the $24$ retained fields in the number of observations, physical area, and aspect ratio. Each field is treated as one group in the hierarchical analysis. Field codes are listed in Table~\ref{tab:app-field-provenance}.}
    \label{fig:real-data-overview}
\end{figure}

We considered $30$ field-level datasets from the \texttt{agridat} collection \citep{WrightAgridat}. Six fields were used while developing the experimental setup, and the remaining $24$ fields were used for the final empirical analysis. The $24$ analyzed fields comprise $2{,}126$ observations, with at most $96$ observations retained per field. The fields differ substantially in physical extent, plot layout, and the number of retained observations (Figure~\ref{fig:real-data-overview}). Each field constitutes one group. Fields are treated as conditionally independent given shared spatial parameters, while dependence among observations within each field is modeled explicitly.

The fields differ in crop, and hence in yield level and variability, so we pool only the shape of within-field spatial dependence. Let $z_j=\log y_j$ denote the vector of log yields for field $j$, and let $\bar z_j=n_j^{-1}\mathbf{1}^{\mathsf T}z_j$. Adapting the standardized-residual construction of \citet{McCullaghClifford2006}, we retain only the normalized residual direction
\begin{equation*}
r_j=\frac{z_j-\bar z_j\mathbf{1}}{\|z_j-\bar z_j\mathbf{1}\|_2},
\end{equation*}
which removes the field-specific mean level and overall amplitude. We model $r_j$ as the direction of a Gaussian vector projected onto the contrast subspace, the subspace orthogonal to the constant vector. In an orthonormal basis for that subspace, this is the angular central Gaussian distribution \citep{Tyler1987}.

Write $G_j=(n_j,S_j)$, where $S_j$ contains the retained spatial locations in meters, and let $R_\rho(S_j)$ denote the Mat\'ern-$3/2$ correlation matrix with distance scale $\rho$, defined through $r_\rho$ in Section~\ref{sec:gp-model}. The shared parameter is $\eta=(\log\rho,\log\lambda)$, where $\lambda$ is the nugget-to-spatial variance ratio. We specify the distribution of $r_j$ through
\begin{equation}
W_j\mid G_j,\eta\sim N_{n_j}\!\left(0,R_\rho(S_j)+\lambda I_{n_j}\right),\qquad r_j\overset{d}{=}\frac{P_jW_j}{\|P_jW_j\|_2},\qquad P_j=I_{n_j}-\frac{\mathbf{1}\mathbf{1}^{\mathsf T}}{n_j},
\label{eq:field-angular-model}
\end{equation}
with the vectors $W_j$ conditionally independent across fields. The likelihood is therefore the angular density of the normalized direction, not a Gaussian density evaluated at $r_j$. In this application, $m_{D_j}(\eta)$ is the angular likelihood $p(r_j\mid G_j,\eta)$; field-specific mean level and overall amplitude are removed by the transformation to $r_j$. For $D_j=(G_j,r_j)$, we write $\ell_{D_j}(\eta)=\log p(r_j\mid G_j,\eta)$; its closed form is given in \eqref{eq:app-field-angular-evidence}.

The baseline hyperprior is uniform in $\eta$ over $\mathcal H=[\log0.5,\log300]\times[\log0.02,\log20]$. Three alternatives on the same support favor smaller distance scales, larger distance scales, and larger nugget ratios, respectively (Table~\ref{tab:app-field-priors}). For any field subset $A$ and hyperprior density $\pi$ on $\mathcal H$, the reference hyperposterior is
\begin{equation}
\Pi_A(\mathrm{d}\eta)\propto\pi(\eta)\exp\!\left\{\sum_{j\in A}\ell_{D_j}(\eta)\right\}\mathrm{d}\eta,
\label{eq:field-exact-posterior}
\end{equation}
which we evaluate by two-dimensional Gauss--Legendre quadrature using the exact angular log integrated likelihood.

\subsection{Training the Coefficient Map}\label{sec:real-data-training}

CAMEL is trained on simulated normalized residual vectors from \eqref{eq:field-angular-model}. Training layouts are drawn from a $30$-record catalog containing the $24$ layouts used in the empirical analysis together with six additional field layouts included to broaden the training design distribution. Generating parameters are drawn uniformly over $\mathcal H$. Training proceeds in two stages. The first stage uses the catalog layouts unchanged. The second continues training with a mixture of unchanged layouts, layouts with randomly perturbed locations, and layouts with randomly removed observations; simulated responses are centered and normalized after thinning (Appendix~\ref{app:real-data-training}).

A Set Transformer \citep{lee2019settransformer} maps each group $D_j=(G_j,r_j)$ to a coefficient vector $c_j=f_w(D_j)\in\R^{440}$ for the degree-$20$ tensor-Chebyshev basis in $\eta$, which has $21^2-1=440$ nonconstant terms. The network is trained only with the pairwise loss \eqref{eq:pairwise-loss}, whose targets are exact angular log integrated likelihood differences for simulated responses; neither observed yields nor posterior samples enter training. We train three networks independently, retain all three, and hold them fixed thereafter. For any field subset $A$, the approximate log integrated likelihood is $(\sum_{j\in A}c_j)^{\mathsf T}\varphi(\eta)$.

\subsection{Full-Data Inference and Relative Precision}\label{sec:real-data-inference}

Pooling all $24$ fields under the baseline hyperprior yields an exact posterior median distance scale of $\rho=26.1\,\mathrm{m}$, with $95\%$ credible interval $[20.4,34.3]\,\mathrm{m}$, and a median nugget-to-spatial variance ratio of $\lambda=0.375$, with $95\%$ credible interval $[0.255,0.531]$. The three CAMEL fits give posterior medians of $25.7$--$25.8\,\mathrm{m}$ for $\rho$ and $0.376$--$0.382$ for $\lambda$, with total-variation distances of $0.048$--$0.058$ from the exact joint hyperposterior.

To connect spatial inference to experimental design, consider a hypothetical balanced two-treatment experiment on a fixed, even-sized set of plots in a target field $j$. We compare complete randomization with randomization within spatial pairs, which are formed from plot locations alone and receive one plot of each treatment. For fixed $\eta$, let $v_{\mathrm{CR},j}(\eta)$ and $v_{\mathrm{PAIR},j}(\eta)$ denote the randomization variances of the difference in mean log yields under the two schemes, averaged over field realizations. Both variances are proportional to a common field-specific variance scale, which cancels in the relative precision of paired allocation,
\begin{equation}
\mathrm{RE}_j(\eta)=\frac{v_{\mathrm{CR},j}(\eta)}{v_{\mathrm{PAIR},j}(\eta)},\qquad g_j(\eta)=\log\mathrm{RE}_j(\eta).
\label{eq:field-relative-precision}
\end{equation}
Values $\mathrm{RE}_j(\eta)>1$ indicate lower variance under paired allocation, and $\mathrm{RE}_j$ depends on the covariance shape inferred by the angular model rather than on absolute yield variability. We propagate hyperposterior uncertainty through $\mathrm{RE}_j$, holding the target plot set and pairing fixed across analyses (Appendix~\ref{app:field-relative-precision}). 

We report results for the Iyer wheat field as the reference layout for the reuse analyses; the accuracy summaries in Table~\ref{tab:field-reuse} include all $24$ target layouts. Pooling all $24$ fields under the baseline hyperprior, the exact posterior median of $\mathrm{RE}_j$ is $2.59$, with $95\%$ credible interval $[2.20,3.11]$. Under the working model, the randomization variance under complete randomization is thus estimated to be about $2.6$ times that under spatially paired allocation for this layout. The three CAMEL fits reproduce this inference: their posterior means of $g_j$ differ from the exact value by at most $0.011$, equivalent to at most a $1.1\%$ discrepancy on the $\exp\{\E(g_j\mid D)\}$ scale (Table~\ref{tab:field-reuse}, first row).

\begin{table}[t]
\centering
\small
\begin{tabular}{@{}lrrrr@{}}
\toprule
Analysis & Fields & Settings & Maximum TV & Maximum mean-$g_j$ error \\
\midrule
Full field set & $24$ & $4$ & $0.0582$ & $0.0108$ \\
Nested field subsets & $4,8$ & $8$ & $0.0331$ & $0.0113$ \\
Leave-one-field-out & $23$ & $96$ & $0.1185$ & $0.0240$ \\
\bottomrule
\end{tabular}
\caption{Agreement between CAMEL and exact inference across reanalyses with fixed coefficient maps. Each setting is a field subset combined with one of the four hyperpriors; the counts refer to overlapping reanalysis settings for the same data. All three coefficient maps are evaluated in each setting, and maxima are taken over the settings in each row and the three maps. The final column is the absolute difference between CAMEL and exact posterior means of $g_j=\log\mathrm{RE}_j$, maximized additionally over all $24$ fields as target layouts.}
\label{tab:field-reuse}
\end{table}

\subsection{Reuse under Changes to the Hyperprior and Field Set}\label{sec:real-data-reuse}

\begin{figure}[t]
\centering
\includegraphics[width=0.95\linewidth]{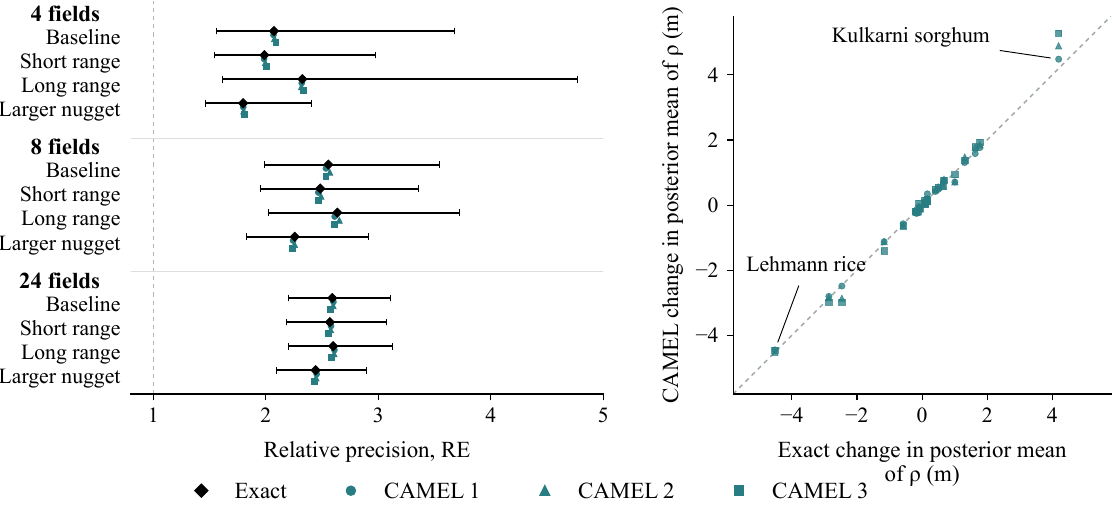}
\caption{Reusable inference under changes to the hyperprior and field set. Left: posterior inference for the relative precision $\mathrm{RE}$ at the reference layout, using nested subsets of $4$, $8$, and $24$ fields under four hyperpriors. Black diamonds and intervals denote exact posterior medians and $95\%$ credible intervals; colored symbols denote posterior medians from the three CAMEL coefficient maps. Right: leave-one-field-out changes in the posterior mean of the distance scale $\rho$ under the baseline hyperprior. Each point compares the exact change with the corresponding CAMEL change; the dashed line denotes equality.}
\label{fig:field-reuse}
\end{figure}

We next reanalyze the data after changing the hyperprior and the set of fields, keeping the reference layout and its pairing fixed. We use nested subsets consisting of the first $4$ and first $8$ fields listed in Table~\ref{tab:app-field-provenance}. Each subset, together with the full set of $24$ fields, is analyzed under the baseline hyperprior and the three alternatives. Across the four hyperpriors, the exact posterior median of $\mathrm{RE}_j$ ranges from $1.80$ to $2.33$ with $4$ fields, from $2.26$ to $2.64$ with $8$ fields, and from $2.44$ to $2.60$ with all $24$ fields (Figure~\ref{fig:field-reuse}, left). Sensitivity to the hyperprior thus decreases as fields are added, while the inferred relative precision also shifts. CAMEL carries out all of these analyses from the same stored coefficients: adding fields updates their sum, and replacing the hyperprior leaves the sum unchanged.

To assess the influence of individual fields, we delete one field at a time. Omitting field $j$ replaces the stored aggregate $\bar c=\sum_{k=1}^{24}c_k$ by $\bar c-c_j$, without retraining or re-encoding the remaining fields. Under the baseline hyperprior, exact inference shows that omitting the Lehmann rice field decreases the posterior mean of $\rho$ by $4.52\,\mathrm{m}$, whereas omitting the Kulkarni sorghum field increases it by $4.20\,\mathrm{m}$. CAMEL closely reproduces the signed changes across all $24$ fields (Figure~\ref{fig:field-reuse}, right). Under the baseline hyperprior, all three coefficient maps identify the same five most influential fields as exact inference, with influence measured by the Mahalanobis magnitude of the change in the posterior mean of $\eta$ (Appendix~\ref{app:field-relative-precision}).

Table~\ref{tab:field-reuse} summarizes agreement with exact inference over all $108$ reanalysis settings. The largest total-variation distance, $0.1185$, occurs among the leave-one-field-out analyses. The largest error in the posterior mean of $g_j$, taken over all $24$ target layouts, is $0.0240$, a factor of about $e^{0.024}\approx1.024$ after exponentiating the posterior mean of $g_j$.

\subsection{Leave-One-Field-Out Prediction}\label{sec:real-data-prediction}

As a predictive check, we withhold each field's responses and predict, for a new realization at the same layout, the log ratio $T_j$ of the randomization variances under complete and paired allocation. Unlike $g_j(\eta)$, which is the log ratio of variances averaged over field realizations at fixed $\eta$, $T_j$ is computed from a single realization and therefore varies across realizations. Its predictive distribution combines the leave-one-field-out hyperposterior with the conditional field model. Exact inference and CAMEL use the same conditional simulation and differ only in the hyperposterior.

Under the baseline hyperprior, the mean continuous ranked probability score over the $24$ fields is $0.2696$ for exact inference and $0.2712$--$0.2716$ for the three CAMEL fits. The $95\%$ predictive intervals contain the observed statistic for $20$ of the $24$ fields, both under exact inference and under each CAMEL fit. Replacing the exact hyperposterior by CAMEL thus has little effect on this predictive assessment. The predictive calculation is described in Appendix~\ref{app:field-prediction}.

\subsection{Generalization to Modified Observation Layouts}\label{sec:real-data-layouts}

Fields added after training may have layouts that differ from those seen during training, for example because plots are missing or locations are recorded differently. We therefore evaluate CAMEL on fresh simulations at versions of the catalog layouts with randomly perturbed locations or randomly removed observations. These evaluations use the same types of layout modification as the second training stage, with fixed perturbation magnitudes and thinning rates (Appendix~\ref{app:design-transfer}). Responses follow the angular model at each modified design, and every modified group is encoded without retraining.

To isolate the contribution of layout variation in training, we compare the coefficient maps used above with continuations trained only on the original catalog layouts. For each training run, the two continuations start from the same network and receive the same numbers of additional updates and training examples, with the same architecture and pairwise objective; they differ only in the layouts used for the additional training. For $J=24$, we compute for each run the median total-variation distance over the simulated datasets and the four hyperpriors; the ranges below are across the three runs. Training with layout variation reduces this median from $0.064$--$0.072$ to $0.032$--$0.037$ under location perturbation, and from $0.532$--$0.669$ to $0.059$--$0.075$ under thinning. On unchanged catalog layouts, the corresponding medians increase slightly from $0.021$--$0.025$ to $0.029$--$0.030$. The nearly order-of-magnitude reduction in total-variation distance under thinning demonstrates substantially improved reuse accuracy on incomplete observation layouts. The augmentation laws and the comparison are supplied in Appendix~\ref{app:real-data-training} and Appendix~\ref{app:design-transfer}, respectively.

\subsection{Comparison with Other Amortized Methods}\label{sec:real-data-comparison}

We compare CAMEL with two amortized alternatives trained on simulations from the same angular model, including variation in observation designs: group-wise neural ratio estimation (NRE; \citealp{hermans2020ratio}), implemented in \texttt{sbi}, and neural posterior estimation (NPE), implemented in BayesFlow \citep{radev2020bayesflow}. Group-wise NRE estimates, for each field, the ratio of the conditional field likelihood to the field density averaged over the training prior, and adds the resulting log ratios across fields. NPE directly approximates the hyperposterior given the collection of fields. We consider two NRE variants, one with continued training and one with a wider classification network. For NPE, we train across varying numbers of fields and retain the model after additional training. Each configuration is trained three times independently.

Table~\ref{tab:field-amortized-comparison} compares full-data accuracy under the baseline hyperprior. CAMEL is closest to the exact hyperposterior, with total-variation distances of $0.048$--$0.058$ against $0.249$--$0.493$ for the comparators. CAMEL is also closest in simulations with unchanged, perturbed, and thinned layouts (Table~\ref{tab:app-field-amortized-simulation}).

The comparison shows what the design buys: when the integrated likelihood can be evaluated during training, CAMEL turns a one-time cost into accuracy that every later analysis inherits. It assesses the combined effect of representation and training information, since CAMEL uses exact log integrated likelihood differences as additional supervision, whereas NRE uses classification labels for joint versus independent parameter--field pairs and NPE uses generating parameters for simulated field collections (Appendix~\ref{app:computational-cost}).

\begin{table}[t]\centering\begin{tabular}{@{}lcccc@{}}
\toprule
& CAMEL & NRE-C & NRE-W & BayesFlow \\
\midrule
Joint TV & $0.048$--$0.058$ & $0.350$--$0.493$ & $0.249$--$0.410$ & $0.415$--$0.445$ \\
\bottomrule
\end{tabular}
\caption{Full-data posterior accuracy under the baseline hyperprior. Total variation is measured against the exact angular hyperposterior using all $24$ fields. Entries give the range across the three independently trained runs for each method. NRE-C denotes the continued-training NRE, NRE-W the NRE with wider final classification layers, and BayesFlow the NPE selected after continuation.}
\label{tab:field-amortized-comparison}
\end{table}

\section{Discussion}
\label{sec:discussion}

CAMEL reframes amortized Bayesian inference around a minimal, additive summary of group-level evidence, turning dynamic data recombination, leave-one-group-out diagnostics, hyperprior sensitivity analysis, and one-shot federated synthesis into $O(K)$ vector arithmetic. Two invariances organize the method, and both are removed before any learning takes place: additive constants on the function side, which the pairwise loss \eqref{eq:pairwise-loss} quotients out, and relabelings of observational units on the data side, which the permutation-invariant architecture quotients out. The agricultural application adds a third, invariance to field-specific location and scale, removed by passing to the normalized residual direction $r_j$. In each case the learner is asked only for what is invariant. 

Several methodological and theoretical directions merit further investigation. First, our basis representation relies on a shared dictionary $\varphi(\eta)$ of dimension $K$. While tensor-product Chebyshev polynomials provide spectral convergence for smooth, low-to-moderate-dimensional hyperparameters, scaling to high-dimensional hyperparameter spaces will benefit from adaptive or sparse basis constructions, such as low-rank tensor decompositions, neural basis dictionaries learned jointly with the encoder, or hierarchical parameterizations that separate shared global parameters from partially pooled subgroups. Second, our theoretical and empirical developments assume conditional independence across groups given $\eta$ and $G_j$. Extending CAMEL to settings with overlapping groups, crossed random effects, or weak inter-group spatial dependence---for instance, by encoding local neighborhoods together with boundary-correction terms---would broaden applicability to large-scale spatial partitioning problems. Third, like all simulation-based amortized methods, CAMEL depends on a training simulator and design distribution that cover the plausible data-generating regimes. As demonstrated in Section~\ref{sec:real-data-layouts}, augmenting training designs with perturbed locations and thinned observations substantially improves out-of-sample generalization; developing formal out-of-distribution diagnostics based on the learned coefficient vectors $c_j$ would provide valuable safeguards in applied workflows. Finally, integrating formal differential privacy mechanisms into the local encoding map $f_w(D_j)$ offers a promising avenue for privacy-guaranteed federated hierarchical inference.

\section*{Acknowledgments}
\noindent Tomoya Wakayama was partially supported by JSPS KAKENHI (26K21188) and RIKEN Incentive Research Project. Sudipto Banerjee was supported, in part, by research grants R01ES030210 and R01ES027027 from the National Institute of Environmental Health Sciences (NIEHS), research grant R01GM148761 from the National Institute of General Medical Science (NIGMS) and DMS-2113778 from the Division of Mathematical Sciences (DMS) of the National Science Foundation.

\section*{Code Availability}
\noindent The Lean~4 formalization, its verification records, and the Python code for reproducing the experiments are available in our
\href{https://github.com/TomWaka/Coherent-Amortized-Evidence-Synthesis-for-Hierarchical-Bayesian-Models}{GitHub repository}.

\appendix

\section{Notation}

Throughout, all vectors are column vectors. For a vector $x$ and a matrix
$A$, define $\|x\|=(x^\top x)^{1/2}$,
$\|A\|_{\mathrm{op}}=\sup_{\|x\|=1}\|Ax\|$, and
$\|A\|_F=\{\operatorname{tr}(A^\top A)\}^{1/2}$. For a symmetric matrix
$A$, $\lambda_{\min}(A)$ and $\lambda_{\max}(A)$ denote its smallest and
largest eigenvalues, respectively. We write $A\succeq B$ if
$x^\top(A-B)x\ge0$ for every $x$, let $I_d$ denote the $d\times d$
identity matrix, and let $1_{\mathcal A}$ denote the indicator of an event
$\mathcal A$. The symbol $C$, possibly with subscripts, denotes a finite
positive constant whose value may change from line to line.

For a probability measure $P$ and a $P$-integrable function $f$, write
$Pf=\int f\,\dd P$. For a measurable map $T$, the pushforward measure
$P\circ T^{-1}$ is defined by
$(P\circ T^{-1})(B)=P\{T^{-1}(B)\}$. For probability measures $P$ and
$Q$, define $\|P-Q\|_{\TV}=\sup_B|P(B)-Q(B)|$ and
$\KL(P,Q)=\int\log(dP/dQ)\,\dd P$ when $P\ll Q$, with
$\KL(P,Q)=+\infty$ otherwise. We write $N_d(\mu,\Sigma)$ for the
$d$-variate Gaussian distribution with mean $\mu$ and covariance matrix
$\Sigma$. The symbols $\rightsquigarrow$, $o_P(1)$, and $O_P(1)$ denote convergence
in distribution, convergence to zero in probability, and stochastic
boundedness, respectively. For positive sequences $a_J$ and $b_J$, write
$a_J\lesssim b_J$ if $a_J\le Cb_J$, and $a_J\asymp b_J$ if both
$a_J\lesssim b_J$ and $b_J\lesssim a_J$.
For iid observations $D_1,\ldots,D_J\sim P_0$, define the empirical measure
$\mathbb P_Jf=J^{-1}\sum_{j=1}^Jf(D_j)$ and the empirical process
$\mathbb G_Jf=\sqrt J\{\mathbb P_Jf-\E_0 f(D)\}
=J^{-1/2}\sum_{j=1}^J\{f(D_j)-\E_0 f(D)\}$.

\section{Posterior Updating and Identification of Reusable Summaries}\label{app:algebra}\label{sec:appendix}

\begin{proof}[Verification of the integrated likelihood identities]
Integrating out the local parameters and using conditional independence gives $m_{D_A}(\eta)=p(Y_A\given G_A,\eta)=\prod_{j\in A}m_{D_j}(\eta)$. Bayes' rule yields~\eqref{eq:subset-posterior}. Applying~\eqref{eq:evidence-action} twice gives
\[
\mathsf U_{\ell'}\{\mathsf U_\ell(\Pi)\}(\dd\eta)=\frac{e^{\ell'(\eta)}e^{\ell(\eta)}\Pi(\dd\eta)}{\int_{\Hcal}e^{\ell'(u)}e^{\ell(u)}\Pi(\dd u)},
\]
because the first-stage normalizer cancels. This proves~\eqref{eq:evidence-action-law} whenever the successive updates are defined. Taking $\ell=\ell_{D_A}$ and $\ell'=\ell_{D_B}$ gives addition of disjoint groups. For $k\in A$, taking $\ell'=-\ell_{D_k}$ gives deletion, because the second-stage normalizer is the ratio of the positive finite normalizers for $D_{A\setminus\{k\}}$ and $D_A$. Replacing $\Pi$ by $\Pi'$ proves~\eqref{eq:coherence-identities}. The remaining claims follow from commutativity and associativity of function addition.
\end{proof}

\begin{proof}[Proof of Theorem~\ref{thm:necessity}]
For part~\textup{(i)}, replacing each $\ell_{D_j}$ by $\tilde\ell_{D_j}=\ell_{D_j}+a_j$ multiplies both the numerator and the denominator of~\eqref{eq:subset-posterior} by $\exp(\sum_{j\in A}a_j)$. Thus the normalized posterior is unchanged and the equivalence classes suffice for exact reconstruction.

For part~\textup{(ii)}, suppose $T(D)=T(D')$. By~\eqref{eq:coherence-decoder}, the posteriors under $D$ and $D'$ must agree for every common admissible hyperprior. Fix any two distinct points $\eta_1,\eta_2\in\Hcal$ and take $\Pi=(\delta_{\eta_1}+\delta_{\eta_2})/2$. This prior is admissible because the likelihoods are positive and finite at both points. Comparing the posterior odds at these two points gives
\[
\frac{m_D(\eta_1)}{m_D(\eta_2)}=\frac{m_{D'}(\eta_1)}{m_{D'}(\eta_2)}.
\]
Taking logarithms and using the arbitrariness of $\eta_1,\eta_2$ shows that $\ell_D-\ell_{D'}$ is constant on $\Hcal$. If $\Hcal$ is a singleton the same conclusion is immediate. Hence $\psi\{T(D)\}=[\ell_D]$ is well defined. The map is unique on $\operatorname{ran}(T)$ because every element of the range equals $T(D)$ for some $D$. Conversely, if such a map exists, applying the update operator to a representative of $\psi\{T(D)\}$ yields the exact posterior by part~\textup{(i)}. The same two-point argument, applied to arbitrary real-valued measurable functions, establishes faithfulness of the quotient's update action.

For part~\textup{(iii)}, conditional independence gives $m_{D_{A\cup B}}=m_{D_A}m_{D_B}$ for disjoint group collections. By the definition of $\psi$ and the merge law,
\begin{align*}
\psi\{T(D_A)\boxplus T(D_B)\}
&=\psi\{T(D_{A\cup B})\}=[\ell_{D_{A\cup B}}]\\
&=[\ell_{D_A}]\oplus[\ell_{D_B}]\\
&=\psi\{T(D_A)\}\oplus\psi\{T(D_B)\},
\end{align*}
which proves~\eqref{eq:coherence-homomorphism}.
\end{proof}

\begin{remark}[Identification from a full-support hyperprior]
When all integrated likelihoods are continuous, the two-point prior condition can be replaced by the existence of a common admissible hyperprior $\Pi_0$ with full support on $\Hcal$. In fact, exact reconstruction under this one prior suffices for the necessity statement. If $T(D)=T(D')$, equality of the resulting posteriors implies equality of their densities with respect to $\Pi_0$:
\[
\frac{m_D(\eta)}{Z_D}=\frac{m_{D'}(\eta)}{Z_{D'}}\quad \Pi_0\text{-almost everywhere},
\qquad Z_D=\int_{\Hcal}m_D(u)\Pi_0(\dd u),
\]
with $Z_{D'}$ defined analogously. Since the functions are continuous and $\Pi_0$ has full support, the equality holds on all of $\Hcal$: any point of inequality would have an open neighborhood of positive $\Pi_0$-measure on which the functions differ. Hence $m_D=(Z_D/Z_{D'})m_{D'}$ and $[\ell_D]=[\ell_{D'}]$. The resulting unique factorization and merge compatibility follow as in the theorem.
\end{remark}

\begin{proposition}[Linear form of continuous additive reconstruction maps]
\label{prop:linear-evidence-decoder}
Equip $\mathcal F(\Hcal)$ with the topology of pointwise convergence (the subspace topology inherited from $\R^{\Hcal}$ with its product topology). Let $\mathbf 1$ denote the constant-one function on $\Hcal$, and equip $\Ecal=\mathcal F(\Hcal)/\operatorname{span}\{\mathbf 1\}$ with the corresponding quotient topology and its natural real topological vector-space structure. Let $\Psi:\R^K\to\Ecal$ be continuous and suppose that, for every $c,c'\in\R^K$,
\begin{equation}
    \Psi(c+c')=\Psi(c)\oplus\Psi(c')
    \label{eq:additive-evidence-decoder}
\end{equation}
Then $\Psi$ is linear over $\R$. In particular, if $e_1,\ldots,e_K$ are the standard basis vectors of $\R^K$ and $\varphi_k:\Hcal\to\R$ is any representative satisfying $[\varphi_k]=\Psi(e_k)$, then
\begin{equation}
    \Psi(c) = \left[ \sum_{k=1}^K c_k\varphi_k \right] = [c^\top\varphi]
\label{eq:linear-evidence-decoder}
\end{equation}
where $\varphi=(\varphi_1,\ldots,\varphi_K)^\top$. Consequently, any representative reconstructed from $c$ can be written as $\ell_c(\eta) = c^\top\varphi(\eta)+a(c),$ where $a(c)$ does not depend on $\eta$.
\end{proposition}

\begin{proof}
Equation~\eqref{eq:additive-evidence-decoder} first gives $\Psi(0)=0$ and $\Psi(nc)=n\Psi(c)$ for every integer $n$. If $q=m/n\in\mathbb Q$, with $n\ne0$, then $n\Psi(qc)=\Psi(nqc)=\Psi(mc)=m\Psi(c)$, and hence $\Psi(qc)=q\Psi(c)$. For any $a\in\R$, choose a sequence $q_r\in\mathbb Q$ with $q_r\to a$. Continuity of $\Psi$ and continuity of scalar multiplication in $\Ecal$ give
\begin{equation*}
    \Psi(ac)=\lim_{r\to\infty}\Psi(q_rc)=\lim_{r\to\infty}q_r\Psi(c)=a\Psi(c).
\end{equation*}
Together with additivity, this proves that $\Psi$ is linear over $\R$.

Now write $c=\sum_{k=1}^K c_ke_k$. Linearity yields
\begin{equation*}
    \Psi(c) = \sum_{k=1}^K c_k\Psi(e_k) = \sum_{k=1}^K c_k[\varphi_k] = \left[\sum_{k=1}^K c_k\varphi_k\right],
\end{equation*}
which proves \eqref{eq:linear-evidence-decoder}. Two representatives of the same class differ by a function constant in $\eta$, giving the final statement.
\end{proof}

\section{Proof of the Matrix--Normal Representation in Section~\ref{sec:matrix-normal}}
\label{app:matrix-normal-proof}

\begin{proof}
Write $\Theta_j=B+U_j$ and
$Y_j=X_j\Theta_j+E_j$, where
$U_j\sim\operatorname{MN}(0,M_j,\Sigma)$ and
$E_j\sim\operatorname{MN}(0,V_j,\Sigma)$ are independent.
Since $\operatorname{Cov}\{\operatorname{vec}(X_jU_j+E_j)\}
=\Sigma\otimes(V_j+X_jM_jX_j^\top)$, integrating out $\Theta_j$ gives
\eqref{eq:matrix-normal-marginal-model}.
The matrix $R_j$ is positive definite because $V_j$ is
positive definite and $X_jM_jX_j^\top$ is positive semidefinite. Let $W=\Sigma^{-1}$. Expanding the matrix-normal
log density yields
\[
\ell_{D_j}(B,\Sigma)
= a_j+\frac{n_j}{2}\log|W|
-\frac12\operatorname{tr}(S_{yy,j}W)
+\operatorname{tr}(S_{xy,j}^\top BW)
-\frac12\operatorname{tr}(S_{xx,j}BWB^\top).
\]
The defining inner-product identities for
$\operatorname{vec}$ and $\operatorname{svec}$ therefore
give $\ell_{D_j}=c_j^\top\varphi+a_j$ exactly.

It remains to verify that
$\{1,\varphi_1,\ldots,\varphi_K\}$ is linearly independent
on $\mathcal H$.
Suppose that
\begin{equation}
a+b\log|W|+\operatorname{tr}(ABWB^\top)
+\operatorname{tr}(C^\top BW)
+\operatorname{tr}(FW)=0
\tag{*}\label{eq:matrix-normal-basis-relation}
\end{equation}
for every $B\in\mathbb R^{p\times q}$ and
$W\in\mathbb S_{++}^q$, where $q\ge1$ is the response dimension and $A$ and $F$ are symmetric.

Taking $W=I_q$ and $B=tH$, for arbitrary
$H\in\mathbb R^{p\times q}$ and $t\in\mathbb R$,
and comparing polynomial coefficients gives, for all $H$,
\[
\operatorname{tr}(C^\top H)=0,\qquad
\operatorname{tr}(AHH^\top)=0.
\]
The first identity implies $C=0$.
In the second, taking $H=xe_1^\top$ gives
$x^\top Ax=0$ for every $x\in\mathbb R^p$;
hence $A=0$ by symmetry.

Setting $B=0$ and $W=tI_q$ in \eqref{eq:matrix-normal-basis-relation} now gives
\[
a+qb\log t+t\operatorname{tr}(F)=0
\quad(t>0).
\]
Differentiating twice shows $b=0$, and consequently
$a=\operatorname{tr}(F)=0$.
Finally, substituting $W=I_q+sF$, which is
positive definite for sufficiently small $|s|$,
gives $s\operatorname{tr}(F^2)=0$.
Thus $F=0$, proving linear independence.

Consequently, $c_j$ uniquely determines
$[\ell_{D_j}]$. For any finite group set
$\mathcal A$, conditional independence gives
\[
\sum_{j\in\mathcal A}\ell_{D_j}(\eta)
=\Big(\sum_{j\in\mathcal A}c_j\Big)^\top
\varphi(\eta)+\sum_{j\in\mathcal A}a_j.
\]
The final term cancels upon posterior normalization.
Hence the aggregated coefficients recover the exact
hyperposterior under every admissible hyperprior,
and group addition or deletion corresponds to
addition or subtraction of coefficient vectors.
\end{proof}

\section{Proof of Posterior Equivalence in Theorem~\ref{thm:posterior-transfer}}\label{app:main-proof}

This section proves part~\textup{(i)} of Theorem~\ref{thm:posterior-transfer}. The proof first establishes regularity, identifiability, local asymptotic normality, and the BvM limit for the exact hyperposterior in the replicated Mat\'ern Gaussian-process hierarchy. It then combines exact-likelihood curvature and separation with accumulated score control to obtain total-variation equivalence and a common BvM limit. A companion proposition describes the posterior shift caused by a nonvanishing normalized accumulated score discrepancy.

\begin{proof}[Proof of Theorem~\ref{thm:posterior-transfer}, part~\textup{(i)}]
We begin by establishing uniform regularity, positivity of the Fisher information, and global identifiability for the exact one-group model. Set $\tau_-^2=\inf_{\eta\in\Theta}e^{\xi_\tau}$, $\tau_+^2=\sup_{\eta\in\Theta}e^{\xi_\tau}$, and $\sigma_{u,+}^2=\sup_{\eta\in\Theta}e^{\xi_u}$. Uniformly over admissible $G$ and $\eta\in\Theta$,
\begin{equation}
\tau_-^2\le\lambda_{\min}\{K_\vartheta(S)\}\le\lambda_{\max}\{K_\vartheta(S)\}\le\tau_+^2+n_\star\sigma_{u,+}^2.\label{eq:app-eigenvalue-bounds}
\end{equation}
The Mat\'ern-$3/2$ kernel and all of its derivatives with respect to $(\xi_u,\xi_\rho,\xi_\tau)$ are uniformly bounded on the compact parameter, design, and distance domains. Matrix differentiation and \eqref{eq:app-eigenvalue-bounds} then give, for every multi-index $a$ with $|a|\le3$,
\begin{equation}
\sup_{\eta\in\Theta}|D^a\ell_D(\eta)|\le C_a(1+\|Y\|^2).\label{eq:app-derivative-envelope}
\end{equation}
The envelope has moments of every order under $P_0$, because $n\le n_\star$, the conditional means are bounded, and the conditional covariance eigenvalues are uniformly bounded.
Let $\varepsilon_0=Y-X\beta_0$, let $K_0=K_{\vartheta_0}(S)$, and let $K_r$ denote a covariance derivative at $\eta_0$. Conditional on $G$,
\begin{equation}
\nabla_\beta\ell_D(\eta_0)=X^\top K_0^{-1}\varepsilon_0,\qquad \partial_r\ell_D(\eta_0)=\frac12\left\{\varepsilon_0^\top K_0^{-1}K_rK_0^{-1}\varepsilon_0-\operatorname{tr}(K_0^{-1}K_r)\right\}.\label{eq:app-conditional-scores}
\end{equation}
The eigenvalue and design bounds imply that, on a fixed neighborhood $U$ of $\eta_0$, the first two parameter derivatives of the conditional Gaussian density are the density times polynomials in $y$ with uniformly bounded coefficients. Since the conditional means are uniformly bounded and the covariance eigenvalues are bounded above and away from zero, there are constants $c,C>0$, independent of admissible $G$, such that
\[
\sup_{\eta\in U}\left\{\|\nabla_\eta p_\eta(y\given G)\|+\|\nabla_\eta^2p_\eta(y\given G)\|_{\mathrm{op}}\right\}\le C(1+\|y\|^4)e^{-c\|y\|^2}.
\]
Thus differentiation under the conditional integral is valid. Differentiating first $\int p_\eta(y\given G)\dd y=1$ and then $\E_\eta\{\nabla_\eta\ell_D(\eta)\given G\}=0$ gives
\begin{align}
\E_0\{\nabla_\eta\ell_D(\eta_0)\given G\}&=0,\notag\\
\E_0\{\nabla_\eta\ell_D(\eta_0)\nabla_\eta\ell_D(\eta_0)^\top\given G\}&=-\E_0\{\nabla_\eta^2\ell_D(\eta_0)\given G\}.
\label{eq:app-information-identity}
\end{align}
For $\varepsilon\sim N(0,K)$ and symmetric matrices $A$ and $B$, \citet[Problem~1.24(b)]{muirhead1982} gives $\operatorname{Var}(\varepsilon^\top A\varepsilon)=2\operatorname{tr}(AKAK)$. Applying this identity to $A+B$ and polarizing yields
\[
\operatorname{Cov}(\varepsilon^\top A\varepsilon,\varepsilon^\top B\varepsilon)=2\operatorname{tr}(AKBK).
\]
Applying this identity to $\varepsilon_0\given G\sim N(0,K_0)$ and using the vanishing of centered Gaussian third moments gives, after averaging over $G$,
\begin{align}
I_0&:=\E_0\{\nabla_\eta\ell_D(\eta_0)\nabla_\eta\ell_D(\eta_0)^\top\}=-\E_0\nabla_\eta^2\ell_D(\eta_0),\notag\\
I_{\beta\beta}&=\E_0(X^\top K_0^{-1}X),\qquad I_{\beta r}=0,\qquad I_{rs}=\frac12\E_0\operatorname{tr}(K_0^{-1}K_rK_0^{-1}K_s).\label{eq:app-information-blocks}
\end{align}
The mean block is positive definite by Condition~A3. Put $\rho_0=e^{\xi_{\rho,0}}$, $x_{ab}=\sqrt3\|s_a-s_b\|/\rho_0$, $r(x)=(1+x)e^{-x}$, $h(x)=x^2e^{-x}$, $R_0=\{r(x_{ab})\}_{a,b}$, and $H_0=\{h(x_{ab})\}_{a,b}$. Up to positive coordinate-specific factors, the covariance derivatives are $R_0$, $H_0$, and $I_n$. Under Condition~A4, if $c_uR_0+c_\rho H_0+c_\tau I_n=0$, its diagonal and two distinct positive off-diagonal distances $x_1\ne x_2$ imply $c_u+c_\tau=0$ and $c_ur(x_i)+c_\rho h(x_i)=0$ for $i=1,2$. Because $h(x)/r(x)=x^2/(1+x)$ has derivative $x(2+x)/(1+x)^2>0$, the last two equations yield $c_u=c_\rho=0$, and the diagonal equation yields $c_\tau=0$. For any covariance direction with derivative $\dot K$, the conditional information is $\tfrac12\|K_0^{-1/2}\dot K K_0^{-1/2}\|_F^2$. For each nonzero direction this is strictly positive on the A4 event and nonnegative for every design, so its expectation is positive. Thus $I_0\succ0$.
We also need global identifiability. If $P_\eta=P_{\eta'}$, disintegration with respect to the common design law $Q_G$ gives equality of the corresponding conditional Gaussian laws for $Q_G$-almost every $G$, and hence equality of their conditional means and covariance matrices. Equality of two covariance matrices at distinct positive distances implies equality of the ratios $r_{\rho}(d_1)/r_{\rho}(d_2)$. For $x_i(\rho)=\sqrt{3}\,d_i/\rho$, direct differentiation gives
\begin{align}
\frac{\partial}{\partial\log\rho}\log\frac{r_{\rho}(d_1)}{r_{\rho}(d_2)}&=\frac{x_1(\rho)^2}{1+x_1(\rho)}-\frac{x_2(\rho)^2}{1+x_2(\rho)},\notag\\
\frac{\partial}{\partial\log\rho}\frac{r_{\rho}(d_1)}{r_{\rho}(d_2)}&=\frac{r_{\rho}(d_1)}{r_{\rho}(d_2)}\left\{\frac{x_1(\rho)^2}{1+x_1(\rho)}-\frac{x_2(\rho)^2}{1+x_2(\rho)}\right\}.\label{eq:app-range-ratio-derivative}
\end{align}
Because $x\mapsto x^2/(1+x)$ is strictly increasing on $(0,\infty)$ and $d_1\ne d_2$, the bracket in \eqref{eq:app-range-ratio-derivative} has a fixed nonzero sign. Hence both the log ratio and the ratio are strictly monotone in $\log\rho$, so the range parameters agree; either off-diagonal equality then identifies $e^{\xi_u}$, and diagonal equality identifies $e^{\xi_\tau}$. Finally, Condition~A3 identifies $\beta$. It follows that
\begin{equation}
M(\eta)=\E_0\{\ell_D(\eta)-\ell_D(\eta_0)\}=-\E_{Q_G}\KL\{P_{\eta_0}(\cdot\given G),P_\eta(\cdot\given G)\}\label{eq:app-kl-contrast}
\end{equation}
has the unique maximizer $\eta_0$. Compactness and continuity give strict negative separation outside every neighborhood of $\eta_0$.

These model properties allow us to establish the uniform laws of large numbers and the compact-uniform local asymptotic normality expansion used in the posterior argument. The Gaussian integrated likelihood formula is jointly measurable in $(D,\eta)$ and three times continuously differentiable in $\eta$ on an open neighborhood of $\Theta$. Write $\mathbb P_Jf=J^{-1}\sum_{j=1}^Jf(D_j)$, and apply the following argument to every scalar coordinate of $D_\eta^q\ell_D(\eta)$, for $q=0,1,2$. By the mean value theorem and \eqref{eq:app-derivative-envelope}, with $F(D)=C(1+\|Y\|^2)$ for a sufficiently large constant $C$,
\[
|f_\eta(D)-f_{\eta'}(D)|\le F(D)\|\eta-\eta'\|,\qquad \eta,\eta'\in\Theta.
\]
For $q=0,1,2$, this bound uses the first, second, and third derivative envelopes, respectively. Joint measurability makes every coordinate function measurable. The preceding Gaussian moment bound gives $\E_0F^2<\infty$, hence $\|F\|_{P_0,1}<\infty$, while \eqref{eq:app-derivative-envelope} makes every member of each coordinate class integrable. Compactness of $\Theta$ gives $N(\epsilon,\Theta,\|\cdot\|)<\infty$ for every $\epsilon>0$. Applying \citet[Theorem~2.7.17]{vanderVaartWellner2023} with $T=\Theta$, the Euclidean metric, and the $L^1(P_0)$-norm gives, for each scalar coordinate class $\mathcal F=\{f_\eta:\eta\in\Theta\}$,
\[
N_{[]}\{2\epsilon\|F\|_{P_0,1},\mathcal F,L^1(P_0)\}\le N(\epsilon,\Theta,\|\cdot\|)<\infty.
\]
\citet[Theorem~2.4.1]{vanderVaartWellner2023} then implies the coordinatewise Glivenko--Cantelli property. Applying the result to the finitely many coordinates and using equivalence of finite-dimensional Euclidean and operator norms yields
\begin{align}
\sup_{\eta\in\Theta}\left|J^{-1}L_J(\eta)-\E_0\ell_D(\eta)\right|&\longrightarrow0,\notag\\
\sup_{\eta\in\Theta}\left\|J^{-1}\nabla_\eta L_J(\eta)-\E_0\nabla_\eta\ell_D(\eta)\right\|&\longrightarrow0,\notag\\
\sup_{\eta\in\Theta}\left\|J^{-1}\nabla_\eta^2L_J(\eta)-\E_0\nabla_\eta^2\ell_D(\eta)\right\|_{\mathrm{op}}&\longrightarrow0\label{eq:app-uniform-laws}
\end{align}
almost surely. Joint measurability, continuity in $\eta$, and separability of the compact metric space $\Theta$ ensure that each supremum equals the supremum over a fixed countable dense subset and is thus measurable. Taking expectations in the coordinatewise Lipschitz bound also shows that $\eta\mapsto \E_0D_\eta^q\ell_D(\eta)$ is Lipschitz for $q=0,1,2$.

For LAN, regard one group $D=(G,Y)$ as an observation on the disjoint-union sample space dominated by $\mu(dG,dy)=Q_G(dG)\lambda_{n(G)}(dy)$, where $\lambda_{n(G)}$ is Lebesgue measure on the response space determined by $G$. Because $Q_G$ is independent of $\eta$, the joint density is $p_\eta(D)=p_\eta(y\given G)$, whose log likelihood is $\ell_D(\eta)$. Choose a bounded open neighborhood $\widetilde\Theta\supset\Theta$ whose compact closure lies inside the smooth-model neighborhood above. The same eigenvalue argument as in \eqref{eq:app-eigenvalue-bounds} bounds the covariance eigenvalues uniformly above and away from zero on $\widetilde\Theta$. The positive Gaussian density and its smooth parameter dependence imply that $\eta\mapsto p_\eta(y\given G)^{1/2}$ is continuously differentiable for every $G$ in the support of $Q_G$ and every $y\in\R^{n(G)}$, and hence for $\mu$-almost every $D$. For covariance coordinates $r,s$, let $K_r(\eta)=\partial K_\vartheta(S)/\partial\vartheta_r$. The Fisher information at $\eta\in\widetilde\Theta$ has blocks
\begin{align*}
I_{\beta\beta}(\eta)&=\E_{Q_G}\{X^\top K_\vartheta(S)^{-1}X\},\qquad I_{\beta r}(\eta)=0,\\
I_{rs}(\eta)&=\frac12\E_{Q_G}\operatorname{tr}\{K_\vartheta(S)^{-1}K_r(\eta)K_\vartheta(S)^{-1}K_s(\eta)\}.
\end{align*}
Each integrand is continuous in $\eta$ and uniformly bounded by the bounded-group-size, bounded-design, compact-neighborhood, and positive-nugget conditions. Dominated convergence thus makes $I(\eta)$ continuous near $\eta_0$. Hence \citet[Lemma~7.6]{vanderVaart1998} gives differentiability in quadratic mean at $\eta_0$, with score $s_D=\nabla_\eta\ell_D(\eta_0)$ and information $I_0$, and \citet[Theorem~7.2]{vanderVaart1998} gives the usual iid LAN expansion for every convergent local sequence. Moreover, \eqref{eq:app-information-identity}, \eqref{eq:app-information-blocks}, and \eqref{eq:app-derivative-envelope} give $\E_0s_D=0$, $\E_0(s_Ds_D^\top)=I_0$, and $\E_0\|s_D\|^2<\infty$. Hence the multivariate iid central limit theorem, with $\Delta_J=J^{-1/2}\sum_{j=1}^Js_{D_j}$, yields
\begin{equation}
\Delta_J\rightsquigarrow N_{p+3}(0,I_0),\qquad \Delta_J=O_{P_0}(1).\label{eq:app-score-clt}
\end{equation}

The sequencewise conclusion of Theorem~7.2 does not by itself give the compact-uniform expansion used below. For every fixed $M<\infty$, interiority of $\eta_0$, Taylor's theorem, and \eqref{eq:app-derivative-envelope} give, for all sufficiently large $J$,
\begin{align}
&\sup_{\|h\|\le M}\left|L_J\left(\eta_0+\frac{h}{\sqrt J}\right)-L_J(\eta_0)-h^\top\Delta_J+\frac12h^\top I_0h\right|\notag\\
&\qquad\le\frac{M^2}{2}\left\|J^{-1}\sum_{j=1}^J\nabla_\eta^2\ell_{D_j}(\eta_0)+I_0\right\|_{\mathrm{op}}+\frac{M^3}{6\sqrt J}\mathbb P_JF=o_{P_0}(1).\label{eq:app-exact-lan}
\end{align}
The final equality follows from the strong law of large numbers, $\E_0\nabla_\eta^2\ell_D(\eta_0)=-I_0$, and $\E_0F<\infty$. This establishes the required compact-uniform LAN form.

Write $\pi$ for the prior density. We use local likelihood curvature and separation away from $\eta_0$ to control the tails of the rescaled posteriors. Let $\lambda_0=\lambda_{\min}(I_0)>0$. By Lipschitz continuity of $\eta\mapsto \E_0\nabla_\eta^2\ell_D(\eta)$, positivity and continuity of $\pi$ near $\eta_0$, and interiority of $\eta_0$, we may choose $\delta>0$ such that $\overline B(\eta_0,\delta)\subset\operatorname{int}(\Theta)$, $\pi$ is bounded above and bounded away from zero on this ball, and
\begin{equation}
\sup_{\|\eta-\eta_0\|\le\delta}\left\|\E_0\nabla_\eta^2\ell_D(\eta)+I_0\right\|_{\mathrm{op}}\le\frac{\lambda_0}{4}.\label{eq:app-population-hessian-local}
\end{equation}
The Hessian uniform law in \eqref{eq:app-uniform-laws} then implies, with probability tending to one,
\begin{equation}
-J^{-1}\nabla_\eta^2L_J(\eta)\succeq\frac{\lambda_0}{2}I_{p+3}\qquad\text{for every }\eta\in\overline B(\eta_0,\delta).\label{eq:app-empirical-local-curvature}
\end{equation}
Thus we may take $\kappa=\lambda_0/2$. Next set
\begin{equation}
\gamma_\delta=-\sup_{\eta\in\Theta:\,\|\eta-\eta_0\|\ge\delta}M(\eta)>0,\label{eq:app-population-separation}
\end{equation}
where positivity follows from the strict population separation established above. On the event $\sup_{\eta\in\Theta}|J^{-1}L_J(\eta)-\E_0\ell_D(\eta)|\le\gamma_\delta/4$, the likelihood uniform law gives
\begin{equation}
\sup_{\eta\in\Theta:\,\|\eta-\eta_0\|\ge\delta}J^{-1}\{L_J(\eta)-L_J(\eta_0)\}\le-\gamma_\delta+\frac{\gamma_\delta}{2}=-\frac{\gamma_\delta}{2}.\label{eq:app-separation-calculation}
\end{equation}
Consequently, with $c_\delta=\gamma_\delta/2$, with probability tending to one,
\begin{equation}
\sup_{\eta\in\Theta:\,\|\eta-\eta_0\|\ge\delta}\{L_J(\eta)-L_J(\eta_0)\}\le-c_\delta J.\label{eq:app-fixed-distance-tail}
\end{equation}
Since $\nabla L_J(\eta_0)=\sqrt J\Delta_J$, Taylor's theorem yields on $\overline B(\eta_0,\delta)$
\begin{equation}
L_J(\eta)-L_J(\eta_0)\le\sqrt J\|\Delta_J\|\|\eta-\eta_0\|-\frac{\kappa J}{2}\|\eta-\eta_0\|^2.\label{eq:app-quadratic-tail}
\end{equation}

The accumulated score bound preserves these local and global controls for the approximate likelihood and therefore yields stochastic tightness of the approximate hyperposterior on the local posterior scale. By the mean value theorem and the definition of $Z_J$,
\begin{equation}
|R_J(\eta)-R_J(\eta_0)|\le\sqrt J\,Z_J\|\eta-\eta_0\|,\qquad \eta\in\Theta.\label{eq:app-residual-gradient}
\end{equation}
By \eqref{eq:local-residual-from-score} and $Z_J=o_P(1)$, the approximate log integrated likelihood has the same compact-uniform LAN expansion as \eqref{eq:app-exact-lan}. Adding \eqref{eq:app-residual-gradient} to \eqref{eq:app-quadratic-tail} gives, on $\overline B(\eta_0,\delta)$,
\begin{equation}
\widehat L_J(\eta)-\widehat L_J(\eta_0)\le\sqrt J\{\|\Delta_J\|+Z_J\}\|\eta-\eta_0\|-\frac{\kappa J}{2}\|\eta-\eta_0\|^2.\label{eq:app-learned-quadratic-tail}
\end{equation}
Outside that neighborhood, \eqref{eq:app-fixed-distance-tail} and compactness of $\Theta$ give
\begin{equation}
\sup_{\|\eta-\eta_0\|\ge\delta}\{\widehat L_J(\eta)-\widehat L_J(\eta_0)\}\le-c_\delta J+\sqrt JZ_J\operatorname{diam}(\Theta)\le-\frac{c_\delta J}{2},\label{eq:app-learned-remote-tail}
\end{equation}
with probability tending to one. Let $d=p+3$, $B_M=\{h\in\R^d:\|h\|\le M\}$, and $\Theta_J^\star=\{h:\eta_0+h/\sqrt J\in\Theta\}$, and define
\begin{align}
\widehat\Lambda_J(h)&=\widehat L_J\left(\eta_0+\frac h{\sqrt J}\right)-\widehat L_J(\eta_0),\notag\\
\widehat g_J(h)&=e^{\widehat\Lambda_J(h)}\pi\left(\eta_0+\frac h{\sqrt J}\right)1_{\Theta_J^\star}(h),\qquad \widehat G_J=\int_{\R^d}\widehat g_J(h)\,\dd h.\label{eq:app-learned-rescaled-density}
\end{align}
The density of $\widehat\Pi_J\circ T_J^{-1}$ is $\widehat g_J/\widehat G_J$. Fix $r>0$ and $C<\infty$. On the events $\{\|\Delta_J\|\le C,Z_J\le1\}$ and the exact compact-uniform LAN event with remainder at most one on $B_r$, for all sufficiently large $J$,
\begin{equation}
\widehat G_J\ge\underline\pi_\delta\,\operatorname{vol}(B_r)\exp\left\{-Cr-\frac12\lambda_{\max}(I_0)r^2-r-1\right\}=:b_{r,C}>0,\label{eq:app-learned-normalizer-lower-bound}
\end{equation}
where $\underline\pi_\delta=\inf_{\|\eta-\eta_0\|\le\delta}\pi(\eta)>0$, $B_r\subset\Theta_J^\star$, and $r/\sqrt J<\delta$. Let $\overline\pi_\delta=\sup_{\|\eta-\eta_0\|\le\delta}\pi(\eta)<\infty$. On the same events together with the curvature and separation events above, for $M>r$, \eqref{eq:app-learned-quadratic-tail} gives
\begin{equation}
\int_{M<\|h\|\le\delta\sqrt J}\widehat g_J(h)\,\dd h\le\overline\pi_\delta\int_{\|h\|>M}\exp\left\{(C+1)\|h\|-\frac\kappa2\|h\|^2\right\}\dd h,\label{eq:app-learned-intermediate-tail}
\end{equation}
whereas \eqref{eq:app-learned-remote-tail} and $\int_\Theta\pi=1$ give
\begin{equation}
\int_{\|h\|>\delta\sqrt J}\widehat g_J(h)\,\dd h\le J^{d/2}e^{-c_\delta J/2}.\label{eq:app-learned-remote-tail-integral}
\end{equation}
Given $a>0$, tightness of $\Delta_J$ permits choosing $C$ such that $\limsup_{J\to\infty}P_0(\|\Delta_J\|>C)\le a$. Since $Z_J=o_P(1)$, division by the lower bound in \eqref{eq:app-learned-normalizer-lower-bound}, followed by $J\to\infty$, $M\to\infty$, and finally $a\downarrow0$, gives
\begin{equation}
\lim_{M\to\infty}\limsup_{J\to\infty}\Pr\left\{(\widehat\Pi_J\circ T_J^{-1})(B_M^c)>\varepsilon\right\}=0\qquad\text{for every }\varepsilon>0,\label{eq:app-learned-rescaled-tightness}
\end{equation}
where $\Pr$ denotes the joint law of the approximate log integrated likelihood and the analysis groups. Taking $R_J=0$ throughout the same bounds gives stochastic tightness of $\Pi_J\circ T_J^{-1}$ under $P_0$. For fixed $M$, continuity of $\pi$ at $\eta_0$, positivity of $\pi(\eta_0)$ and \eqref{eq:app-exact-lan} imply that, uniformly on $B_M$, the exact rescaled posterior kernel divided by
\[
\pi(\eta_0)\exp\{h^\top\Delta_J-\tfrac12 h^\top I_0 h\}
\]
converges to one in probability. Normalizing both kernels on $B_M$ therefore gives convergence in total variation there. Completing the square identifies the second kernel with that of $N_{p+3}(I_0^{-1}\Delta_J,I_0^{-1})$. These Gaussian measures are tight in probability because $\Delta_J=O_{P_0}(1)$. The two tail bounds then let $M$ tend to infinity, yielding
\begin{equation}
\left\|\Pi_J\circ T_J^{-1}-N_{p+3}(I_0^{-1}\Delta_J,I_0^{-1})\right\|_{\TV}\longrightarrow0\label{eq:app-exact-bvm}
\end{equation}
in $P_0$-probability.

With stochastic tightness established for both rescaled posteriors, it remains to compare their restrictions to a fixed local ball and then remove the restriction. For fixed $M<\infty$ and all sufficiently large $J$, let $P_{J,M}=(\Pi_J\circ T_J^{-1})(\cdot\given B_M)$ and $\widehat P_{J,M}=(\widehat\Pi_J\circ T_J^{-1})(\cdot\given B_M)$, and put
\[
r_J(h)=R_J\left(\eta_0+\frac h{\sqrt J}\right)-R_J(\eta_0).
\]
Then $\sup_{\|h\|\le M}|r_J(h)|\le MZ_J=o_P(1)$, and
\begin{equation}
\frac{d\widehat P_{J,M}}{dP_{J,M}}(h)=\frac{e^{r_J(h)}}{P_{J,M}e^{r_J}}.\label{eq:app-local-exact-learned-tilt}
\end{equation}
Consequently, $e^{-2MZ_J}\le d\widehat P_{J,M}/dP_{J,M}\le e^{2MZ_J}$, $P_{J,M}$-almost everywhere, and hence
\begin{equation}
\|\widehat P_{J,M}-P_{J,M}\|_{\TV}\le\frac12\left(e^{2MZ_J}-1\right)=o_P(1).\label{eq:app-local-exact-learned-tv}
\end{equation}
For probability measures $P,Q$ with positive mass on $B_M$,
\begin{equation}
\|P-Q\|_{\TV}\le P(B_M^c)+Q(B_M^c)+\|P(\cdot\given B_M)-Q(\cdot\given B_M)\|_{\TV}.\label{eq:app-restriction-decomposition}
\end{equation}
Apply \eqref{eq:app-restriction-decomposition} to $\widehat\Pi_J\circ T_J^{-1}$ and $\Pi_J\circ T_J^{-1}$, use \eqref{eq:app-learned-rescaled-tightness}, the exact-posterior tightness, and \eqref{eq:app-local-exact-learned-tv}, and then let $J\to\infty$ followed by $M\to\infty$. This yields
\begin{equation}
\|\widehat\Pi_J\circ T_J^{-1}-\Pi_J\circ T_J^{-1}\|_{\TV}\longrightarrow0.\label{eq:app-rescaled-posterior-transfer}
\end{equation}
Total variation is invariant under the bijection $T_J$, so $\|\widehat\Pi_J-\Pi_J\|_{\TV}\to0$. Finally, the triangle inequality and \eqref{eq:app-exact-bvm} give
\[
\left\|\widehat\Pi_J\circ T_J^{-1}-N_{p+3}(I_0^{-1}\Delta_J,I_0^{-1})\right\|_{\TV}\le\|\widehat\Pi_J-\Pi_J\|_{\TV}+\left\|\Pi_J\circ T_J^{-1}-N_{p+3}(I_0^{-1}\Delta_J,I_0^{-1})\right\|_{\TV}\longrightarrow0,
\]
which proves the second convergence statement in \eqref{eq:common-bvm}.
\end{proof}

The preceding proof establishes asymptotic posterior equivalence when the accumulated score discrepancy vanishes. The following companion result treats the contrasting locally linear regime in which the normalized accumulated score discrepancy $\mathcal B_J$ at $\eta_0$ converges to a nonzero limit.

\begin{proposition}[Posterior shift under nonvanishing accumulated score discrepancy]\label{prop:score-discrepancy-shift}
Suppose that Conditions A1--A5 hold, and define $\mathcal B_J=\frac{1}{\sqrt J}\sum_{j=1}^J\nabla_\eta\{\widehat\ell_J(D_j,\eta_0)-\ell_{D_j}(\eta_0)\}$. Suppose that $\mathcal B_J\to b$ in probability for some $b\in\R^{p+3}\setminus\{0\}$, that $Z_J=O_P(1)$, and that,  for every fixed $M<\infty$, $\sup_{\|h\|\le M}\left|R_J\left(\eta_0+\frac{h}{\sqrt J}\right)-R_J(\eta_0)-h^\top\mathcal B_J\right|=o_P(1)$.
Then,
\begin{equation*}
    \|\widehat\Pi_J-\Pi_J\|_{\TV}\longrightarrow2\Phi\left(\frac{\sqrt{b^\top I_0^{-1}b}}{2}\right)-1>0,
\end{equation*}
where $\Phi$ is the standard normal distribution function.
\end{proposition}

\begin{proof}
By \eqref{eq:app-exact-lan} and the assumed residual expansion, for every fixed $M<\infty$,
\begin{align*}
\sup_{\|h\|\le M}\bigg|&\widehat L_J\left(\eta_0+\frac{h}{\sqrt J}\right)-\widehat L_J(\eta_0)-h^\top(\Delta_J+\mathcal B_J)+\frac12h^\top I_0h\bigg|=o_P(1).
\end{align*}
It remains to localize the approximate hyperposterior. Fix $a>0$. Since $\Delta_J=O_P(1)$ and $Z_J=O_P(1)$, there exist $C,K<\infty$ such that $\Pr(\|\Delta_J\|>C\ \text{or}\ Z_J>K)\le a+o(1)$. On the complementary event, the bounds \eqref{eq:app-learned-quadratic-tail}--\eqref{eq:app-learned-remote-tail-integral} remain valid with $C+1$ replaced by $C+K$, while the term $-r$ in \eqref{eq:app-learned-normalizer-lower-bound} is replaced by $-Kr$. Moreover, for all sufficiently large $J$,
\begin{equation*}
-c_\delta J+\sqrt J K\operatorname{diam}(\Theta)\le-\frac{c_\delta J}{2}.
\end{equation*}
The argument leading to \eqref{eq:app-learned-rescaled-tightness} then gives stochastic tightness of $\widehat\Pi_J\circ T_J^{-1}$. Since $\Delta_J+\mathcal B_J=O_P(1)$, the corresponding Gaussian sequence is also tight. The compact-uniform expansion above, continuity and positivity of the prior density at $\eta_0$, and these tightness statements yield the asserted learned-posterior limit by the same normalization on $B_M$ and tail bound as for \eqref{eq:app-exact-bvm}, with $\Delta_J+\mathcal B_J$ in place of $\Delta_J$.

Let $Q_J^0=\Pi_J\circ T_J^{-1}$, $Q_J^1=\widehat\Pi_J\circ T_J^{-1}$, $\mathcal N_J^0=N_{p+3}(I_0^{-1}\Delta_J,I_0^{-1})$, and $\mathcal N_J^1=N_{p+3}\{I_0^{-1}(\Delta_J+\mathcal B_J),I_0^{-1}\}$. The exact limit \eqref{eq:app-exact-bvm}, the learned limit just proved, and the triangle inequality give
\begin{align*}
\big|\,\|Q_J^1-Q_J^0\|_{\TV}-\|\mathcal N_J^1-\mathcal N_J^0\|_{\TV}\,\big|
&\le\|Q_J^1-\mathcal N_J^1\|_{\TV}+\|Q_J^0-\mathcal N_J^0\|_{\TV}=o_P(1).
\end{align*}
Two Gaussian distributions with common covariance $I_0^{-1}$ and mean difference $I_0^{-1}\mathcal B_J$ have total variation distance
\begin{equation*}
\|\mathcal N_J^1-\mathcal N_J^0\|_{\TV}=2\Phi\left(\frac{\sqrt{\mathcal B_J^\top I_0^{-1}\mathcal B_J}}{2}\right)-1.
\end{equation*}
Total variation is invariant under $T_J$, and the continuous mapping theorem with $\mathcal B_J\to b$ completes the proof.
\end{proof}

\section{Verification of the Learning Procedure in Theorem~\ref{thm:posterior-transfer}}\label{app:end-to-end-proof}

This section proves part~\textup{(ii)} of Theorem~\ref{thm:posterior-transfer} by verifying the accumulated score condition in part~\textup{(i)}. Subsection~\ref{app:dictionary} controls the deterministic and stochastic spectral residual terms and reduces the learner-dependent discrepancy to conditional mean and variance bounds for the spectral coefficient error. Subsection~\ref{app:learning-rates} verifies those bounds for the stated padded Deep Sets construction using exact empirical-risk minimization and oracle centering. Combining these bounds establishes $Z_J=o_P(1)$; asymptotic posterior equivalence then follows from part~\textup{(i)}, and predictive validity follows by contraction of total variation under Markov kernels.

\subsection{Spectral approximation and score bounds}\label{app:dictionary}

This subsection constructs the centered Chebyshev basis and separates the accumulated score discrepancy into spectral residual terms and learned coefficient error. Analytic regularity yields deterministic control of the spectral truncation residual and its derivatives, while an empirical-process bound controls the centered accumulation of that residual. The resulting score-error bound isolates the conditional mean and variance rates required of the coefficient learner.

Let $d_\eta=p+3$, let $\Theta=\prod_{r=1}^{d_\eta}[\underline\eta_r,\overline\eta_r]$, and let $A:\Theta\to[-1,1]^{d_\eta}$ be the coordinatewise affine bijection. Let $\nu_{\mathrm{Ch}}$ be the product Chebyshev probability measure, let $\nu_{\mathrm q}=(A^{-1})_{\#}\nu_{\mathrm{Ch}}$, and define $\psi_0(t)=1$ and $\psi_k(t)=\sqrt2T_k(t)$ for $k\ge1$, where $T_k$ is the $k$th Chebyshev polynomial of the first kind. Also define
\begin{align}
\Psi_{\bm{k}}(x)&=\prod_{r=1}^{d_\eta}\psi_{k_r}(x_r),\qquad
\Lambda_m^\circ=\{0,\ldots,m\}^{d_\eta}\setminus\{\bm{0}\},\qquad
\varphi_m(\eta)=\{\Psi_{\bm{k}}\{A(\eta)\}\}_{\bm{k}\in\Lambda_m^\circ}.\label{eq:app-chebyshev-dictionary}
\end{align}
Then $K_m=(m+1)^{d_\eta}-1$, the basis functions are centered and orthonormal in $L^2(\nu_{\mathrm q})$, and independent $U,U'\sim\nu_{\mathrm q}$ satisfy $\E\{(\varphi_m(U)-\varphi_m(U'))(\varphi_m(U)-\varphi_m(U'))^\top\}=2I_{K_m}$.

\begin{lemma}[Uniform analytic regularity]\label{lem:gp-analytic}
Under Conditions A1--A2, there are constants $\delta_\star,C_\star>0$, independent of the group $D=(G,Y)$ with $G=(n,S,X)$, such that $\ell_D$ extends holomorphically to the complex coordinatewise $\delta_\star$-neighborhood $\Omega_{\delta_\star}$ of $\Theta$ and
\begin{equation}
\sup_{z\in\Omega_{\delta_\star}}|\widetilde\ell_D(z)|\le C_\star H(D),\qquad H(D)=1+\|Y\|^2+\|X\|_{\mathrm{op}}^2.\label{eq:app-holomorphic-envelope}
\end{equation}
For every multi-index $\alpha$, $\sup_{\eta\in\Theta}|\partial^\alpha\ell_D(\eta)|\le C_\alpha H(D)$.
\end{lemma}

\begin{proof}
For complex $z_\rho$, set $a_t(z_\rho)=\sqrt3t\,e^{-z_\rho}$ and $\widetilde r_t(z_\rho)=\{1+a_t(z_\rho)\}e^{-a_t(z_\rho)}$. These functions are entire, as is $\widetilde K_S(z_u,z_\rho,z_\tau)=e^{z_u}\widetilde R_S(z_\rho)+e^{z_\tau}I_n$.
All entries and first derivatives are uniformly bounded on a fixed bounded complex neighborhood because $n\le n_\star$ and the distance domain is compact. On the real parameter set, $K_\vartheta(S)\succeq\tau_-^2I_n$. For $z\in\Omega_{\delta_\star}$ choose $\eta\in\Theta$ with $\|z-\eta\|_\infty<\delta_\star$. The uniform derivative bound allows us to choose $\delta_\star$ so that $\|\widetilde K_S(z)-K_\vartheta(S)\|_{\mathrm{op}}\le\tau_-^2/2$ for this $\eta=(\beta,\vartheta)$. A Neumann-series argument then gives
\begin{equation}
\sup_{S,z\in\Omega_{\delta_\star}}\|\widetilde K_S(z)^{-1}\|_{\mathrm{op}}\le2\tau_-^{-2}.\label{eq:app-complex-inverse}
\end{equation}
The domain $\Omega_{\delta_\star}$ is convex and hence simply connected, while $\det\widetilde K_S$ is holomorphic and nonzero there. Hence \citet[Problem~5-11]{lee2024complexManifolds} gives a holomorphic logarithm. Fixing its value at a real base point makes it agree with the real log determinant on the connected real parameter set. Jacobi's identity and \eqref{eq:app-complex-inverse} uniformly bound its gradient; its value at a real base point is bounded by the real eigenvalue bounds, so the logarithm itself is uniformly bounded.
For $z=(z_\beta,z_u,z_\rho,z_\tau)$, define
\[
\widetilde\ell_D(z)=-\frac12\left[(Y-Xz_\beta)^\top\widetilde K_S(z)^{-1}(Y-Xz_\beta)+\log\det\widetilde K_S(z)+n\log(2\pi)\right].
\]
This function is holomorphic and satisfies \eqref{eq:app-holomorphic-envelope} by \eqref{eq:app-complex-inverse} and boundedness of the complex $\beta$-domain. Multivariate Cauchy estimates on coordinate polydiscs of radius $\delta_\star/2$ give the derivative bounds.
\end{proof}

\begin{lemma}[Tensor-Chebyshev derivative tail]\label{lem:chebyshev-tail}
There exist $\varrho>1$ and constants $C_q<\infty$ such that, if $P_m\ell_D$ is the rectangular tensor-Chebyshev projection retaining indices in $\{0,\ldots,m\}^{d_\eta}$, then, for $q=0,1,2$,
\begin{equation}
\sup_{\eta\in\Theta}\|D_\eta^q(P_m\ell_D-\ell_D)(\eta)\|_{\mathrm{op}}\le C_qH(D)(m+1)^{2q}\varrho^{-m}.\label{eq:app-chebyshev-tail}
\end{equation}
\end{lemma}

\begin{proof}
Lemma~\ref{lem:gp-analytic} supplies a product Bernstein ellipse $\overline{\mathcal E_\varrho}^{\,d_\eta}$ on which $\ell_D\circ A^{-1}$ is holomorphic and bounded by $CH(D)$. Applying the Bernstein-ellipse coefficient estimate of \citet[Theorem~8.1]{trefethen2020} successively in the $d_\eta$ coordinates gives $|c_{\bm{k}}(D)|\le CH(D)\varrho^{-|\bm{k}|_1}$.
By the classical Markov inequality \citep[Exercise~3.9]{trefethen2020}, iterated over successive derivatives, $\|\psi_k^{(r)}\|_\infty\le C_r(1+k)^{2r}$. The coefficient bound gives a uniformly convergent series on the closed cube. Its sum and the likelihood have the same Chebyshev coefficients. Density of polynomials in $L^2(\nu_{\mathrm{Ch}})$ gives equality almost everywhere, and continuity and full support give equality throughout the cube. The derivative bounds give uniformly summable majorants through order two. Termwise differentiation in the interior and continuity up to the boundary therefore bound the omitted tail by
\[
CH(D)\sum_{\max_s k_s>m}\varrho^{-|\bm{k}|_1}\prod_{s=1}^{d_\eta}(1+k_s)^{2\alpha_s}\le C_qH(D)(m+1)^{2q}\varrho^{-m}
\]
for every $|\alpha|\le q$. Affine rescaling changes only the constant. This is the standard analytic Chebyshev argument \citep{trefethen2020}.
\end{proof}

\begin{proposition}[Pairwise oracle and spectral approximation]\label{prop:gp-spectral-oracle}
For independent $U,U'\sim\nu_{\mathrm q}$, let $\Delta\varphi_m=\varphi_m(U)-\varphi_m(U')$, and define
\begin{equation}
a_m(D)=\frac12\E\left[\Delta\varphi_m\{\ell_D(U)-\ell_D(U')\}\given D\right],\qquad c_m(D)=\int\ell_D(\eta)\nu_{\mathrm q}(\dd\eta).\label{eq:app-spectral-oracle}
\end{equation}
Then $a_m(D)^\top\varphi_m+c_m(D)=P_m\ell_D$. If
\begin{equation}
u_m(D,\eta)=a_m(D)^\top\varphi_m(\eta)+c_m(D)-\ell_D(\eta),\label{eq:app-dictionary-residual}
\end{equation}
then \eqref{eq:app-chebyshev-tail} holds with $P_m\ell_D-\ell_D=u_m(D,\cdot)$. Moreover, for $q=0,1,2$,
\begin{equation}
A_{q,m}:=\sup_{\eta\in\Theta}\sup_{\|b\|_2\le1}\|D_\eta^q\{b^\top\varphi_m(\eta)\}\|_{\mathrm{op}}\le C_q(m+1)^{d_\eta/2+2q},\label{eq:app-dictionary-derivative}
\end{equation}
and $\|a_m(D)\|_2\le CH(D)$.
\end{proposition}

\begin{proof}
Every nonconstant basis function is centered and the basis functions are orthonormal. Expanding the expectation in \eqref{eq:app-spectral-oracle} gives
\[
\E[\Delta\varphi_m\{\ell_D(U)-\ell_D(U')\}\given D]=2\E_{\nu_{\mathrm q}}\{\varphi_m(U)\ell_D(U)\given D\},
\]
so $a_m(D)$ is the vector of nonconstant Chebyshev coefficients and $c_m(D)$ is the constant coefficient. The projection identity and residual bound follow from Lemma~\ref{lem:chebyshev-tail}. For each basis element, the affine version of the polynomial Markov bound gives a derivative norm at most $C_q(m+1)^{2q}$. Cauchy--Schwarz over $K_m\asymp(m+1)^{d_\eta}$ coordinates proves \eqref{eq:app-dictionary-derivative}. Finally, Bessel's inequality and Lemma~\ref{lem:gp-analytic} give $\|a_m(D)\|_2\le\|\ell_D-c_m(D)\|_{L^2(\nu_{\mathrm q})}\le CH(D)$.
\end{proof}

The preceding results control deterministic spectral approximation. We now analyze how the omitted tail accumulates across analysis groups and then combine that stochastic term with the learned coefficient error.

Write $\E_0^*$ for outer expectation and $\|W\|_{P_0,r}^*=(\E_0^*|W|^r)^{1/r}$ for the corresponding outer $L^r(P_0)$ norm.

\begin{theorem}[Shrinking spectral empirical process]\label{thm:gp-zeta}
Let $\mathbb G_Jf=J^{-1/2}\sum_{j=1}^J\{f(D_j)-\E_0f(D)\}$, $Z_{1,m,J}=\sup_{\eta\in\Theta}\|\mathbb G_J\nabla_\eta u_m(\cdot,\eta)\|$ and $\zeta_{1,m,J}=\E_0^*Z_{1,m,J}$. If $\E_0H(D)^r<\infty$ for some $r\ge2$, then
\begin{equation}
\{\E_0^*Z_{1,m,J}^r\}^{1/r}\le C_r\|H\|_{P_0,r}(m+1)^2\varrho^{-m},\label{eq:app-zeta-bound}
\end{equation}
uniformly in $m$ and $J$. In particular, if $m_J=\lceil c_0\log J\rceil$ and $c_0>1/(2\log\varrho)$, then
\begin{equation}
\sqrt J\,\alpha_{1,m_J}+\zeta_{1,m_J,J}\longrightarrow0,\qquad \alpha_{1,m}:=\sup_{\eta\in\Theta}\|\E_0\nabla_\eta u_m(D,\eta)\|.\label{eq:app-dictionary-score-rate}
\end{equation}
\end{theorem}

\begin{proof}
Write the Chebyshev expansion as $\ell_D(A^{-1}x)=\sum_{\bm{k}}\gamma_{\bm{k}}(D)\Psi_{\bm{k}}(x)$. The proof of Lemma~\ref{lem:chebyshev-tail} gives $|\gamma_{\bm{k}}(D)|\le CH(D)\varrho^{-|\bm{k}|_1}$.
Because $u_m$ is the negative omitted tail,
\[
\mathbb G_J\nabla u_m(\cdot,\eta)=-\sum_{\bm{k}\notin\{0,\ldots,m\}^{d_\eta}}(\mathbb G_J\gamma_{\bm{k}})\,\nabla_\eta\Psi_{\bm{k}}\{A(\eta)\}.
\]
Moreover,
\[
\sup_{\eta\in\Theta}\|\nabla_\eta\Psi_{\bm{k}}\{A(\eta)\}\|\le C\sum_s(1+k_s)^2.
\]
For $2\le r<\infty$, put $W_j=\gamma_{\bm k}(D_j)-\E_0\gamma_{\bm k}(D)$ and let $W_j'$ be independent copies. Jensen's inequality bounds $\|\sum_j W_j\|_r$ by $\|\sum_j(W_j-W_j')\|_r$. The independent symmetric differences have the same joint law after multiplication by independent random signs. For fixed $a_j$, the sign sum has moment generating function bounded by $\exp(t^2\sum_j a_j^2/2)$, since $\cosh(x)\le e^{x^2/2}$. Integrating the resulting two-sided Gaussian tail bounds its $L^r$ norm by $C_r(\sum_j a_j^2)^{1/2}$. Applying this conditionally to $a_j=W_j-W_j'$ and then using the triangle inequality in $L^{r/2}$ yields
\[
\left\|J^{-1/2}\sum_{j=1}^J W_j\right\|_r\le C_r\|W_1\|_r .
\]
Minkowski's inequality over the coefficient sum then gives
\[
\|Z_{1,m,J}\|_{P_0,r}^*\le C_r\|H\|_{P_0,r}\sum_{\max_{s}k_s>m}\varrho^{-|\bm{k}|_1}\sum_s(1+k_s)^2.
\]
Using $1\{\max_{s}k_s>m\}\le\sum_t1\{k_t>m\}$, each resulting geometric-polynomial tail is at most $C(m+1)^2\varrho^{-m}$, proving \eqref{eq:app-zeta-bound}. Lemma~\ref{lem:chebyshev-tail} and Jensen's inequality give $\alpha_{1,m}\le C(m+1)^2\varrho^{-m}$. Since $\varrho^{-m_J}\le J^{-c_0\log\varrho}$, \eqref{eq:app-dictionary-score-rate} follows.
\end{proof}

The resulting spectral bounds control the spectral part of the score error; we now combine them with conditional mean and variance bounds for the learned coefficient error.

\begin{proposition}[Learned-score decomposition]\label{prop:learned-score-certificate}
Conditional on an independent training sample $\mathcal T$, let $f_{B,m}(D)$ be the learned coefficient vector, define $\widehat\ell(D,\eta)=f_{B,m}(D)^\top\varphi_m(\eta)$, and put
\begin{align}
\delta_{B,m}(D)&=f_{B,m}(D)-a_m(D),\qquad \mu_{B,m}=\|\E_0(\delta_{B,m}\given\mathcal T)\|,\notag\\
\sigma_{B,m}^2&=\E_0[\|\delta_{B,m}-\E_0(\delta_{B,m}\given\mathcal T)\|^2\given\mathcal T].\label{eq:app-encoder-errors}
\end{align}
Assume the coefficient error has a finite conditional second moment given $\mathcal T$. For $A_{1,m}$ in \eqref{eq:app-dictionary-derivative}, the score discrepancy in \eqref{eq:learned-score-condition} satisfies
\begin{equation}
\E_0^*(Z_J\given\mathcal T)\le\sqrt J\{A_{1,m}\mu_{B,m}+\alpha_{1,m}\}+A_{1,m}\sigma_{B,m}+\zeta_{1,m,J}.\label{eq:app-score-certificate}
\end{equation}
Thus convergence of the right-hand side to zero in joint probability verifies the hypothesis $Z_J=o_P(1)$ in part~\textup{(i)} of Theorem~\ref{thm:posterior-transfer}.
\end{proposition}

\begin{proof}
Additive constants disappear after differentiation, and \eqref{eq:app-dictionary-residual} gives
\[
\nabla_\eta\{\widehat\ell(D,\eta)-\ell_D(\eta)\}=D\varphi_m(\eta)^\top\delta_{B,m}(D)+\nabla_\eta u_m(D,\eta).
\]
The conditional mean of the coefficient sum is bounded by $\sqrt J A_{1,m}\mu_{B,m}$. By Jensen's inequality, the conditional expectation of its centered normalized sum is at most $A_{1,m}\sigma_{B,m}$. The mean spectral residual is bounded by $\sqrt J\alpha_{1,m}$, and the centered spectral residual term has outer expectation $\zeta_{1,m,J}$. Summing these four bounds proves \eqref{eq:app-score-certificate}; Markov's inequality gives the final assertion.
\end{proof}

\subsection{Deep Sets learning and explicit rates}\label{app:learning-rates}

This subsection verifies the coefficient bounds required in Subsection~\ref{app:dictionary} for the stated learner based on Gaussian integrated likelihood, a measurable exact empirical-risk minimizer, and exact spectral-coefficient oracle centering. We first identify the population target of the pairwise risk and prove a finite-sample oracle inequality for clustered empirical-risk minimization. We then construct a bounded padded Deep Sets sieve with controlled approximation error and entropy, transfer the resulting coefficient bound from the simulator law to the target distribution, and control conditional mean error through oracle centering. Finally, explicit choices of the basis, sieve, training, and auxiliary-sample scales make every term in the score-error bound vanish and establish $Z_J=o_P(1)$.

Let $\mathcal D_T=\{D:\|Y\|_\infty\le T\}$, let $P_{0,T}=P_0(\cdot\given\mathcal D_T)$, and let $Q_T=\mathsf Q(\cdot\given\mathcal D_T)$ for a simulator group law $\mathsf Q$. For independent $U,U'\sim\nu_{\mathrm q}$, write $X=\varphi_m(U)-\varphi_m(U')$, $V_D=\ell_D(U)-\ell_D(U')$, and $\Gamma_m=\E(XX^\top)$. Here and below, $V_D$ is evaluated exactly from the Gaussian log integrated likelihood \eqref{eq:gp-evidence}. The Chebyshev basis gives $\Gamma_m=2I_{K_m}$, but the next result is stated for $0<\lambda_m\le\lambda_{\min}(\Gamma_m)\le\lambda_{\max}(\Gamma_m)\le\Lambda_m<\infty$. For a coefficient rule $f$, define
\begin{equation}
\mathcal R_T(f)=\E\{f(D)^\top X-V_D\}^2,\qquad a_m(D)=\Gamma_m^{-1}\E(XV_D\given D).\label{eq:app-pairwise-risk}
\end{equation}

\begin{lemma}[Pairwise projection identity]\label{lem:pairwise-pythagoras}
For every measurable $f$, the following identity holds in $[0,\infty]$:
\begin{equation}
\mathcal R_T(f)-\mathcal R_T(a_m)=\E_{Q_T}[(f(D)-a_m(D))^\top\Gamma_m(f(D)-a_m(D))].\label{eq:app-pairwise-pythagoras}
\end{equation}
\end{lemma}

\begin{proof}
Conditional on $D$, the risk is $s^\top\Gamma_ms-2s^\top \E(XV_D\given D)+\E(V_D^2\given D)$. Completing the square gives the conditional minimum at $a_m(D)$ plus the nonnegative quadratic term. The minimum is bounded by $\E(V_D^2\given D)$, which is bounded on $\mathcal D_T$. Integrating the two nonnegative terms and subtracting the finite minimum risk gives \eqref{eq:app-pairwise-pythagoras}. Positive definiteness of $\Gamma_m$ gives uniqueness $Q_T$-almost surely.
\end{proof}

Let $\mathcal S_{P,T}$ be any bounded permutation-invariant sieve and suppose that, on $\mathcal D_T$,
\begin{equation}
\sup_D\|a_m(D)\|\vee\sup_{f\in\mathcal S_{P,T}}\sup_D\|f(D)\|\le M_{m,T},\quad \sup_{u,u'}\|\varphi_m(u)-\varphi_m(u')\|\le B_{\varphi,m},\label{eq:app-sieve-bounds-one}
\end{equation}
\begin{equation}
\sup_{D,u,u'}|\ell_D(u)-\ell_D(u')|\le H_{m,T},\qquad B_{\varphi,m}M_{m,T}\le H_{m,T}.\label{eq:app-sieve-bounds-two}
\end{equation}
Write $\|f-f'\|_{\infty,T}=\sup_{D\in\mathcal D_T}\|f(D)-f'(D)\|_2$.
For integers $B,Q\ge1$, draw iid training groups $D_1,\ldots,D_B\sim Q_T$ and independent evaluation point pairs $(U_{bq},U_{bq}')\sim\nu_{\mathrm q}\otimes\nu_{\mathrm q}$, $b=1,\ldots,B$, $q=1,\ldots,Q$. Set $X_{bq}=\varphi_m(U_{bq})-\varphi_m(U_{bq}')$ and $V_{bq}=\ell_{D_b}(U_{bq})-\ell_{D_b}(U_{bq}')$, and define the ideal clustered empirical risk
\begin{equation}
\mathcal R_{B,Q}(f)=\frac1B\sum_{b=1}^B\frac1Q\sum_{q=1}^Q\{f(D_b)^\top X_{bq}-V_{bq}\}^2.\label{eq:app-clustered-empirical-risk}
\end{equation}
Assume that the infimum is attained and let $\widehat f_{B,P,m}$ be a measurable exact minimizer of $\mathcal R_{B,Q}$ over $\mathcal S_{P,T}$.
Put $\mathfrak a_{P,m,T}^2=\inf_{f\in\mathcal S_{P,T}}\E_{Q_T}\|f-a_m\|^2$ and $\kappa_m=\Lambda_m/\lambda_m$.

\begin{theorem}[Finite-sample risk bound for group-clustered empirical risk minimization]\label{thm:clustered-oracle}
For every $\delta\in(0,1)$, with probability at least $1-\delta$ over the $B$ iid clusters $\mathcal Z_b=\left(D_b,(U_{bq},U_{bq}')_{q=1}^Q\right)$, $b=1,\ldots,B$,
\begin{equation}
\E_{Q_T}\|\widehat f_{B,P,m}-a_m\|^2\le3\kappa_m\mathfrak a_{P,m,T}^2+\frac{128H_{m,T}^2}{\lambda_mB}\log\left\{\frac{2N(H_{m,T}/(BB_{\varphi,m}),\mathcal S_{P,T},\|\cdot\|_{\infty,T})}{\delta}\right\}+\frac{48H_{m,T}^2}{\lambda_mB}.\label{eq:app-clustered-oracle}
\end{equation}
There are $B$ independent training groups; the $BQ$ evaluation pairs are clustered within those groups.
\end{theorem}

\begin{proof}
Write $\widehat f=\widehat f_{B,P,m}$. For $f\in\mathcal S_{P,T}$, set $g_f(D,U,U')=\{f(D)^\top X-V_D\}^2-\{a_m(D)^\top X-V_D\}^2$ and $G_f=\frac1Q\sum_{q=1}^Qg_f(D,U_q,U_q')$. Let $\E$ denote population expectation over one independent cluster, and let $\mathbb P_B$ denote its empirical analogue. Lemma~\ref{lem:pairwise-pythagoras} gives $\E G_f=\E_{Q_T}\{(f-a_m)^\top\Gamma_m(f-a_m)\}\ge0$. Bounds \eqref{eq:app-sieve-bounds-one}--\eqref{eq:app-sieve-bounds-two} imply $|g_f|\le8H_{m,T}^2$ and
\begin{align*}
\E g_f^2\le16H_{m,T}^2\E g_f,\qquad |G_f-\E G_f|\le12H_{m,T}^2,\qquad
\E G_f^2\le16H_{m,T}^2\E G_f.
\end{align*}
For independent centered variables $W_1,\ldots,W_B$ satisfying $|W_b|\le M$ and $v=\sum_{b=1}^B\E W_b^2$, the one-sided Bernstein inequality applied to both signs \citep[Proposition~2.14]{wainwright2019} gives
\[
\Pr\left\{\left|\sum_{b=1}^BW_b\right|\ge x\right\}\le2\exp\left\{-\frac{x^2}{2(v+Mx/3)}\right\},\qquad x>0.
\]
Apply this inequality with $W_b=G_f(\mathcal Z_b)-\E G_f$, $M=12H_{m,T}^2$, and $v\le16BH_{m,T}^2\E G_f$. Together with $\sqrt{xy}\le\gamma x+y/(4\gamma)$ and $\gamma\in(0,1)$, it gives, for fixed $f$ and $t>0$, with probability at least $1-2e^{-t}$,
\begin{equation}
|\mathbb P_B G_f-\E G_f|\le\gamma\E G_f+\frac{16H_{m,T}^2t}{\gamma B}.\label{eq:app-bernstein-relative}
\end{equation}
Let $\mathcal N_\rho$ be a minimal $\rho/B_{\varphi,m}$-net of $\mathcal S_{P,T}$ in $\|\cdot\|_{\infty,T}$. A union bound makes \eqref{eq:app-bernstein-relative} simultaneous on the net with $t=\log(2|\mathcal N_\rho|/\delta)$. Since $|(x-v)^2-(x'-v)^2|\le4H_{m,T}|x-x'|$, extension from the net gives, simultaneously for every $f$,
\begin{equation}
|\mathbb P_B G_f-\E G_f|\le\gamma\E G_f+\frac{16H_{m,T}^2t}{\gamma B}+12H_{m,T}\rho.\label{eq:app-net-extension}
\end{equation}
Exact minimization gives $\mathbb P_BG_{\widehat f}\le\mathbb P_BG_f$ for every comparator $f$. Apply the lower side of \eqref{eq:app-net-extension} to $\widehat f$, the upper side to $f$, take the infimum over $f$, and set $\gamma=1/2$ and $\rho=H_{m,T}/B$. The resulting bound on $\E G_{\widehat f}$, combined with the eigenvalue inequalities in \eqref{eq:app-pairwise-pythagoras}, is exactly \eqref{eq:app-clustered-oracle}.
\end{proof}

\begin{remark}[Approximate computation]\label{rem:approximate-computation}
If evaluations of the Gaussian log integrated likelihood or empirical-risk minimization are approximate, the corresponding excess-risk remainder can be added to the right-hand side of \eqref{eq:app-clustered-oracle}. The following theory assumes exact evaluations and a measurable exact minimizer. The separate centering step additionally uses the spectral-coefficient oracle in Assumption~\ref{ass:exact-coefficient-oracle}.
\end{remark}

To make the oracle inequality explicit, we next verify its approximation and entropy terms for a concrete learner. The following results establish regularity of the spectral coefficient map, replace large network weights by an equivalent bounded parameterization, and construct a padded Deep Sets sieve with uniform approximation and entropy control.

\begin{lemma}[Regularity of the coefficient map]\label{lem:coefficient-map}
Let $B_X\ge1$ satisfy $\sup_G\|X\|_{\mathrm{op}}\le B_X$, and choose a rectangle $\prod_{r=1}^q[\underline s_r,\overline s_r]$, with $\underline s_r<\overline s_r$, containing the compact location domain. For $T\ge1$, normalize every active row by
\begin{equation}
\bar Y_i=\frac{Y_i+T}{2T},\qquad \bar X_{ik}=\frac{X_{ik}+B_X}{2B_X}\ \ (k=1,\ldots,p),\qquad \bar s_{ir}=\frac{s_{ir}-\underline s_r}{\overline s_r-\underline s_r}\ \ (r=1,\ldots,q),\label{eq:app-input-normalization}
\end{equation}
take $\bar Y_i=\bar X_i=\bar s_i=0$ in inactive padded slots, and set $\bar z_i(D)=(b_i,b_i\bar Y_i,b_i\bar X_i^\top,b_i\bar s_i^\top)^\top$ for each slot with binary indicator $b_i\in\{0,1\}$ equal to one for an observed row and zero for a padded row (the mask). Let $\bar z(D)$ be the concatenated padded array. Then $D\mapsto a_m(D)$ is permutation invariant, and there is a constant $C<\infty$, independent of $m$ and $T$, such that, for all $D,D'\in\mathcal D_T$,
\begin{equation}
\sup_{\widetilde D\in\mathcal D_T}\|a_m(\widetilde D)\|_2\le C(1+T^2),\qquad \|a_m(D)-a_m(D')\|_2\le C(1+T^2)\|\bar z(D)-\bar z(D')\|_2 .\label{eq:app-coefficient-lipschitz}
\end{equation}
\end{lemma}

\begin{proof}
For brevity, denote $G_T=C(1+T^2)$. A simultaneous row permutation sends $v_D(\eta)=Y-X\beta$ to $Pv_D(\eta)$ and $K_\vartheta(S)$ to $PK_\vartheta(S)P^\top$. Hence it leaves $\ell_D(\eta)$ invariant for every $\eta$, and thus also leaves its coefficient vector $a_m(D)$ invariant.

First suppose that $D=(G,Y)$ and $D'=(G',Y')$, with $G=(n,S,X)$ and $G'=(n,S',X')$, have the same mask. Put $A=K_\vartheta(S)^{-1}$, $v=Y-X\beta$, $B_\beta=\sup_{\eta\in\Theta}\|\beta\|_2$, $\underline k=\inf_{\eta\in\Theta}e^{\xi_\tau}>0$, and $\kappa=\underline k^{-1}$. Uniformly over $D\in\mathcal D_T$ and $\eta\in\Theta$,
\begin{equation}
\|A\|_{\mathrm{op}}\le\kappa,\qquad \|v\|_2\le\sqrt{n_\star}T+B_XB_\beta\le C(1+T).\label{eq:app-data-derivative-envelope}
\end{equation}
Moreover, $r_\rho'(d)=-3d\rho^{-2}e^{-\sqrt3d/\rho}$. Since $\rho=e^{\xi_\rho}$ ranges over a compact subset of $(0,\infty)$, the location rectangle is bounded, and $r_\rho'(0)=0$, the map $(s_a,s_b)\mapsto r_\rho(\|s_a-s_b\|)$ is continuously differentiable even at coincident locations. If $d_{ab}=\|s_a-s_b\|>0$, then
\begin{equation}
\{D_SK_\vartheta(S)[\dot S]\}_{ab}=e^{\xi_u}r_\rho'(d_{ab})\frac{(s_a-s_b)^\top(\dot s_a-\dot s_b)}{d_{ab}},\label{eq:app-covariance-location-entry-derivative}
\end{equation}
with value zero when $d_{ab}=0$. Because $n\le n_\star$ and $e^{\xi_u}$ is uniformly bounded,
\[
\sup_{\eta\in\Theta}\|D_SK_\vartheta(S)[\dot S]\|_F\le C\|\dot S\|_F.
\]
For the Gaussian log integrated likelihood in \eqref{eq:gp-evidence}, directional differentiation in the three data variables gives
\begin{align}
D_Y\ell_D(\eta)[\dot Y]&=-\langle Av,\dot Y\rangle,\notag\\
D_X\ell_D(\eta)[\dot X]&=\langle Av,\dot X\beta\rangle,\notag\\
D_S\ell_D(\eta)[\dot S]&=\frac12\left\langle Avv^\top A-A,D_SK_\vartheta(S)[\dot S]\right\rangle_F.\label{eq:app-data-directional-derivatives}
\end{align}
The preceding bounds and \eqref{eq:app-data-directional-derivatives} imply the variable-specific bounds
\begin{align}
|D_Y\ell_D(\eta)[\dot Y]|&\le C(1+T)\|\dot Y\|_2,\notag\\
|D_X\ell_D(\eta)[\dot X]|&\le C(1+T)\|\dot X\|_F,\notag\\
|D_S\ell_D(\eta)[\dot S]|&\le C(1+T^2)\|\dot S\|_F.\label{eq:app-variablewise-data-derivatives}
\end{align}
For the last inequality, $\|Avv^\top A-A\|_F\le\|Av\|_2^2+\|A\|_F\le C(1+T^2)$. The corresponding line segments remain in $[-T,T]^n$, the operator-norm ball $\{X:\|X\|_{\mathrm{op}}\le B_X\}$, and the chosen location rectangle, respectively. Integrating \eqref{eq:app-variablewise-data-derivatives} successively along these three segments yields
\begin{equation}
\sup_{\eta\in\Theta}|\ell_D(\eta)-\ell_{D'}(\eta)|\le C\{(1+T)\|Y-Y'\|_2+(1+T)\|X-X'\|_F+(1+T^2)\|S-S'\|_F\}.\label{eq:app-raw-coordinate-lipschitz}
\end{equation}
The normalization in \eqref{eq:app-input-normalization} satisfies $\|Y-Y'\|_2=2T\|\bar Y-\bar Y'\|_2$, $\|X-X'\|_F=2B_X\|\bar X-\bar X'\|_F$, and $\|S-S'\|_F\le B_S\|\bar S-\bar S'\|_F$, where $B_S=\max_r(\overline s_r-\underline s_r)$. Since $T\ge1$, \eqref{eq:app-raw-coordinate-lipschitz} then gives
\begin{equation}
\sup_{\eta\in\Theta}|\ell_D(\eta)-\ell_{D'}(\eta)|\le C(1+T^2)\|\bar z(D)-\bar z(D')\|_2.\label{eq:app-normalized-evidence-lipschitz}
\end{equation}
By Proposition~\ref{prop:gp-spectral-oracle}, $a_m(D)-a_m(D')$ is the vector of nonconstant orthonormal Chebyshev coefficients of $\ell_D-\ell_{D'}$. Bessel's inequality and \eqref{eq:app-normalized-evidence-lipschitz} imply
\begin{equation}
\|a_m(D)-a_m(D')\|_2\le\|\ell_D-\ell_{D'}\|_{L^2(\nu_{\mathrm q})}\le C(1+T^2)\|\bar z(D)-\bar z(D')\|_2.\label{eq:app-coefficient-bessel-lipschitz}
\end{equation}
The same proposition gives $\|a_m(D)\|_2\le CH(D)$. On $\mathcal D_T$, bounded group size and bounded covariates imply $H(D)=1+\|Y\|_2^2+\|X\|_{\mathrm{op}}^2\le C(1+T^2)$, proving the size bound. Finally, if the masks differ, their unscaled binary mask coordinates give $\|\bar z(D)-\bar z(D')\|_2\ge1$. The preceding size bound yields $\|a_m(D)-a_m(D')\|_2\le2C_0(1+T^2)$ for some fixed $C_0$; choosing $C\ge2C_0$ proves \eqref{eq:app-coefficient-lipschitz} for all $D,D'\in\mathcal D_T$.
\end{proof}

Let $d_z=1+p+q$, $\widetilde d=d_z+1$, and $d_{\mathrm{set}}=\max\{n_\star d_z,2\widetilde d+2\}$. An observation-level input vector $\bar z_i(D)$ is called a token. The counts below refer to trainable scalar affine parameters in fixed sparse subnetworks composed of affine maps and rectified linear units (ReLU). Weights shared across observation rows are counted once; fixed row permutations, the fixed summation map, and structural zeros are excluded. Throughout this part, $\sigma(t)=\max\{t,0\}$ is the ReLU activation function.

\begin{lemma}[Equivalent bounded-weight representation]\label{lem:bounded-weight-compilation}
Let $F:\R^{d_0}\to\R^k$ be represented by a finite acyclic affine/ReLU computation graph. Every noninput, nonoutput scalar node is the ReLU of an affine function of its predecessors, and every output node is affine. Suppose the graph has $P$ scalar affine coefficients, all coefficients have magnitude at most $W\ge1$, $L\ge1$, and the nodes admit levels $\lambda(v)\in\{0,\ldots,L\}$ such that input nodes have level zero, every noninput node has level in $\{1,\ldots,L\}$, every output node has level $L$, and every edge $u\to v$ satisfies $\lambda(u)<\lambda(v)$. Then $F$ has an exactly equivalent affine/ReLU realization whose coefficients lie in $[-2,2]$, with at most
\begin{equation}
P+2k\{\lfloor L\log_2W\rfloor+2\}\label{eq:app-bounded-compilation-size}
\end{equation}
scalar coefficients and affine depth at most $L+\lfloor L\log_2W\rfloor+2$. Intermediate affine nodes are permitted in the equivalent graph. The equality of the two realizations holds for every input in $\R^{d_0}$.
\end{lemma}

\begin{proof}
For an edge $u\to v$ with coefficient $w_{vu}$, set $\widetilde w_{vu}=w_{vu}W^{-\{\lambda(v)-\lambda(u)\}}$, and replace the bias $b_v$ by $\widetilde b_v=b_vW^{-\lambda(v)}$. We claim that the transformed value at every node is $\widetilde x_v=W^{-\lambda(v)}x_v$. This is immediate at input nodes. If it holds at all predecessors of a nonoutput node $v$, then its transformed preactivation is
\[
\sum_{u\to v}\widetilde w_{vu}\widetilde x_u+\widetilde b_v=W^{-\lambda(v)}\left(\sum_{u\to v}w_{vu}x_u+b_v\right),
\]
and positive homogeneity of ReLU proves the claim at $v$. The same calculation without ReLU proves it at an output node. Thus the transformed output is $W^{-L}F(x)$. Moreover, every transformed edge coefficient and bias has magnitude at most one, because every noninput node has positive level and every edge raises the level by at least one.
Let $a=\lfloor L\log_2W\rfloor$ and $\beta=W^L2^{-a}\in[1,2)$. Retain the transformed affine output nodes as intermediate affine nodes in the equivalent graph; their coefficients remain among the original $P$. For each transformed output coordinate $y_s$, append the sign split $y_s\mapsto\{\sigma(y_s),\sigma(-y_s)\}$, then $a$ diagonal ReLU layers multiplying both nonnegative channels by two, and finally the linear map $(u_s^+,u_s^-)\mapsto\beta(u_s^+-u_s^-)$. This block multiplies the transformed output exactly by $2^a\beta=W^L$, uses only coefficients in $[-2,2]$, and adds exactly $2k(a+2)$ scalar coefficients and $a+2$ affine layers. Hence the final realization equals $F$ pointwise and satisfies the stated bounds.
\end{proof}

\begin{lemma}[Complexity bounds for a Deep Sets approximation]\label{lem:deep-sets-audit}
Put $N_0=2\widetilde d n_\star+1$ and
\begin{equation}
\mathfrak C_{m,T,\epsilon}=K_m\left(e+G_T+\frac{G_T\sqrt{K_m}}{\epsilon}\right).\label{eq:app-approximation-complexity-index}
\end{equation}
Write $\bar z_i(D)\in[0,1]^{\widetilde d}$ for slot $i$ of the normalized padded array $\bar z(D)$. For every $m\ge1$, $T\ge1$, and $0<\epsilon\le G_T$, there are layered ReLU maps $\Phi_{m,T,\epsilon}:\R^{\widetilde d}\to\R^{N_0K_m}$ and $\rho_{m,T,\epsilon}:\R^{N_0K_m}\to\R^{K_m}$ such that
\begin{equation}
F_{m,T,\epsilon}(D)=\rho_{m,T,\epsilon}\left\{\sum_{i=1}^{n_\star}\Phi_{m,T,\epsilon}(\bar z_i(D))\right\},\qquad \sup_{D\in\mathcal D_T}\|F_{m,T,\epsilon}(D)-a_m(D)\|_2\le\epsilon.\label{eq:app-deep-sets-audit-approximation}
\end{equation}
One pair of such maps has at most
\begin{equation}
P_0(m,T,\epsilon)\le CK_m^{1+d_{\mathrm{set}}/4}G_T^{d_{\mathrm{set}}/2}\epsilon^{-d_{\mathrm{set}}/2}\left\{1+\log\left(\frac{G_T\sqrt{K_m}}{\epsilon}\right)\right\}\label{eq:app-deep-sets-sharp-count}
\end{equation}
scalar coefficients. There is, possibly with a larger polynomial count, a pair satisfying the same approximation for which the total coefficient count $P_{\mathrm a}$, the larger affine depth $L_{\mathrm a}$, and the largest coefficient magnitude $W_{\mathrm a}\ge1$ obey
\begin{equation}
P_{\mathrm a}+L_{\mathrm a}+\log(e+W_{\mathrm a})\le C\mathfrak C_{m,T,\epsilon}^{c_0}\{1+\log\mathfrak C_{m,T,\epsilon}\}^{c_1},\label{eq:app-unbounded-depth-weight-audit}
\end{equation}
where $c_0,c_1,C$ depend only on $n_\star,d_z$ and the fixed normalization.
\end{lemma}

\begin{proof}
Let $\mathcal X=[0,1]^{\widetilde d n_\star}$, let $\mathcal K_T=\overline{\{\pi\bar z(D):D\in\mathcal D_T,\ \pi\in\mathfrak S_{n_\star}\}}$, and, for $\alpha\in\{2,\infty\}$, define $d_{Q,\alpha}([z],[z'])=\min_{\pi\in\mathfrak S_{n_\star}}\|z-\pi z'\|_\alpha$. Thus $\mathcal K_T$ is compact and invariant under slot permutations. The response bound, compact location domain, bounded covariates, and finite collection of masks place it in a finite union of closed mask strata, each with at most $n_\star d_z$ continuous coordinates. Hence, for $0<r\le1$,
\[
N(r,\mathcal K_T/\mathfrak S_{n_\star},d_{Q,\infty})\le N(r,\mathcal K_T/\mathfrak S_{n_\star},d_{Q,2})\le N(r,\mathcal K_T,\|\cdot\|_2)\le Cr^{-n_\star d_z}\le Cr^{-d_{\mathrm{set}}}.
\]
Here the first inequality follows from $d_{Q,\infty}\le d_{Q,2}$.

By Lemma~\ref{lem:coefficient-map}, the $s$th coordinate of $a_m$ induces on the dense set of data orbits in $\mathcal K_T/\mathfrak S_{n_\star}$ a function bounded by $G_T$ and satisfying $|g_s([z])-g_s([z'])|\le G_Td_{Q,2}([z],[z'])$. Permutation invariance permits minimization over the matching permutation in the Lipschitz bound of Lemma~\ref{lem:coefficient-map}; the resulting Lipschitz function extends uniquely to all of $\mathcal K_T/\mathfrak S_{n_\star}$, with the same bounds. The McShane extension theorem \citep[Theorem~6.2]{heinonen2001} yields an extension $\widetilde g_s$ to $\mathcal X/\mathfrak S_{n_\star}$ with the same Lipschitz constant. Truncate it to $[-G_T,G_T]$ and lift it along the quotient map. The resulting invariant function $f_s:\mathcal X\to[-G_T,G_T]$ agrees with the $s$th coordinate of $a_m$ on every data orbit and satisfies
\[
|f_s(z)-f_s(z')|\le G_Td_{Q,2}([z],[z'])\le G_T\sqrt{\widetilde d n_\star}\|z-z'\|_\infty.
\]
Put
\[
L_T=G_T\sqrt{\widetilde d n_\star},\qquad h_s=f_s/L_T,\qquad r_\epsilon=\left\lceil\frac{L_T\sqrt{K_m}}{\epsilon}\right\rceil,\qquad \rho_\epsilon=\frac{1}{2r_\epsilon N_0}.
\]
For $\omega(h,t)=\sup\{|h(z)-h(z')|:z,z'\in\mathcal X,\ \|z-z'\|_\infty\le t\}$, we have $\omega(h_s,t)\le t$. Because $0<\epsilon\le G_T$, both $r_\epsilon\ge1$ and $0<\epsilon/(L_T\sqrt{K_m})\le1$.

We first obtain the sharp unbounded-weight realization by applying quantitative Deep Sets approximation to each coordinate of the coefficient map. Write $[n_\star]=\{1,\ldots,n_\star\}$. Apply \citet[Theorem~2]{siegel2026quantitative} with $\Omega=[0,1]^{\widetilde d}$, set size $n_\star$, partition $\mathcal P=\{[n_\star]\}$, invariant set $\mathcal K_T$, grid resolution $r_\epsilon$, and permutation-invariant scalar target $h_s$. Normalization and padding give the required domain and fixed set size, while compactness and permutation invariance were verified above. Moreover, $\omega(h_s,t)\le t$. The theorem requires the quotient covering number only at the radius $\rho_\epsilon=(2r_\epsilon N_0)^{-1}\le1$, for which the preceding estimate gives
\[
N(\rho_\epsilon,\mathcal K_T/\mathfrak S_{n_\star},d_{Q,\infty})\le Cr_\epsilon^{d_{\mathrm{set}}}.
\]
The theorem then gives a scalar Deep Sets map with latent width $N_0=2\widetilde d n_\star+1$ and error at most
\[
2\omega\left(h_s,\frac{1}{2r_\epsilon}\right)\le\frac1{r_\epsilon}\le\frac{\epsilon}{L_T\sqrt{K_m}}.
\]
If $P_s$ denotes the number of scalar affine parameters in this coordinate network, the architecture stated in that theorem yields
\[
P_s\le C\left\{r_\epsilon^2+r_\epsilon^{\widetilde d+1}+r_\epsilon^{\widetilde d}+r_\epsilon^{d_{\mathrm{set}}/2}(1+\log r_\epsilon)\right\}\le Cr_\epsilon^{d_{\mathrm{set}}/2}(1+\log r_\epsilon),
\]
because $d_{\mathrm{set}}\ge2\widetilde d+2$. Multiplying the scalar output by $L_T$ and placing the $K_m$ coordinate networks in parallel proves \eqref{eq:app-deep-sets-audit-approximation}. Since $\epsilon\le G_T$, the ratio $G_T\sqrt{K_m}/\epsilon$ is at least one and $r_\epsilon\le CG_T\sqrt{K_m}/\epsilon$. Consequently,
\[
P_0(m,T,\epsilon)\le CK_m\left(\frac{G_T\sqrt{K_m}}{\epsilon}\right)^{d_{\mathrm{set}}/2}\left\{1+\log\left(\frac{G_T\sqrt{K_m}}{\epsilon}\right)\right\},
\]
which is \eqref{eq:app-deep-sets-sharp-count}.

For the bounded-weight construction put $r=r_\epsilon$, $B=n_\star+1$, $\delta=1/N_0$, $a=(1-\delta)/2$ and $b=(1+\delta)/2$. For $k\in\{-1,0,\ldots,r\}$ define
\[
p_k(t)=\{\sigma(t-k+b)-\sigma(t-k+a)-\sigma(t-k-a)+\sigma(t-k-b)\}/\delta.
\]
This function equals one on $[k-a,k+a]$, vanishes outside $(k-b,k+b)$ and is affine on the two transition intervals. For each shift $v=0,\ldots,N_0-1$ and multi-index $\bm k\in\{-1,0,\ldots,r\}^{\widetilde d}$ set
\[
\psi_{v,\bm k}(x)=\sigma\left\{\sum_{j=1}^{\widetilde d}p_{k_j}(rx_j-v\delta)-\widetilde d+1\right\}.
\]
A coordinate is in transition when $rx_j-v\delta\in(k+a,k+b)$ for some integer $k$. As $v$ varies, these open intervals in $rx_j$ have length $\delta$ and disjoint interiors. Each scalar coordinate therefore excludes at most one shift, and at most $\widetilde d n_\star$ shifts are excluded for a whole array. At every other shift each token lies on exactly one product of plateaus, including at their endpoints. Its cell indicator equals one and all others vanish.

Enumerate the $M_\epsilon=(r+2)^{\widetilde d}$ cells by $j=0,\ldots,M_\epsilon-1$. The token map $E_{v,r}=\sum_j B^j\psi_{v,j}$ encodes their occupancies $\tau_j$ through the pooled value
\[
c_v(\tau)=\sum_i E_{v,r}(z_i)=\sum_{j=0}^{M_\epsilon-1}\tau_j B^j.
\]
Distinct plateau cells are separated by at least $\delta/r$ in the maximum norm. For each occupied cell, clip its center $(\bm k+v\delta\mathbf 1)/r$ coordinatewise to $[0,1]$. Repeating these centers with the indicated multiplicities gives an array $z_v^\circ(\tau)\in\mathcal X$ at matching distance at most $a/r\le 1/(2r)$ from the input.

For a fixed shift $v$, let $\mathcal R_v$ be the set of occupancy vectors realized by points of $\mathcal K_T$ for which $v$ is good, and write $N_v=|\mathcal R_v|$. For each $\tau\in\mathcal R_v$, choose one $z_{v,\tau}\in\mathcal K_T$ for which $v$ is good and whose occupancy vector is $\tau$. If $\tau\ne\tau'$ and $d_{Q,\infty}([z_{v,\tau}],[z_{v,\tau'}])<\frac{\delta}{r_\epsilon}$, then a minimizing permutation pairs every token with a token in the same core rectangle, because distinct core rectangles are separated by at least $\delta/r_\epsilon$. This forces $\tau=\tau'$, a contradiction. Thus $\{[z_{v,\tau}]:\tau\in\mathcal R_v\}$ is a $\delta/r_\epsilon$-packing. No $d_{Q,\infty}$-ball of radius $\delta/(3r_\epsilon)$ can contain two selected orbits, and hence
\[
N_v\le N\left(\frac{\delta}{3r_\epsilon},\mathcal K_T/\mathfrak S_{n_\star},d_{Q,\infty}\right)\le Cr_\epsilon^{d_{\mathrm{set}}}.
\]

Enumerate $\mathcal R_v=\{\tau^{(v,1)},\ldots,\tau^{(v,N_v)}\}$, put $c_{v,\ell}=c_v(\tau^{(v,\ell)})$, and choose one corresponding center representative $z_v^\circ(\tau^{(v,\ell)})$ for each $\ell$. For every output coordinate $s$, set $y_{s,v,\ell}=h_s\bigl(z_v^\circ(\tau^{(v,\ell)})\bigr)\in[-1,1]$. The value is independent of the chosen ordering because $h_s$ is invariant, and $h_s$ is defined on all of $\mathcal X$. The carry-free base-$B$ representation is injective, so the $c_{v,\ell}$ are distinct integers. With the empty sum interpreted as zero, define
\[
H_{v,\ell}(t)=\sigma\{1-\sigma(t-c_{v,\ell})-\sigma(c_{v,\ell}-t)\}=\sigma(1-|t-c_{v,\ell}|),\qquad I_{s,v}(t)=\sum_{\ell=1}^{N_v}y_{s,v,\ell}H_{v,\ell}(t).
\]
Because distinct integer codes differ by at least one, $H_{v,\ell}(c_{v,\ell'})=\mathbf 1\{\ell=\ell'\}$ and $I_{s,v}(c_{v,\ell})=y_{s,v,\ell}$. Moreover, the centers $c_{v,\ell}$ form a subset of $\mathbb Z$, so $\sum_{\ell=1}^{N_v}H_{v,\ell}(t)\le1$ for every $t\in\R$, and consequently $|I_{s,v}(t)|\le1$.

Let $R_s(t_0,\ldots,t_{N_0-1})=L_T\operatorname{med}_{0\le v<N_0}I_{s,v}(t_v)$. The identities $\max\{u,v\}=\sigma(u-v)+v$ and $\min\{u,v\}=u+v-\max\{u,v\}$ realize the median of the fixed odd number $N_0$ of inputs by a fixed ReLU network. If $v$ is good for $z\in\mathcal K_T$, then invariance and the Lipschitz property of $h_s$ give
\[
\left|I_{s,v}\left(\sum_{i=1}^{n_\star}E_{v,r}(z_i)\right)-h_s(z)\right|\le\frac{1}{2r_\epsilon}.
\]
A strict majority of the shifts are good, so the same bound holds for their median. Duplicate the vector $(E_{0,r_\epsilon},\ldots,E_{N_0-1,r_\epsilon})$ in $K_m$ output blocks to form a token map $\Phi^{\mathrm a}:\R^{\widetilde d}\to\R^{N_0K_m}$, and let the $s$th coordinate of $\rho^{\mathrm a}$ apply $R_s$ to the $s$th block. Then
\[
\sup_{D\in\mathcal D_T}\left\|\rho^{\mathrm a}\left\{\sum_{i=1}^{n_\star}\Phi^{\mathrm a}(\bar z_i(D))\right\}-a_m(D)\right\|_2\le\frac{L_T\sqrt{K_m}}{2r_\epsilon}\le\epsilon.
\]

We now bound the complexity of this second pair. The shifted-grid token maps have constant depth. The one-dimensional trapezoid layers use at most $Cr_\epsilon^2$ scalar affine parameters, the layer forming the $M_\epsilon$ tensor cells uses at most $Cr_\epsilon M_\epsilon$ parameters, and the final code layer uses $M_\epsilon$ parameters; hence their total is at most $C(r_\epsilon M_\epsilon+r_\epsilon^2)$, with coefficient magnitude at most $CB^{M_\epsilon}$. For every $v$, the direct interpolator $I_{s,v}$ has $CN_v$ coefficients and constant depth. Including the median network and final scaling, and using $0\le c_{v,\ell}\le B^{M_\epsilon}-1$ and $|y_{s,v,\ell}|\le1$, the complete parallel pair satisfies
\[
P_{\mathrm a}\le CK_m\{r_\epsilon M_\epsilon+r_\epsilon^2+r_\epsilon^{d_{\mathrm{set}}}\}\le CK_m(1+r_\epsilon)^{d_{\mathrm{set}}},\qquad L_{\mathrm a}\le C,
\]
and
\[
W_{\mathrm a}\le C\{B^{M_\epsilon}+r_\epsilon+L_T\},\qquad \log(e+W_{\mathrm a})\le C(1+r_\epsilon)^{\widetilde d}+C\log(e+r_\epsilon+L_T).
\]
By the definition of $\mathfrak C_{m,T,\epsilon}$, we have $K_m\le\mathfrak C_{m,T,\epsilon}$, $L_T\le C\mathfrak C_{m,T,\epsilon}$, and $r_\epsilon\le C\mathfrak C_{m,T,\epsilon}$. Thus
\[
P_{\mathrm a}+L_{\mathrm a}+\log(e+W_{\mathrm a})\le C\mathfrak C_{m,T,\epsilon}^{d_{\mathrm{set}}+1}.
\]
Thus \eqref{eq:app-unbounded-depth-weight-audit} holds, for example with $c_0=d_{\mathrm{set}}+1$ and $c_1=0$.
\end{proof}

\begin{proposition}[Bounded-weight Deep Sets approximation and entropy]\label{prop:deep-sets-approximation}
For every $m\ge1$, $T\ge1$, and $0<\epsilon\le G_T$, there is a padded permutation-invariant Deep Sets realization $f_{m,T,\epsilon}$, followed by radial projection onto the Euclidean ball of radius $G_T$, such that
\begin{equation}
\sup_{D\in\mathcal D_T}\|f_{m,T,\epsilon}(D)-a_m(D)\|_2\le\epsilon.\label{eq:app-deep-sets-approximation}
\end{equation}
It may be chosen with the sharp unbounded-weight count in \eqref{eq:app-deep-sets-sharp-count}. Moreover, there are fixed constants $c_{\mathrm{app}},c_{\log},C$ such that a realization whose trainable affine coefficients all lie in $[-2,2]$ exists with at most
\begin{equation}
\overline P(m,T,\epsilon)\le C\mathfrak C_{m,T,\epsilon}^{c_{\mathrm{app}}}\{1+\log\mathfrak C_{m,T,\epsilon}\}^{c_{\log}}\label{eq:app-bounded-parameter-count}
\end{equation}
trainable coefficients. Increasing the fixed exponents and $C$ if necessary, take $c_{\mathrm{app}}\ge1$ and $\overline P(m,T,\epsilon)\ge K_m$. Fix sparse affine/ReLU network graphs containing this bounded representation, with a shared token map $\Phi_\theta:\R^{\widetilde d}\to\R^{N_0K_m}$ and a readout $\rho_\theta:\R^{N_0K_m}\to\R^{K_m}$. For $P\ge\overline P(m,T,\epsilon)$, add parameters disconnected from the output if exactly $P$ parameters are desired. For the resulting $P$ trainable affine coefficients $\theta\in[-2,2]^P$, define
\[
f_\theta(D)=\operatorname{proj}_{G_T}\left[\rho_\theta\left\{\sum_{i=1}^{n_\star}\Phi_\theta(\bar z_i(D))\right\}\right],\qquad \mathcal S_{P,m,T,\epsilon}^{\mathrm{DS}}=\{f_\theta:\theta\in[-2,2]^P\},
\]
where $\operatorname{proj}_{G_T}$ is metric projection onto the Euclidean ball of radius $G_T$. Then, for every $\delta>0$,
\begin{equation}
\log N(\delta,\mathcal S_{P,m,T,\epsilon}^{\mathrm{DS}},\|\cdot\|_{\infty,T})\le CP^2\log\left(e+\frac{P(T+1)}{\delta}\right).\label{eq:app-deep-sets-entropy}
\end{equation}
\end{proposition}

\begin{proof}
Equip the observation map and the map applied after summation from Lemma~\ref{lem:deep-sets-audit} with their ordinary affine-layer gradings, placing inputs at level $0$, every noninput node at a positive level, and outputs at the terminal level; for a purely affine map, take the terminal level to be $1$. Then apply Lemma~\ref{lem:bounded-weight-compilation} separately to the token map and readout. Their output dimensions are $N_0K_m$ and $K_m$, respectively, so the bounded-weight representation adds at most $CK_m\{1+L_{\mathrm a}\log(e+W_{\mathrm a})\}$ coefficients. Both maps are preserved pointwise, and the fixed summation map $(v_1,\ldots,v_{n_\star})\mapsto\sum_i v_i$ has no trainable coefficients and operator norm bounded by a constant depending only on $n_\star$. Hence the transformed network remains an exact Deep Sets realization. Combining this bound with \eqref{eq:app-unbounded-depth-weight-audit} proves \eqref{eq:app-bounded-parameter-count} after increasing the fixed exponents. Since $a_m(D)$ lies in the radius-$G_T$ ball and metric projection onto a closed Euclidean ball is nonexpansive, radial projection preserves the approximation error.
For the entropy bound, unroll the shared token network over the fixed $n_\star$ rows. The scalar graph, including the fixed sums on active wires, has at most $CP$ edge and bias slots. In topological order, let $A$ bound one and the magnitudes of all activations processed for two parameter vectors, and let $D$ bound their differences divided by $u=\|\theta-\theta'\|_\infty>0$. The normalized input gives $A=1$, $D=0$ initially. At a node with $e$ slots, coefficient magnitudes at most two and the Lipschitz property of ReLU give an activation bound $2eA$ and a scaled difference bound $2eD+eA$. Updating both maxima multiplies $A+D$ by at most $1+3e$. Since $\sum e\le CP$, their product bound is $\prod(1+3e)\le\exp(CP)$. The Euclidean output factor $\sqrt{K_m}\le\sqrt P$ is absorbed into the exponential, and radial projection is nonexpansive. Hence the parameter-to-function map is $e^{CP}$-Lipschitz in $\|\cdot\|_{\infty,T}$. A grid in $[-2,2]^P$ gives, for every $\delta>0$,
\[
\log N(\delta,\mathcal S_{P,m,T,\epsilon}^{\mathrm{DS}},\|\cdot\|_{\infty,T})
\le P\log(1+4e^{CP}/\delta)
\le CP^2+P\log(1+4/\delta)
\le C'P^2\log\{e+P(T+1)/\delta\},
\]
using $P,T\ge1$. This proves \eqref{eq:app-deep-sets-entropy}.
\end{proof}

The preceding oracle and approximation results control coefficient risk under the truncated simulator law. To use that control for the accumulated score for the analysis sample, we next state the exact auxiliary information used for centering and quantify how simulator risk transfers to the target distribution.

\begin{assumption}[Exact spectral-coefficient oracle]\label{ass:exact-coefficient-oracle}
For every $m\ge1$ and every auxiliary group $D$, an oracle returns the exact population coefficient vector
\begin{equation}
\mathcal O_m(D)=a_m(D)=\Gamma_m^{-1}\E\left([\varphi_m(U)-\varphi_m(U')] [\ell_D(U)-\ell_D(U')]\given D\right),\label{eq:app-coefficient-oracle}
\end{equation}
where $U,U'\overset{\mathrm{iid}}{\sim}\nu_{\mathrm q}$. The returned vector is exact, with no quadrature, Monte Carlo, or numerical integrated likelihood-evaluation error. The auxiliary groups are iid draws from $P_0$ and are jointly independent of the training and analysis samples. For each auxiliary group, the oracle output is a deterministic measurable function of that group. This assumption is stronger than exact evaluation of $\ell_D(\eta)$ at finitely many evaluation points.
\end{assumption}

\begin{proposition}[Coefficient error under the target distribution and centering]\label{prop:deployment-centering}
Let $\widehat f$ be a possibly training-dependent measurable coefficient rule. Assume that $P_{0,T}\ll Q_T$ and $\left\|\frac{dP_{0,T}}{dQ_T}\right\|_\infty\le\Lambda_T$, and define $\operatorname{Tail}_{m,T}=\E_0[\|\widehat f(D)-a_m(D)\|^2\,1_{\mathcal D_T^c}]$.
Conditional on training, the following bound holds in $[0,\infty]$:
\begin{equation}
\E_0\|\widehat f-a_m\|^2\le\Lambda_T\E_{Q_T}\|\widehat f-a_m\|^2+\operatorname{Tail}_{m,T}.\label{eq:app-deployment-transfer}
\end{equation}
For centering, assume $C\ge1$ and $\E_0(\|\widehat f-a_m\|^2\given\mathcal T)<\infty$ almost surely. Under Assumption~\ref{ass:exact-coefficient-oracle}, let $D_1^{\mathrm{aux}},\ldots,D_C^{\mathrm{aux}}\sim P_0$ be an independent auxiliary sample with oracle outputs $\mathcal O_m(D_c^{\mathrm{aux}})=a_m(D_c^{\mathrm{aux}})$, and define
\begin{equation}
\widehat b_C=\frac1C\sum_{c=1}^C\{\widehat f(D_c^{\mathrm{aux}})-a_m(D_c^{\mathrm{aux}})\},\qquad \widehat f^\circ(D)=\widehat f(D)-\widehat b_C.\label{eq:app-centered-encoder}
\end{equation}
Let $\mathcal C=(D_1^{\mathrm{aux}},\ldots,D_C^{\mathrm{aux}})$, let $\E_{\mathrm{aux}}$ denote expectation over this auxiliary sample, define $\mu_{B,m}^{\circ}=\|\E_0\{\widehat f^\circ(D)-a_m(D)\given\mathcal T,\mathcal C\}\|$, and define $\sigma_{B,m}^{\circ\,2}$ by the analogous conditionally centered second moment. Then
\begin{equation}
\E_{\mathrm{aux}}\{(\mu_{B,m}^{\circ})^2\given\mathcal T\}=\frac{\sigma_{B,m}^2}{C},\qquad \sigma_{B,m}^{\circ}=\sigma_{B,m}.\label{eq:app-centering-rate}
\end{equation}
\end{proposition}

\begin{proof}
Split the expectation under the target distribution over $\mathcal D_T$ and its complement, and use the likelihood-ratio bound on the first part to obtain \eqref{eq:app-deployment-transfer}. For centering, let $b=\E_0(\widehat f-a_m\given\mathcal T)$. Given training and the auxiliary sample, the target mean error is $b-\widehat b_C$. Conditional on training, $\widehat b_C-b$ averages $C$ independent centered vectors. Their cross terms integrate to zero, so $\E_{\mathrm{aux}}(\|b-\widehat b_C\|^2\given\mathcal T)=\sigma_{B,m}^2/C$. Subtraction of the constant $\widehat b_C$ leaves the conditional variance under the target distribution unchanged.
\end{proof}

It remains to control the likelihood ratio on the truncated data and the error under the target distribution outside the truncation set. The next lemma supplies both bounds, after which the clustered empirical-risk inequality yields the coefficient error rate under the target distribution.

\begin{lemma}[Gaussian density-ratio and truncation-tail bounds]\label{lem:gaussian-transfer-tail}
Suppose the simulator first draws $G\sim Q_G$, then draws $\widetilde\eta\sim q_{\mathrm{sim}}$ independently of $G$, where $q_{\mathrm{sim}}$ is a probability density on $\Theta$, and finally draws $Y\given G,\widetilde\eta\sim P_{\widetilde\eta}(\cdot\given G)$. Thus
\begin{equation}
\mathsf Q(dG,dy)=Q_G(dG)\overline p_{\mathrm{sim}}(y\given G)dy,\qquad \overline p_{\mathrm{sim}}(y\given G)=\int_\Theta p_\eta(y\given G)q_{\mathrm{sim}}(\eta)\dd\eta.\label{eq:app-simulator-mixture-density}
\end{equation}
Under Conditions A1--A2, there are constants $C,c_\Lambda,c_{\mathrm{tail}}>0$, independent of $m$ and $T$, such that for every $T\ge1$,
\begin{equation}
P_{0,T}\ll Q_T,\qquad \left\|\frac{dP_{0,T}}{dQ_T}\right\|_\infty\le C e^{c_\Lambda T^2}.\label{eq:app-density-ratio-rate}
\end{equation}
Moreover, if a possibly training-dependent measurable coefficient rule $f_T$ satisfies, pathwise, the global radial bound $\sup_D\|f_T(D)\|_2\le G_T\le C(1+T^2)$, then uniformly in $m$,
\begin{equation}
\E_0[\|f_T(D)-a_m(D)\|_2^2 1_{\mathcal D_T^c}]\le C e^{-c_{\mathrm{tail}}T^2}.\label{eq:app-truncation-tail-rate}
\end{equation}
In particular, every radially projected rule in $\mathcal S_{P,m,T,\epsilon}^{\mathrm{DS}}$ satisfies the premise of \eqref{eq:app-truncation-tail-rate}.
\end{lemma}

\begin{proof}
Set $\underline k=\inf_{\eta\in\Theta}e^{\xi_\tau}>0$, $\overline k=\sup_{\eta\in\Theta}e^{\xi_\tau}+n_\star\sup_{\eta\in\Theta}e^{\xi_u}<\infty$, and $\mu_\star=\sup_{G,\eta\in\Theta}\|X\beta\|_2<\infty$. For every admissible $G$, every $\eta\in\Theta$, and every $y\in\R^n$, the Gaussian density satisfies
\begin{equation}
(2\pi\overline k)^{-n/2}\exp\left[-\frac{(\|y\|_2+\mu_\star)^2}{2\underline k}\right]\le p_\eta(y\given G)\le(2\pi\underline k)^{-n/2}.\label{eq:app-uniform-gaussian-density-envelope}
\end{equation}
Indeed, all eigenvalues of $K_\vartheta(S)$ lie in $[\underline k,\overline k]$, and $\|y-X\beta\|_2\le\|y\|_2+\mu_\star$. Integrating the lower bound in \eqref{eq:app-uniform-gaussian-density-envelope} against $q_{\mathrm{sim}}$ and using $n\le n_\star$ gives
\begin{equation}
\frac{p_{\eta_0}(y\given G)}{\overline p_{\mathrm{sim}}(y\given G)}\le\left(\frac{\overline k}{\underline k}\right)^{n/2}\exp\left[\frac{(\|y\|_2+\mu_\star)^2}{2\underline k}\right]\le C e^{c_\Lambda T^2},\qquad \|y\|_\infty\le T.\label{eq:app-untruncated-density-ratio-bound}
\end{equation}
On $\mathcal D_T$, cancellation of the common design law gives
\begin{equation}
\frac{dP_{0,T}}{dQ_T}(G,y)=\frac{\mathsf Q(\mathcal D_T)}{P_0(\mathcal D_T)}\frac{p_{\eta_0}(y\given G)}{\overline p_{\mathrm{sim}}(y\given G)}.\label{eq:app-conditioned-density-ratio-formula}
\end{equation}
Since $P_0(\mathcal D_T)\ge P_0(\mathcal D_1)>0$ for $T\ge1$ and $\mathsf Q(\mathcal D_T)\le1$, equations~\eqref{eq:app-untruncated-density-ratio-bound}--\eqref{eq:app-conditioned-density-ratio-formula} prove \eqref{eq:app-density-ratio-rate}.

For the tail bound, let $M=\|Y\|_\infty$. Conditional on $G$, every coordinate of $Y$ has mean bounded in absolute value by $\mu_\star$ and variance at most $\overline k$. A union bound and the Gaussian tail inequality then yield, after changing constants to cover all $T\ge1$,
\begin{equation}
P_0(M>T)\le C e^{-c_0T^2}.\label{eq:app-uniform-response-tail}
\end{equation}
The tail-integration identity and \eqref{eq:app-uniform-response-tail} imply $\E_0[(1+M^4)1_{\{M>T\}}]\le C(1+T^4)e^{-c_0T^2}\le C e^{-c_1T^2}$. Proposition~\ref{prop:gp-spectral-oracle}, boundedness of $X$, and $n\le n_\star$ give $\|a_m(D)\|_2\le C(1+\|Y\|_2^2)\le C(1+M^2)$, uniformly in $m$. Hence
\begin{align}
\E_0[\|f_T-a_m\|_2^2 1_{\mathcal D_T^c}]&\le2G_T^2P_0(M>T)+2\E_0[\|a_m(D)\|_2^2 1_{\{M>T\}}]\notag\\&\le C(1+T^4)e^{-c_0T^2}+C\E_0[(1+M^4)1_{\{M>T\}}]\le C e^{-c_{\mathrm{tail}}T^2},\label{eq:app-tail-rate-calculation}
\end{align}
which proves \eqref{eq:app-truncation-tail-rate}. The final assertion follows because the radial projection in Proposition~\ref{prop:deep-sets-approximation} bounds the output by $G_T$ for every input, including inputs outside $\mathcal D_T$.
\end{proof}

\begin{corollary}[Coefficient error rate under the target distribution]\label{cor:deployment-coefficient-rate}
Let $P\ge\overline P(m,T,\epsilon)$, set $\mathcal S_{P,T}=\mathcal S_{P,m,T,\epsilon}^{\mathrm{DS}}$, and let $\widehat f=\widehat f_{B,P,m}$ be the measurable exact minimizer in Theorem~\ref{thm:clustered-oracle}. Then, for $\delta_B\in(0,1)$, at confidence level $1-\delta_B$,
\begin{align}
e_{B,P,m,T}^2:=\E_0\|\widehat f-a_m\|_2^2&\le C\Lambda_T\bigg[\epsilon^2+\frac{H_{m,T}^2}{B}\bigg\{P^2\log\left(e+\frac{P(T+1)BB_{\varphi,m}}{H_{m,T}}\right)\notag\\
&\qquad+\log\frac{2}{\delta_B}+1\bigg\}\bigg]+\operatorname{Tail}_{m,T}.\label{eq:app-deployment-coefficient-rate}
\end{align}
\end{corollary}

\begin{proof}
Proposition~\ref{prop:deep-sets-approximation} gives $\mathfrak a_{P,m,T}\le\epsilon$ and the entropy bound required in Theorem~\ref{thm:clustered-oracle}. Substitute these bounds into \eqref{eq:app-clustered-oracle}, use $\Gamma_m=2I_{K_m}$, and apply \eqref{eq:app-deployment-transfer}.
\end{proof}

We can now choose the basis resolution, sieve accuracy, network size, training sample size, and auxiliary sample size jointly so that every term in the score-error bound vanishes.

\begin{corollary}[Explicit training rates for accumulated score control]\label{cor:explicit-training-rate}
Under Conditions A1--A2, assume additionally that $\Theta$ is a compact hyperrectangle and that the training simulator draws $G\sim Q_G$ with bounded covariates and $\widetilde\eta\sim q_{\mathrm{sim}}$ independently of $G$, where $q_{\mathrm{sim}}$ is bounded below on $\Theta$. Also assume access to the exact spectral-coefficient oracle specified in Assumption~\ref{ass:exact-coefficient-oracle}. Lemma~\ref{lem:gaussian-transfer-tail} gives constants $c_\Lambda,c_{\mathrm{tail}}>0$ such that
\begin{equation}
\Lambda_T\le Ce^{c_\Lambda T^2},\qquad \operatorname{Tail}_{m,T}\le Ce^{-c_{\mathrm{tail}}T^2}.
\label{eq:app-transfer-tail-rates}
\end{equation}
Let $a_\eta=d_\eta/2+2$. Choose $\kappa_T>(2a_\eta+6)/c_{\mathrm{tail}}$, put $\lambda_{\kappa_T}=c_\Lambda\kappa_T/2$ and $c_\epsilon=a_\eta+3+\lambda_{\kappa_T}$, and take
\begin{align}
m_J&=\lceil c_0\log J\rceil,\quad c_0>\frac{1}{2\log\varrho},\qquad
t_J=\sqrt{\kappa_T\log\log J},\qquad r_J=(\log J)^{-(a_\eta+2)},
\label{eq:app-explicit-rate-one}\\
\epsilon_J&=(\log J)^{-c_\epsilon},\qquad
P_J=\left\lceil e^{\sqrt{\log J}}\right\rceil,\qquad
B_J^{\mathrm{tr}}=J,\qquad C_J=\left\lceil\frac{J}{(\log J)^3}\right\rceil.
\label{eq:app-explicit-rate-two}
\end{align}
These schedules apply for all sufficiently large $J$, when $t_J\ge1$, $m_J\ge1$ and $0<\epsilon_J\le G_{t_J}$. Fix any integer $Q\ge1$. Use the bounded Deep Sets sieve $\mathcal S_{P_J,m_J,t_J,\epsilon_J}^{\mathrm{DS}}$ with $B_J^{\mathrm{tr}}$ independent accepted training groups from $Q_{t_J}$. Equivalently, obtain these groups by rejection sampling from $\mathsf Q$ until $B_J^{\mathrm{tr}}$ groups in $\mathcal D_{t_J}$ have been accepted. Use also $C_J$ independent auxiliary groups from $P_0$ whose exact spectral coefficients are supplied by the oracle. Let $\widehat f_J$ be a measurable exact minimizer of $\mathcal R_{B_J^{\mathrm{tr}},Q}$ over this sieve, let $\widehat f_J^\circ$ be its centered version from \eqref{eq:app-centered-encoder}, and define $\widehat\ell_J(D,\eta)=\widehat f_J^\circ(D)^\top\varphi_{m_J}(\eta)$. Then
\begin{equation}
\sqrt J\,A_{1,m_J}\mu_{B_J^{\mathrm{tr}},m_J}^{\circ}+A_{1,m_J}\sigma_{B_J^{\mathrm{tr}},m_J}^{\circ}\longrightarrow0\label{eq:app-learner-score-rate}
\end{equation}
in probability. Together with \eqref{eq:app-dictionary-score-rate}, this implies $Z_J=o_P(1)$.
\end{corollary}

\begin{proof}
The two transfer bounds in \eqref{eq:app-transfer-tail-rates} are exactly \eqref{eq:app-density-ratio-rate} and \eqref{eq:app-truncation-tail-rate} from Lemma~\ref{lem:gaussian-transfer-tail}. On $\mathcal D_T$, $|\ell_D(u)-\ell_D(u')|\le C(1+T^2)$, while clipping and Cauchy--Schwarz give $H_{m,T}\le C(1+T^2)(1+B_{\varphi,m})$. Proposition~\ref{prop:gp-spectral-oracle} gives
\[
K_{m_J}\asymp(\log J)^{d_\eta},\qquad B_{\varphi,m_J}\lesssim(\log J)^{d_\eta/2},\qquad A_{1,m_J}\lesssim(\log J)^{a_\eta}.
\]
Because $K_{m_J}$, $G_{t_J}$, and $\epsilon_J^{-1}$ are polylogarithmic, the complexity index $\mathfrak C_{m_J,t_J,\epsilon_J}$ in \eqref{eq:app-approximation-complexity-index} is polylogarithmic. Hence $\overline P(m_J,t_J,\epsilon_J)$ is bounded by a fixed power of $\log J$ and $\log\log J$, and $P_J\ge\overline P(m_J,t_J,\epsilon_J)$ eventually.
The first rate in \eqref{eq:app-transfer-tail-rates} and the definition of $\lambda_{\kappa_T}$ give
\[
\Lambda_{t_J}\epsilon_J^2\lesssim(\log J)^{-2(a_\eta+3)}=o(r_J^2),
\]
and the second rate gives $\operatorname{Tail}_{m_J,t_J}\lesssim(\log J)^{-c_{\mathrm{tail}}\kappa_T}=o(r_J^2)$. The entropy term in \eqref{eq:app-deployment-coefficient-rate} is bounded, up to a polylogarithmic factor, by $J^{-1}\exp\{2\sqrt{\log J}\}=o(r_J^2)$. Applying Corollary~\ref{cor:deployment-coefficient-rate} with failure probability $1/J$ then gives $e_{B_J^{\mathrm{tr}},P_J,m_J,t_J}=O_P(r_J)$. Global clipping bounds $\|\widehat f_J\|$ by $G_{t_J}$, while $\|a_{m_J}(D)\|\le CH(D)$ and $\E_0 H(D)^2<\infty$ under the Gaussian model. Thus the conditional second moment required for \eqref{eq:app-centering-rate} is finite. Consequently,
\[
A_{1,m_J}\sigma_{B_J^{\mathrm{tr}},m_J}^{\circ}=A_{1,m_J}\sigma_{B_J^{\mathrm{tr}},m_J}\le A_{1,m_J}e_{B_J^{\mathrm{tr}},P_J,m_J,t_J}=O_P\{(\log J)^{-2}\}=o_P(1).
\]
For the centered mean, \eqref{eq:app-centering-rate} yields
\[
\E\{JA_{1,m_J}^2(\mu_{B_J^{\mathrm{tr}},m_J}^{\circ})^2\given\mathcal T\}\le\frac{JA_{1,m_J}^2e_{B_J^{\mathrm{tr}},P_J,m_J,t_J}^2}{C_J}=O_P\{(\log J)^{-1}\}=o_P(1),
\]
where the expectation is over the auxiliary sample. Write $V_J$ for the conditional moment on the left. Conditional Markov's inequality gives, for every $u,v>0$,
\[
\Pr\{\sqrt{J} A_{1,m_J}\mu_{B_J^{\mathrm{tr}},m_J}^{\circ}>u\}
\le \Pr(V_J>v)+v/u^2.
\]
Letting $J\to\infty$ and then $v\downarrow0$ proves \eqref{eq:app-learner-score-rate}. Apply Proposition~\ref{prop:learned-score-certificate} to $\widehat f_J^\circ$, conditioning on the sigma-field generated by the training and auxiliary samples. Theorem~\ref{thm:gp-zeta} and \eqref{eq:app-dictionary-score-rate} then imply $Z_J=o_P(1)$.
\end{proof}

The score condition now implies asymptotic posterior equivalence.

\begin{proof}[Completion of the proof of Theorem~\ref{thm:posterior-transfer}, part~\textup{(ii)}]
Corollary~\ref{cor:explicit-training-rate} gives $Z_J=o_P(1)$ under the joint law of the training, auxiliary, and analysis samples. Part~\textup{(i)} of Theorem~\ref{thm:posterior-transfer} therefore gives the asserted common BvM limit and total-variation equivalence for this learner, completing part~\textup{(ii)}. Separately, contraction of total variation under $K_J$, applied to the signed measure $\widehat\Pi_J-\Pi_J$, gives \eqref{eq:end-to-end-predictive-contraction}.
\end{proof}

\section{Additional details for the simulation study}\label{app:simulation-details}

\subsection{Basis Expansion and Network Architecture}

Each coordinate of $\eta$ is affinely mapped to $[-1,1]$. We use the orthonormalized Chebyshev functions $\psi_0(x)=1$ and $\psi_k(x)=\sqrt2T_k(x)$ for $k\ge1$, and form their tensor products up to degree $7$ in each of the three coordinates. After removing the constant term, the basis contains $K=(7+1)^3-1=511$ basis functions.

Observation-level features comprise the response, its square, centered spatial coordinates, nearest-neighbor distances, and local squared increments. Group-level features summarize the spatial layout and a $12$-bin empirical semivariogram with pair proportions. A componentwise invertible affine transformation uses means and scales estimated from $10{,}000$ independent calibration groups and is held fixed during training and evaluation. Responses are not centered or scaled to unit variance separately within each group.

The Set Transformer uses three pre-normalized self-attention blocks of width $192$ with six heads, distance-based attention biases, and pooling by multihead attention with one seed vector. A feed-forward readout maps the pooled representation and group features to the $511$ basis coefficients. The network has $2{,}668{,}849$ trainable parameters.

\subsection{Pairwise training}
Our simulation-based training protocol follows common practice in recent Transformer-based Bayesian learning studies \citep[e.g.,][]{wakayama2026incontext,ma2026optimal}.

The generating parameter of each training group is sampled uniformly from $\Theta$. Independently, $Q=64$ evaluation parameter pairs per group enter the pairwise loss. Pairwise residuals are divided by the fixed scale $s_{\mathrm{pair}}=134.680733$, estimated as the root mean square of exact log integrated likelihood differences on a separate set of $10{,}000$ independent groups with $32$ pairs per group. This fixed rescaling does not change the population minimizer; network outputs remain in the original log integrated likelihood units.

We use AdamW with base learning rate $10^{-3}$, linear warmup and cosine decay, global gradient clipping at $1$, and an effective batch size of $256$ groups accumulated from physical batches of $64$. For a bank of $B_{\mathrm{tr}}(J)=2000J$ independent training groups, the number of optimizer updates is
\begin{equation}
U_J=\max\left\{\left\lceil\frac{20B_{\mathrm{tr}}(J)}{256}\right\rceil,\,30000\right\}.
\label{eq:simulation-training-updates}
\end{equation}
The minimum applies at $J=10,30,100$, so these banks receive more than $20$ expected presentations per group. Three independently initialized networks are fitted at every training size. Configuration and checkpoint selection rely solely on independent pairwise validation; checkpoints minimize unscaled MSE on $10{,}000$ validation groups. All three fits are retained, and final posterior diagnostics are not used for selection.

\subsection{Exact posterior and numerical diagnostics}

For design $r$, let $N_{r,J}$ be the number of the first $J$ analysis groups assigned to that design and let $C_{r,J}=\sum_{j:R_j=r}Y_jY_j^\top$.
Up to an additive constant independent of $\eta$, the exact accumulated log integrated likelihood is
\begin{equation}
    L_J(\eta)=-\frac12\sum_{r=1}^{32}\left[N_{r,J}\log|K_\eta(S^{(r)})|+\operatorname{tr}\{K_\eta(S^{(r)})^{-1}C_{r,J}\}\right].
\label{eq:app-panel-evidence}
\end{equation}
This representation permits exact evaluation without retaining all fields used for analysis.

The one-group Fisher information is computed by averaging the conditional Gaussian information over the $32$ equally likely designs. For covariance coordinates $a$ and $b$, we have $(I_0)_{ab}=\frac1{32}\sum_{r=1}^{32}\frac12\operatorname{tr}\{K_{0,r}^{-1}K_{a,0,r}K_{0,r}^{-1}K_{b,0,r}\}$. The score sum defining $\Delta_J$ is evaluated from the same sufficient statistics.

Posterior integrals are evaluated in $\eta$ coordinates by scrambled-Sobol importance integration, using a mixture of a uniform distribution on $\Theta$, the BvM Gaussian, and mode-centered multivariate $t$ distributions. Modes are located by bounded optimization from interior and boundary starting points. Final estimates average four independent scrambles of $2^{16}$ points each, checked against the preceding $2^{15}$-point stage. For TV calculations, the exact and learned posterior densities are zero outside $\Theta$, while the BvM Gaussian remains untruncated.

The maximum observed QMC variation in TV was $0.00085731$, and the maximum discrepancy against an independent exact reference was $0.00015598$. Independent checks used composite Gauss--Legendre integration over the full parameter box, with additional checks for mode-search warnings and multiple candidates. One learned posterior at $J=10$ had two candidate modes of similar height, both included in the numerical checks.

For the approximate posterior, let $\widehat\mu_J$ and $\widehat\Sigma_J$ denote the mean and covariance of $T_J(\eta)$. The reported center and covariance errors are
\begin{equation}
e_{\mu,J}=\left\|I_0^{1/2}\{\widehat\mu_J-I_0^{-1}\Delta_J\}\right\|_2,\qquad e_{\Sigma,J}=\left\|I_0^{1/2}\widehat\Sigma_JI_0^{1/2}-I_3\right\|_{\mathrm F}.\label{eq:app-center-covariance}\end{equation}

\begin{figure}[t]
    \centering
    \includegraphics[width=0.7\linewidth]{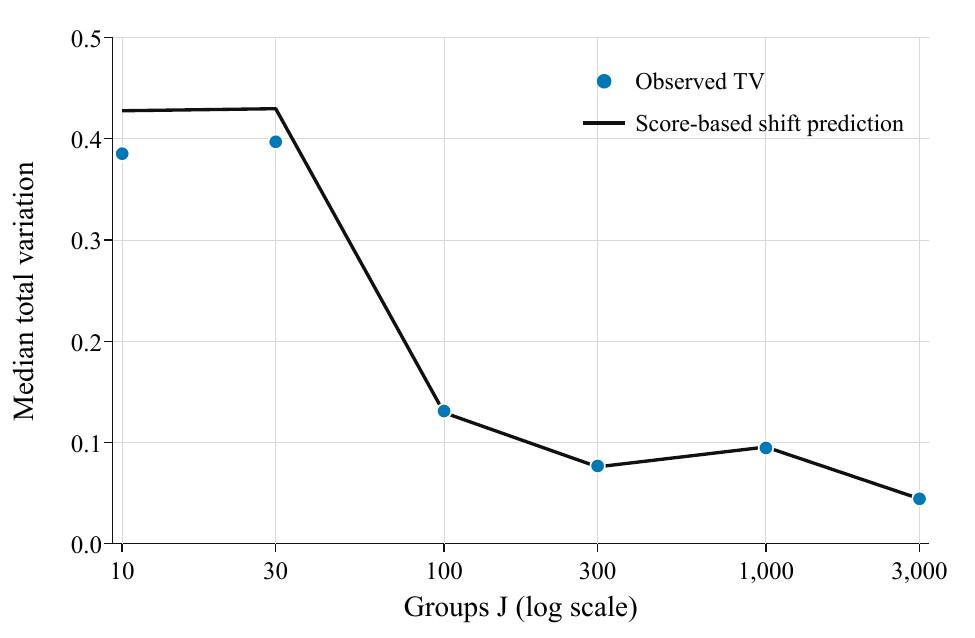}
    \caption{Median observed learned-to-exact TV and the score-based Gaussian shift prediction $d_J^{\mathrm{shift}}$ in \eqref{eq:simulation-score-shift}, pooled over three fits and $40$ common simulated data sequences.}
    \label{fig:score-shift}
\end{figure}

To examine the center-shift mechanism in Proposition~\ref{prop:score-discrepancy-shift}, we compute the normalized accumulated score discrepancy at the truth and its Gaussian shift prediction,
\begin{equation}
\mathcal B_J=J^{-1/2}\{\nabla_\eta\widehat L_J(\eta_0)-\nabla_\eta L_J(\eta_0)\},\qquad
d_J^{\mathrm{shift}}=2\Phi\!\left(\frac{\sqrt{\mathcal B_J^\top I_0^{-1}\mathcal B_J}}{2}\right)-1.
\label{eq:simulation-score-shift}
\end{equation}
Here $\Phi$ is the standard normal distribution function. Figure~\ref{fig:score-shift} shows close agreement at moderate and large $J$, including the increase from $J=300$ to $1000$. At $J=3000$, both medians round to $0.0444$, and the median within-evaluation absolute difference is $0.0011$. This agreement is consistent with the locally linear center-shift mechanism.

\subsection{A Fixed Learner under Growing $J$}\label{app:fixed-learner-ablation}

For a fixed learner, a nonzero per-group mean score error at the truth accumulates at rate $\sqrt J$ on the local score scale. To study how aggregation affects the fitted networks, we take each fit's selected $J=1000$ checkpoint, trained on $2\times10^6$ independent groups, and apply it unchanged at every $J$. Table~\ref{tab:app-fixed-triangular} compares it with the main schedule $B_{\mathrm{tr}}(J)=2000J$, reporting learned-to-exact distances and the center errors in \eqref{eq:app-center-covariance}.

\begin{table}[t]
\centering
\begin{tabular}{rrrrrr}
\toprule
$J$ & $B_{\mathrm{tr}}(J)$ & \multicolumn{2}{c}{$d_J^{\mathrm{LE}}$} & \multicolumn{2}{c}{Center error} \\
\cmidrule(lr){3-4}\cmidrule(lr){5-6}
& & Fixed $2\times10^6$ & $J$-dependent & Fixed $2\times10^6$ & $J$-dependent \\
\midrule
10    & $20{,}000$      & 0.0279 & 0.3852 & 0.2296 & 0.9591 \\
30    & $60{,}000$      & 0.0309 & 0.3970 & 0.1251 & 0.9582 \\
100   & $200{,}000$     & 0.0356 & 0.1311 & 0.1019 & 0.3431 \\
300   & $600{,}000$     & 0.0570 & 0.0768 & 0.1394 & 0.2019 \\
1,000 & $2{,}000{,}000$ & 0.0946 & 0.0946 & 0.2223 & 0.2223 \\
3,000 & $6{,}000{,}000$ & 0.1617 & 0.0444 & 0.4039 & 0.1069 \\
\bottomrule
\end{tabular}
\caption{Comparison with a fixed trained learner. Entries are medians over three independent fits crossed with $40$ common nested simulated data sequences. Center error is measured relative to the BvM Gaussian center, as in \eqref{eq:app-center-covariance}. The two learners coincide at $J=1000$ by construction.}
\label{tab:app-fixed-triangular}
\end{table}

Because the same network is used at every $J$, its column isolates the effect of aggregation: $d_J^{\mathrm{LE}}$ rises monotonically from $0.028$ at $J=10$ to $0.162$ at $J=3000$, and, after an initial decrease, its center error roughly quadruples from $0.10$ at $J=100$ to $0.40$ at $J=3000$. The fixed learner is the more accurate of the two at small $J$, but this advantage reverses after the common anchor at $J=1000$; at $J=3000$, the main schedule attains $d_J^{\mathrm{LE}}=0.044$ and center error $0.107$. In this experiment the growing training budget yields a smaller posterior error at the largest group count. Because the two schedules also differ in the number of optimizer updates \eqref{eq:simulation-training-updates}, the comparison between them reflects overall training budgets rather than the number of independent groups alone.

\subsection{Computation}

Across all $18$ fits, the completed training intervals sum to $57.867$ wall-clock hours; the original evaluations of the $240$ combinations of $J$ and simulated data sequence sum to $8.251$ hours. These are summed run times, not end-to-end elapsed time or GPU kernel time. Configuration search and additional numerical validation are excluded.

\section{Additional details for the agricultural application}\label{app:agricultural}

\subsection{Data and working model}\label{app:agricultural-model}\label{app:field-provenance}\label{app:angular-model}\label{app:real-data-priors}

The agricultural analysis uses $2{,}126$ observations from $24$ field-level datasets in the \texttt{agridat} collection \citep{WrightAgridat}, retaining at most $96$ observations per field. Each field constitutes one group, with spatial coordinates expressed in meters. We focus on the spatial structure of within-field variation after removing differences in mean log yield and overall amplitude. Table~\ref{tab:app-field-provenance} lists the field codes, crops, original sources, dataset names, and retained sample sizes.

\begin{table}[!htbp]
\centering
\footnotesize
\setlength{\tabcolsep}{4pt}
\begin{tabular}{@{}llp{0.29\textwidth}p{0.37\textwidth}r@{}}
\toprule
Code & Crop & Original source & \texttt{agridat} dataset & $n_j$ \\
\midrule
F01 & Wheat & Iyer (1942) & \texttt{iyer.\allowbreak{}wheat.\allowbreak{}uniformity} & $96$ \\
F02 & Wheat & Tulaikow (1913) & \texttt{tulaikow.\allowbreak{}wheat.\allowbreak{}uniformity} & $96$ \\
F03 & Millet & Kadam and Patel (1937) & \texttt{kadam.\allowbreak{}millet.\allowbreak{}uniformity} & $80$ \\
F04 & Rice & Khin (1950) & \texttt{khin.\allowbreak{}rice.\allowbreak{}uniformity} & $96$ \\
F05 & Rice & Gomez and Gomez (1984) & \texttt{gomez.\allowbreak{}rice.\allowbreak{}uniformity} & $96$ \\
F06 & Rice & Lord (1931) & \texttt{lord.\allowbreak{}rice.\allowbreak{}uniformity} & $70$ \\
F07 & Barley & Bose (1935) & \texttt{bose.\allowbreak{}multi.\allowbreak{}uniformity} & $96$ \\
F08 & Oats & Jegorow (1909) & \texttt{jegorow.\allowbreak{}oats.\allowbreak{}uniformity} & $96$ \\
F09 & Rice & Athulya (2017) & \texttt{athulya.\allowbreak{}rice.\allowbreak{}uniformity} & $96$ \\
F10 & Maize & Bradley (1941) & \texttt{bradley.\allowbreak{}multi.\allowbreak{}uniformity} & $96$ \\
F11 & Barley & Rothamsted archive, folder 5 & \texttt{goulden.\allowbreak{}barley.\allowbreak{}uniformity} & $96$ \\
F12 & Sorghum & Kulkarni et al. (1936) & \texttt{kulkarni.\allowbreak{}sorghum.\allowbreak{}uniformity} & $96$ \\
F13 & Maize & Rothamsted archive, folder 5 & \texttt{saunders.\allowbreak{}maize.\allowbreak{}uniformity} & $96$ \\
F14 & Wheat & Rothamsted reports, 1925--26 and 1927--28 & \texttt{sawyer.\allowbreak{}multi.\allowbreak{}uniformity} & $47$ \\
F15 & Wheat & Rothamsted archive, folder 7 & \texttt{smith.\allowbreak{}wheat.\allowbreak{}uniformity} & $96$ \\
F16 & Wheat & Ansari and Sant (1943) & \texttt{ansari.\allowbreak{}wheat.\allowbreak{}uniformity} & $96$ \\
F17 & Maize & McClelland (1926) & \texttt{mcclelland.\allowbreak{}corn.\allowbreak{}uniformity} & $96$ \\
F18 & Rice & Coombs and Grantham (1916) & \texttt{coombs.\allowbreak{}rice.\allowbreak{}uniformity} & $54$ \\
F19 & Rice & Vishnaadevi et al. (2019) & \texttt{vishnaadevi.\allowbreak{}rice.\allowbreak{}uniformity} & $96$ \\
F20 & Sorghum & Lessman (1962) & \texttt{lessman.\allowbreak{}sorghum.\allowbreak{}uniformity} & $96$ \\
F21 & Rice & Lehmann, report for \mbox{1907--08} & \texttt{lehmann.\allowbreak{}rice.\allowbreak{}uniformity} & $51$ \\
F22 & Wheat & Day (1916) & \texttt{day.\allowbreak{}wheat.\allowbreak{}uniformity} & $96$ \\
F23 & Rice & Masood and Raza (2012) & \texttt{masood.\allowbreak{}rice.\allowbreak{}uniformity} & $96$ \\
F24 & Maize & Jones et al. (2021) & \texttt{jones.\allowbreak{}corn.\allowbreak{}uniformity} & $96$ \\
\bottomrule
\end{tabular}
\caption{Provenance of the $24$ analyzed fields, in the order used for the codes in Figure~\ref{fig:real-data-overview}. Original sources are as recorded in the \texttt{agridat} documentation \citep{WrightAgridat}. The Rothamsted archive entries refer to the Research Library, Box STATS17, W. G. Cochran. The final column gives the number of retained observations, totaling $2{,}126$.}
\label{tab:app-field-provenance}
\end{table}

For field $j$, let $y_j$ denote the vector of positive yields and $S_j$ the corresponding locations. For $n_j\ge2$ and nonconstant log yields, we follow \citet{McCullaghClifford2006} and retain
\begin{equation}
r_j=\frac{P_j\log y_j}{\|P_j\log y_j\|_2},\qquad P_j=I_{n_j}-\frac{\mathbf{1}\mathbf{1}^{\mathsf T}}{n_j}.
\label{eq:app-field-direction}
\end{equation}
The working covariance is $C_j(\eta)=R_\rho(S_j)+\lambda I_{n_j}$, where $R_\rho$ is the Mat\'ern correlation matrix with smoothness $3/2$, $\rho$ is a distance scale, and $\lambda$ is the nugget-to-spatial variance ratio. Fields are conditionally independent given the shared parameter $\eta=(\log\rho,\log\lambda)$. These parameters provide a pooled description of spatial dependence across the analyzed fields.

The likelihood of $r_j$ is the angular density induced by the Gaussian model in~\eqref{eq:field-angular-model}. To express it, let $H_j$ have orthonormal columns spanning the subspace orthogonal to $\mathbf{1}$, and define $u_j=H_j^{\mathsf T}r_j$, $V_j(\eta)=H_j^{\mathsf T}C_j(\eta)H_j$, and $d_j=n_j-1$. The group log integrated likelihood is
\begin{equation}
\ell_{D_j}(\eta)=-\frac12\log|V_j(\eta)|-\frac{d_j}{2}\log\{u_j^{\mathsf T}V_j(\eta)^{-1}u_j\}+c_{d_j},
\label{eq:app-field-angular-evidence}
\end{equation}
where $c_{d_j}$ does not depend on $\eta$. This is the angular central Gaussian likelihood \citep{Tyler1987}; it does not depend on the choice of contrast basis. Multiplying the covariance by a common positive scale leaves the likelihood unchanged, consistent with the information retained in $r_j$.

All hyperpriors have the common support
\begin{equation*}
\mathcal H=I_\rho\times I_\lambda,\qquad I_\rho=[\log0.5,\log300],\qquad I_\lambda=[\log0.02,\log20].
\end{equation*}
Table~\ref{tab:app-field-priors} gives the baseline and sensitivity priors. The two coordinates are independent under each prior. Here, $N_I(\mu,s^2)$ denotes a normal distribution truncated to $I$ and renormalized.

\begin{table}[t]
\centering
\begin{tabular}{@{}lll@{}}
\toprule
Hyperprior & $\log\rho$ & $\log\lambda$ \\
\midrule
Baseline & $\mathcal U(I_\rho)$ & $\mathcal U(I_\lambda)$ \\
Short range & $N_{I_\rho}(\log5,0.75^2)$ & $\mathcal U(I_\lambda)$ \\
Long range & $N_{I_\rho}(\log50,0.75^2)$ & $\mathcal U(I_\lambda)$ \\
Larger nugget & $\mathcal U(I_\rho)$ & $N_{I_\lambda}(\log3,0.7^2)$ \\
\bottomrule
\end{tabular}
\caption{Hyperpriors for the agricultural application. The baseline is uniform in log coordinates; the alternatives favor shorter ranges, longer ranges, and larger nugget ratios.}
\label{tab:app-field-priors}
\end{table}

\subsection{Training and posterior computation}\label{app:agricultural-computation}\label{app:real-data-training}\label{app:amortized-comparison}\label{app:computational-cost}

Training uses simulated normalized residual vectors at layouts drawn from the $30$-record design catalog, which contains all $24$ analyzed layouts and six additional layouts used during development of the experimental setup and, as layouts only, in training. Generating parameters are sampled independently and uniformly over $\mathcal H$. The final training stage includes unchanged layouts, perturbed locations, and thinned observation sets with probabilities $0.50$, $0.25$, and $0.25$. For location perturbations, $\alpha\sim\mathcal U(0.01,0.08)$ and each coordinate receives an independent uniform displacement in $[-\alpha h,\alpha h]$, where $h$ is the median nearest-neighbor distance of the original layout. Thinning removes a randomly selected proportion between $10\%$ and $30\%$ of observations, subject to retaining at least $36$ whenever the original field contains that many. Responses are generated under the corresponding covariance model, and centering and normalization are performed on the retained observations.

CAMEL uses a degree-$20$ tensor-product Chebyshev basis with $440$ nonconstant terms. The coefficient map is a Set Transformer with three attention blocks, hidden dimension $192$, and six attention heads. Training uses only the pairwise loss in~\eqref{eq:pairwise-loss}, with batches of $256$ groups and $64$ fresh parameter pairs per group. The evaluation parameters follow the product Chebyshev probability law, independently of the generating parameters. Exact angular log integrated likelihood differences provide the training targets. Analogous to the curriculum learning strategy of \citet{ma2026optimal}, we use a two-stage training protocol: an initial bank of one million simulated groups is followed by $30{,}000$ design-augmented updates using $7.68$ million fresh groups. We use AdamW and select networks by their pairwise loss on independent validation simulations. Three independently trained networks are retained and remain fixed throughout the subsequent analyses.

The NRE comparisons use \texttt{sbi} version~0.27.0 and its \texttt{NRE\_A} implementation. A Set Transformer encodes each field, and a residual network learns the log density ratio by distinguishing joint parameter--field pairs from independent pairs. Group log ratios are added and combined with the hyperprior to obtain the approximate hyperposterior. We consider a width-$50$ residual network with approximately $50{,}000$ additional training updates and a width-$128$ network trained from independent initializations. Both use two residual blocks and are selected by validation classification loss.

The NPE comparison uses BayesFlow version~2.0.14, with a Set Transformer summary network and a six-layer affine coupling flow whose subnetworks have two hidden layers of width $128$. Each training example consists of a collection of fields sharing one generating parameter drawn from $\pi_0$. Training includes collection sizes from $1$ to $24$, allowing the same network to be used for subsets and leave-one-field-out analyses. Each of the three runs uses $60{,}000$ updates with batch size $32$, corresponding to $1.92$ million simulated collections. Networks are selected by independent validation negative log likelihood. NRE and NPE use simulated classification labels and generating parameters, respectively, rather than exact integrated likelihood targets.

The reference hyperposterior is calculated by two-dimensional Gauss--Legendre quadrature using the exact angular log integrated likelihood in~\eqref{eq:app-field-angular-evidence}. Quadrature order is increased to check the stability of normalization, posterior summaries, and total-variation distances. CAMEL and NRE posteriors are evaluated on the same integration domain. For BayesFlow, direct sampling also permits evaluation through
\begin{equation}
\operatorname{TV}(p,q)=\E_q\left[\left(1-\frac{p(\eta)}{q(\eta)}\right)_+\right],
\label{eq:app-field-tv-mc}
\end{equation}
where $p$ is the normalized exact posterior and $q$ is the learned density. We estimate this expectation from independent BayesFlow draws.

BayesFlow is also allowed to replace its training prior without retraining. Under a new prior $\pi_k$, its density is reweighted as $q_k(\eta)\propto q_0(\eta)\pi_k(\eta)/\pi_0(\eta)$, with normalization and posterior summaries evaluated by importance sampling.

Recorded training costs are approximately $11.4$ GPU-hours per CAMEL network, $3.0$--$3.9$ hours for the longer-trained NRE, $1.8$ hours for the larger NRE, and $5.0$ hours for BayesFlow. Inference timings distinguish field encoding from subsequent posterior calculation. BayesFlow uses its direct sampler: after initialization and encoding, generating $32{,}768$ full-data draws takes approximately $1.20$ seconds on CPU and $0.035$ seconds on an A100.

\subsection{Relative precision and reusable inference}\label{app:agricultural-reuse}\label{app:field-relative-precision}\label{app:field-prediction}

The design comparison uses an even-sized target set of $N_j=2\lfloor n_j/2\rfloor$ plots from field $j$. When a plot is omitted to obtain an even target size, it remains available for hyperparameter inference. Spatial pairs are formed greedily by selecting the shortest available interplot distance, with plot identifiers used to resolve ties. The target set and pairing are held fixed across changes to the hyperprior and inferential field set.

Let $C_j^\star(\eta)$ denote the covariance shape on the target locations, $P_j^\star=I_{N_j}-\mathbf{1}\mathbf{1}^{\mathsf T}/N_j$, and $\mathcal M_j$ the pairing. Under a constant additive treatment effect on the log-yield scale, the randomization variances of the difference in treatment means, averaged over field realizations at fixed $\eta$ and with the common variance scale removed, are
\begin{align}
v_{\mathrm{CR},j}(\eta)&=\frac{4}{N_j(N_j-1)}\operatorname{tr}\{P_j^\star C_j^\star(\eta)\},\label{eq:app-field-model-cr}\\
v_{\mathrm{PAIR},j}(\eta)&=\frac{4}{N_j^2}\sum_{(i,k)\in\mathcal M_j}\{C_{j,ii}^\star(\eta)+C_{j,kk}^\star(\eta)-2C_{j,ik}^\star(\eta)\}.
\label{eq:app-field-model-pair}
\end{align}
The averaging is over field realizations at fixed $\eta$. We subsequently propagate hyperposterior uncertainty through $\mathrm{RE}_j(\eta)=v_{\mathrm{CR},j}(\eta)/v_{\mathrm{PAIR},j}(\eta)$ and $g_j(\eta)=\log\mathrm{RE}_j(\eta)$. The common field mean and variance scale cancel, so the comparison depends on the covariance shape inferred by the angular model.

The reuse analyses comprise the full set $\mathcal A=\{1,\ldots,24\}$, together with the nested subsets formed by the first $4$ and first $8$ fields listed in Table~\ref{tab:app-field-provenance}, and all $24$ leave-one-field-out subsets, each analyzed under the four hyperpriors in Table~\ref{tab:app-field-priors}. The split into six development and $24$ analysis fields, the nested subsets, and the reference layout (Iyer wheat) were all fixed before posterior approximation accuracy was examined. For CAMEL, these analyses use the stored coefficients through $\bar c_A=\sum_{j\in A}c_j$. Omitting field $j$ replaces the full aggregate by $\bar c-c_j$, while changing the hyperprior leaves the aggregate unchanged. Posterior means and intervals for the spatial parameters and relative precision are then recalculated from the updated hyperposterior.

Field influence is measured by the change in posterior means after deletion. For a scalar quantity $f$, this is
\begin{equation}
\Delta_{j,f}^\pi=\E_{\Pi_{\mathcal A\setminus\{j\}}^\pi}[f(\eta)]-\E_{\Pi_{\mathcal A}^\pi}[f(\eta)].
\label{eq:app-field-signed-influence}
\end{equation}
We report signed changes in $\rho$, $\lambda$, and log relative precision. Joint influence rankings use the Mahalanobis magnitude of the change in the log-parameter posterior mean, with the exact full-data covariance providing a common scale across methods.

The predictive assessment concerns a different quantity. For a realized target field $x$, define
\begin{equation}
T_j(x)=\log\left\{\frac{N_jx^{\mathsf T}P_j^\star x}{(N_j-1)\sum_{(i,k)\in\mathcal M_j}(x_i-x_k)^2}\right\},
\label{eq:app-field-predictive-statistic}
\end{equation}
the log ratio of the two conditional randomization variances. Unlike $g_j(\eta)$, this statistic varies across field realizations. We predict it by drawing $\eta$ from the leave-one-field-out hyperposterior, simulating a Gaussian field with covariance $C_j^\star(\eta)$, and evaluating $T_j$. Its invariance to location and scale permits calculation from either log yields or their normalized directions. Exact and CAMEL predictions use the same conditional simulation procedure and differ only in the mixing hyperposterior. Predictive intervals and CRPS are evaluated against the omitted field's observed statistic.

\subsection{Additional comparisons and sensitivity analyses}\label{app:agricultural-sensitivity}\label{app:design-transfer}

We first examine whether training over varying observation layouts improves reuse. For each independent training run, an original-layout-only continuation and a design-augmented continuation start from the same network and receive the same $30{,}000$ additional updates. Their architecture, pairwise loss, and optimization settings are identical. Evaluation uses unchanged layouts, newly perturbed locations, and newly thinned observation sets, denoted G0, G1, and G2. G1 fixes the perturbation parameter at $\alpha=0.05$, while G2 fixes the proposed removal proportion at $20\%$, with at least $36$ observations retained; training instead samples these quantities over the ranges specified in Appendix~\ref{app:real-data-training}. Including layout variation reduces the median TV under thinning from above $0.5$ to approximately $0.06$--$0.08$, while producing a smaller improvement under location perturbation and a slight loss of accuracy at unchanged layouts. Thus, exposing the learner to variation in observation design is important for the evaluated reuse conditions.

A separate simulation compares the final CAMEL, NRE, and BayesFlow networks using $24$ new generating parameter values and two response streams per value. Each collection shares a generating parameter across its conditionally independent fields. All methods are evaluated on the same collections, and each trained network is reused across group counts and hyperpriors. Table~\ref{tab:app-field-amortized-simulation} summarizes the $J=24$ results under the baseline prior.

\begin{table}[t]
\centering
\small
\begin{tabular}{@{}lccc@{}}
\toprule
Method & Unchanged & Perturbed & Thinned \\
\midrule
CAMEL & $0.031\ (0.065)$ & $0.038\ (0.074)$ & $0.067\ (0.126)$ \\
NRE, longer training & $0.216\ (0.416)$ & $0.239\ (0.441)$ & $0.218\ (0.445)$ \\
NRE, larger network & $0.360\ (0.631)$ & $0.356\ (0.673)$ & $0.327\ (0.637)$ \\
NPE, BayesFlow & $0.266\ (0.399)$ & $0.276\ (0.410)$ & $0.240\ (0.424)$ \\
\bottomrule
\end{tabular}
\caption{Median TV from the exact angular hyperposterior, with the $90$th percentile in parentheses, at $J=24$ under $\pi_0$. Summaries pool three trained networks and the common simulated collections. One longer-trained NRE evaluation under perturbed layouts remains numerically unresolved; its finite estimate is retained.}
\label{tab:app-field-amortized-simulation}
\end{table}

CAMEL gives the closest posterior approximation across these conditions. BayesFlow's additional training improves validation negative log likelihood and reduces TV at $J=4$ and $J=8$, but produces little average improvement at $J=24$. It nevertheless improves the observed full-data analysis, reducing its TV range from approximately $0.56$--$0.60$ to $0.42$--$0.45$. These results show that improvements depend on the inferential setting, while the computational comparison highlights the advantage of NPE for direct posterior sampling.

Finally, we assess sensitivity to the response transformation using exact inference. Replacing log-yield directions by raw-yield directions changes the full-data posterior by TV $0.278$ under $\pi_0$. The posterior median of $\rho$ changes from $26.1$ to $28.2$ meters, while that of $\lambda$ changes from $0.375$ to $0.332$. The spatial conclusions therefore depend on the scale on which variation is modeled. This sensitivity concerns the observation model, whereas the CAMEL comparisons measure approximation error within the specified angular log-yield model.

\bibliographystyle{plainnat}
\bibliography{main}
\end{document}